\documentclass[10pt, aps,prd,nofootinbib, notitlepage]{revtex4-1}

\usepackage{array}
\usepackage{amsfonts}
\usepackage{amssymb,amsmath}
\usepackage{mathtools}
\usepackage{bbold}
\usepackage{xcolor}
\usepackage{bm}
\usepackage{fancybox}
\usepackage{comment}
\usepackage{multirow}
\usepackage{tipa}
\usepackage{longtable}
\definecolor{refs}{RGB}{245,156,74}
\usepackage[colorlinks=true,hyperfootnotes=true,citecolor=cyan]{hyperref}
\usepackage{enumitem}
\usepackage{comment}

\usepackage{graphicx}
\usepackage{booktabs}

\newcommand{\be}{\begin{equation}}
\newcommand{\ee}{\end{equation}}
\newcommand{\ba}{\begin{eqnarray}}
\newcommand{\ea}{\end{eqnarray}}
\newcommand{\bs}{\begin{subequations}}
\newcommand{\es}{\end{subequations}}

\newcommand{\bbe}{\boldsymbol{\mathrm{e}}}
\newcommand{\bbf}{\boldsymbol{\mathrm{f}}}

\newcommand{\btheta}{\boldsymbol{\theta}}
\newcommand{\bvartheta}{\boldsymbol{\vartheta}}
\newcommand{\bOmega}{\boldsymbol{\Omega}}
\newcommand{\bomega}{\boldsymbol{\omega}}

\newcommand{\on}{\doteq}

\newcommand{\bC}{\boldsymbol{C}}
\newcommand{\bd}{\boldsymbol{d}}
\newcommand{\bE}{\boldsymbol{E}}
\newcommand{\bF}{\boldsymbol{F}}

\newcommand{\bL}{\boldsymbol{L}}
\newcommand{\bK}{\boldsymbol{K}}

\newcommand{\bP}{\boldsymbol{P}}

\newcommand{\bR}{\boldsymbol{R}}
\newcommand{\bS}{\boldsymbol{S}}

\newcommand{\bT}{\boldsymbol{T}}
\newcommand{\bt}{\boldsymbol{t}}

\newcommand{\bX}{\boldsymbol{X}}

\newcommand{\mE}{\boldsymbol{\mathcal{E}}}

\newcommand{\bsigma}{\boldsymbol{\sigma}}
\newcommand{\bLambda}{\boldsymbol{\Lambda}}

\newcommand{\diff}{\textrm{d}}

\newcommand{\bdiff}{\boldsymbol{\mathrm{d}}}
\newcommand{\bDiff}{\boldsymbol{\mathrm{D}}}
\newcommand{\bDlor}{\boldsymbol{{\mathcal{D}}}}

\newcommand{\lp}{\left(}
\newcommand{\rp}{\right)}

\newtheorem{proposition}{Proposition}
\newcommand{\bW}{\boldsymbol{W}}
\begin{document}

\title{Spacetime from a conformal spinor}

\date{\today}

\author{Tomi S. Koivisto}
\email{tomi.koivisto@ut.ee}
\affiliation{Laboratory of Theoretical Physics, Institute of Physics, University of Tartu, W. Ostwaldi 1, 50411 Tartu, Estonia}
\affiliation{National Institute of Chemical Physics and Biophysics, R\"avala pst. 10, 10143 Tallinn, Estonia}

\author{Joosep Lember}
\email{joosep.lember@ut.ee}
\affiliation{Laboratory of Theoretical Physics, Institute of Physics, University of Tartu, W. Ostwaldi 1, 50411 Tartu, Estonia}
\affiliation{National Institute of Chemical Physics and Biophysics, R\"avala pst. 10, 10143 Tallinn, Estonia}

\author{Manuel Hohmann}
\email{manuel.hohmann@uol.de}
\affiliation{Laboratory of Theoretical Physics, Institute of Physics, University of Tartu, W. Ostwaldi 1, 50411 Tartu, Estonia}

\begin{abstract}
We show that spacetime geometry can arise as the broken phase of a conformal gauge theory with two null vectors, which in the Euclidean real form are bilinears of a single spinor. The theory is topological when the spinor vanishes. Generic values of the spinor break the conformal symmetry, and the covariant derivatives of the null vectors become the coframes of spacetime. A metric and its Einstein dynamics emerge on the branch where the two coframes are proportional. For an open set of couplings de Sitter space solves the complete field equations, and in a family of polynomial models the only additional degree of freedom is the spinor condensate, a scalar whose mass is set by the cosmological constant. Fermions acquire mass through Yukawa couplings to the null vectors, which also suppress the fifth force of the condensate, so that it may evolve as dark energy. 
Its equation of state is then related to the variation of particle mass ratios and to violations of the equivalence principle. The wider theory space contains Palatini $f(R)$ and Weyl-squared-type gravity, a dynamical Barbero--Immirzi parameter and a dark photon with dilaton and axion couplings to the condensate. 
\end{abstract}

\maketitle

\tableofcontents

\section{Introduction}
\label{section: introduction}

General relativity (GR) makes spacetime geometry dynamical, but presupposes its existence. Attempts to explain inflation, dark energy and cosmic tensions have led to numerous extensions and modifications of gravitational dynamics~\cite{CANTATA:2021asi,CosmoVerse:2025txj,Kallosh:2025status}. Could the explanation instead lie in the emergence of spacetime itself?

In twistor theory, spacetime points are already secondary objects, reconstructed from twistors, the spinors of the conformal group~\cite{Penrose:1967}. Twistors encode the conformal structure of spacetime, its light cones, but do not fix its metric scale. Fixing this scale requires an additional structure, the infinity twistor, which breaks conformal invariance~\cite{PenroseMacCallum:1972}. The metric is thus derived from conformally invariant data rather than taken as fundamental. Indeed, in GR the metric differs from the gauge fields of the other interactions. It carries a scale, and its invertibility is assumed rather than derived. Witten argued that in a phase of unbroken general covariance the expectation value of the metric vanishes, and the theory is topological~\cite{Witten:1988ze}.

Such a phase is realised in pregeometric theories, in which the metric is a composite or a condensate of more fundamental fields and spacetime geometry exists only where these fields have a non-vanishing expectation value~\cite{Akama:1978,Hebecker:2003spinor,Wetterich:2004spinor,Diakonov:2011,Wetterich:2021pregeo,Percacci:1984ai,Wilczek:1998ea,MacDowell:1977jt,Stelle:1979aj,Pagels:1984,Westman:2013mf,Zlosnik:2018lorentz,Gallagher:2022ym,Nikjoo:2024hamilton,Gallagher:2024consistent,KoivistoZheng:2024bh,Meluccio:2025,Addazi:2025hamilton,Addazi:2025emergent,Addazi:2026cc,Addazi:2026sectors}. We take a spinor of $\mathrm{Spin}(1,5)$, the double cover of the conformal group\footnote{The Lie algebra $so(1,5)$ and the conformal algebra $so(2,4)$ of Minkowski space are two real forms of $so(6,\mathbb{C})$. The Euclidean starting point is natural for the path integral~\cite{Osterwalder:1973dx,Gibbons:1976ue}. For recent further motivations concerning chiral matter couplings and unification schemes, see Refs.~\cite{KoivistoZhengZlosnik:2025,Woit:2021euclidean}.} $SO(1,5)$ of the Euclidean $\mathbb{R}^4$, as the order parameter of the gauge theory.  The bilinears of its classical value define a pair of real null vectors, whose inner product $\rho$ we call the spinor condensate. On the non-degenerate branch, the pair breaks the symmetry to four-dimensional rotations. The covariant derivatives of the two null vectors define two coframes without assuming a metric. The spinor thus plays the role of the infinity twistor. As in metric-affine gravity~\cite{Hehl:1994ue,CANTATA:2021asi}, the connection is independent of the coframes. Its additional components, which in metric-affine theories generically propagate ghosts~\cite{lin2019ghost,BeltranJimenez:2019ghosts,PercacciSezgin2020,BarkerMarzo:2024,BarkerZell:2024,BarkerMarzoSantoni:2025}, are algebraic in the sectors solved here. Where the spinor vanishes, only the Pontryagin form $\bF^{AB}\wedge\bF_{AB}$ of the conformal connection survives, so the unbroken phase is topological, as in Witten's proposal.

Conformal gauge theories of gravity have been studied in many forms: full conformal gauging~\cite{Harnad:1976,CrispimRomao:1977,Kaku:1977,Mansouri:1979,IvanovNiederle:1982a,IvanovNiederle:1982b,Wheeler:2014,Lovrekovic:2019}, Cartan and tractor constructions~\cite{KoivistoHohmannZlosnik:2019,Attard:2016weyl,HerfrayScarinci:2022,Dneprov:2023,Andrianopoli:2026}, biconformal spaces~\cite{Wheeler:1998,Wheeler:2019}, extended Weyl gauge theory~\cite{LasenbyHobson:2016,HobsonLasenby:2021,Barker:2025pgt}, Higgs-type conformal gauge theories~\cite{ZlosnikWestman,Gegenberg:2016,Gegenberg:2024}, unification schemes~\cite{Roumelioti:2024,Konitopoulos:2024} and conformal supergravity~\cite{Kaku:1978,Butter:2010}. Crucially, Einstein gravity must follow from the complete field equations, not merely from a truncated action. Reductions to Einstein gravity typically impose proportionality or zero-curvature relations between the gauge fields in the action. Such a reduction is consistent only if its solutions lift to solutions of the complete field equations. We construct such lifts in Sections~\ref{section: lifting}--\ref{section: einstein branch}.

Table~\ref{tab:comparison} reviews some of the ways in which the symmetry reduction has been realised. Related symmetry breakings by two fixed-norm vectors were constructed for ${\rm SO}(2,4)$ in Refs.~\cite{Kerrick:1995,Kerrick:1995prl,Manolakos:2019,Roumelioti:2024}\footnote{In Refs.~\cite{Kerrick:1995,Kerrick:1995prl} the order parameters are two antisymmetric $\mathrm{SU}(2,2)$ bispinors, equivalent to two orthogonal ${\rm SO}(2,4)$ vectors. The breaking pattern differs from ours, since the vectors are spacelike and timelike, and their norms are constrained.} and for ${\rm SO}(1,5)$ in Ref.~\cite{Stefas:2026}, the latter also considering a constrained adjoint field.\footnote{Reference~\cite{Stefas:2026} identifies $\mathfrak{so}(1,5)$ with $\mathfrak{so}(6)$. The two real forms share only their complexification, and whether the order parameters can be real depends on the real form (Section~\ref{section: spinors}).} Here the two vectors arise as spinor bilinears, and their invariant inner product is dynamical rather than constrained. The closest precedent is the polynomial $\mathrm{SU}(2,2)$ model of Z{\l}o{\'s}nik and Westman~\cite{ZlosnikWestman}, where an adjoint order parameter breaks the symmetry (Section~\ref{section: bivector}). Both can be phrased in tractor calculus, which describes conformal geometry by a six-dimensional vector bundle on which the conformal group acts~\cite{BaileyEastwoodGover:1994,CapSlovak:2009}. In Ref.~\cite{ZlosnikWestman} the order parameter is the bivector built from two null tractors, whereas our dynamical fields are the two null tractors themselves. In this sense we propose {\it a dynamical tractor theory} (Section~\ref{section: tractors}).

\begin{table*}[t]
\caption{Symmetry reduction in conformal gauge theories of gravity.}
\label{tab:comparison}
\begin{ruledtabular}
\begin{tabular}{llll}
 & Gauge group & Order parameter & Reduction to GR \\
\hline
Kerrick~\cite{Kerrick:1995,Kerrick:1995prl} & $\mathrm{SU}(2,2)$ & two vectors & Einstein--Cartan--Maxwell \\
Z{\l}o{\'s}nik--Westman~\cite{ZlosnikWestman} & $\mathrm{SU}(2,2)$ & adjoint (bivector) & Levi-Civita constraint or limits \\
Herfray--Scarinci~\cite{HerfrayScarinci:2022} & $\mathrm{SO}(2,4)$ (Cartan, $P$) & fixed null line; scale tractor & dynamical soldering \\
Zoupanos et al.~\cite{Manolakos:2019,Roumelioti:2024,Stefas:2026} & $\mathrm{SO}(2,4)$, $\mathrm{SO}(1,5)$, \dots & two fixed-norm vectors, adjoint & proportional coframes imposed \\
This work & $\mathrm{Spin}(1,5)$ & one spinor & consistent lift (Sec.~\ref{section: sectors}) \\
\end{tabular}
\end{ruledtabular}
\end{table*}

Our main results are the following.
\begin{enumerate}
\renewcommand{\labelenumi}{\arabic{enumi}.}
\renewcommand{\labelenumii}{(\alph{enumii})}
\item \textbf{Spacetime from a spinor.} The inner product $\rho$ of the null pair is a sum of four squares of gauge-invariant spinor bilinears, so the broken phase is generic. The two null vectors generically become antiparallel only at isolated points, which carry an integer winding number and on a closed manifold occur in pairs of opposite winding (Fig.~\ref{fig:chain}, Sections~\ref{section: so15} and~\ref{section: phases}).
\item \textbf{Einstein gravity.} The vacua are parallel tractors, which in tractor calculus characterise Einstein metrics~\cite{Gover:2010}.
\begin{enumerate}
\item \emph{General relativity and one scalar.} In a family of actions with coefficients polynomial in $\rho$, the field equation of the second coframe is algebraic and eliminates it exactly, including its non-proportional components. The theory is then, without linearisation, GR with a cosmological constant $\Lambda$ and possibly one healthy scalar, the condensate (Proposition~\ref{prop: e-frame}).
\item \emph{Einstein geometry in the general theory.} With all invariants and for an open set of couplings, de Sitter space with a constant condensate solves the complete field equations, and the couplings fix the cosmological constant and the condensate. Black holes solve the equations as well if the condensate does not couple linearly to the Gauss--Bonnet and Pontryagin densities (Proposition~\ref{prop: einstein}).
\end{enumerate}
\item \textbf{Map of the theory space.} We recover sectors of (bi)metric-affine theories, without adding tetrads or metrics by hand.
\begin{enumerate}
\item \emph{The general action.} The null pair and the conformal connection admit 23 independent invariant four-forms, 9 parity-even and 14 parity-odd. The spinor, null-vector and gauge-fixed variational principles give locally equivalent field equations wherever $\rho\neq0$ (Sections~\ref{actions} and~\ref{variational}). Every parity-even action admits the proportional branch consistently, and a propagating condensate requires Gauss--Bonnet or parity-odd couplings (Proposition~\ref{prop: even}).
\item \emph{Consistent sectors.} Lifting identifies consistent sectors beyond GR, namely Palatini $f(R)$ gravity, a Barbero--Immirzi field, and a torsion--scalar coupling that gives plateau inflation. Branches with non-proportional coframes give a massless vector, Gauss--Bonnet models of Weyl-squared type and a bimetric theory whose linearisation propagates a single graviton (Section~\ref{section: theory space} and Fig.~\ref{fig:theoryspace}).
\end{enumerate}
\item \textbf{Phenomenology of the condensate.} The mass of the scalar is set by the cosmological constant. If matter couples only to the metric, Solar System tests freeze the condensate into a cosmological constant. A Yukawa coupling of fermions to the null pair can suppress the fifth force, so that, provided the QCD scale follows the Planck mass, the condensate may instead evolve as dark energy (Sections~\ref{section: mass}--\ref{section: cosmology}). Its equation of state, the drift of the proton-to-electron mass ratio and the violation of the equivalence principle are then related independently of the condensate scale and the Brans--Dicke parameter, Eq.~\eqref{eta mu} (Section~\ref{section: signatures}).
\end{enumerate}

Section~\ref{section: conclusions} concludes, and technical details are given in the appendices.

\section{Order parameter and geometry}
\label{section: theory}

We begin by fixing the notation in subsection \ref{section: notation} followed by construction of the null pair from the spinor in \ref{section: spinors}. The symmetry-breaking pattern is explained in \ref{symmetrybreaking} and we show how the covariant derivatives of the null pair give rise to the geometric fields of gravity in \ref{section: frames and metrics} and \ref{section: Curvatures and torsions}. Lastly we connect our construction to concepts from tractor calculus in subsection \ref{section: tractors}.

\subsection{Notation}
\label{section: notation}
\label{app: conventions}

Capital indices $A,B,\ldots\in\{0,\ldots,5\}$ label the vector representation of the gauge group. The metric is $\eta_{AB}=\mathrm{diag}(1,1,1,1,1,-1)$ for $\mathrm{SO}(1,5)$ and $\eta_{AB}=\mathrm{diag}(-1,1,1,1,1,-1)$ for $\mathrm{SO}(2,4)$. The directions 4 and 5 will span the plane of the null pair. We call them normal, and the first four directions transverse. Lower-case indices $a,b,\ldots\in\{0,1,2,3\}$ label the transverse directions, on which $\mathrm{SO}(4)$ acts in the Euclidean theory and $\mathrm{SO}(1,3)$ in the Lorentzian one. They are raised and lowered with $\delta_{ab}$ or $\eta_{ab}$, respectively, the restrictions of $\eta_{AB}$. Greek indices $\mu,\nu,\ldots$ denote spacetime coordinate components and appear only in component expressions.

With the Pauli matrices $\sigma^i$, $i=1,2,3$, and $\sigma^0=\mathbb 1_2$, we use the basis of $4\times4$ Dirac matrices
\begin{equation}\label{gammaE}
\gamma^0=\sigma^1\otimes\sigma^0\,,\quad \gamma^i=\sigma^2\otimes\sigma^i\,,\quad \gamma^4=\sigma^3\otimes\sigma^0=-\gamma^0\gamma^1\gamma^2\gamma^3
\end{equation}
in the Euclidean case, with $\gamma^{(a}\gamma^{b)}=\delta^{ab}$, and
\begin{equation}\label{gammaL}
\gamma^0=i\sigma^1\otimes\sigma^0\,,\quad \gamma^i=\sigma^2\otimes\sigma^i\,,\quad \gamma^4=\sigma^3\otimes\sigma^0=i\gamma^0\gamma^1\gamma^2\gamma^3
\end{equation}
in the Lorentzian case, with $\gamma^{(a}\gamma^{b)}=\eta^{ab}$. The matrices $\gamma_{ab}\equiv\gamma_{[a}\gamma_{b]}$ generate $\mathfrak{so}(4)$ and $\mathfrak{so}(1,3)$, respectively. The $8\times8$ Dirac matrices are built from the corresponding $\gamma^a$ as
\begin{equation}\label{Gammas}
\Gamma^a=\gamma^a\otimes\sigma^1\,,\quad \Gamma^4=\gamma^4\otimes\sigma^1\,,\quad \Gamma^5=i\sigma^0\otimes\sigma^0\otimes\sigma^2\,,\quad \Gamma^6=\sigma^0\otimes\sigma^0\otimes\sigma^3\,,
\end{equation}
with $\Gamma^{(A}\Gamma^{B)}=\eta^{AB}$, and $\Gamma^6=\Gamma^0\Gamma^1\Gamma^2\Gamma^3\Gamma^4\Gamma^5$ for $\mathrm{SO}(1,5)$ and $\Gamma^6=-i\Gamma^0\Gamma^1\Gamma^2\Gamma^3\Gamma^4\Gamma^5$ for $\mathrm{SO}(2,4)$. The matrices $\Gamma_{AB}$ generate the gauge algebra, where $\Gamma_{A_1\cdots A_n}$ denotes the antisymmetrised product of $\Gamma_{A_1},\ldots,\Gamma_{A_n}$ with unit weight, e.g. $\Gamma_{AB} = \frac{1}{2}(\Gamma_A \Gamma_B - \Gamma_B \Gamma_A)$, and $\Gamma_{A_1 \cdots A_n}=\Gamma_{[A_1}\cdots\Gamma_{A_n]}=\Gamma_{A_1}\cdots\Gamma_{A_n}$, where the last equality holds for distinct indices.

The invariant six-dimensional Levi-Civita tensor of the group is normalised so that $\epsilon_{abcd45}=\epsilon_{abcd}$. The Hodge dual acts on the coframe basis as $\star(\bbe^{a}\wedge\bbe^{b})=\frac12\epsilon^{ab}{}_{cd}\,\bbe^c\wedge\bbe^d$, with $\epsilon_{0123}=+1$, and $\star1=\frac1{4!}\epsilon_{abcd}\bbe^a\wedge\bbe^b\wedge\bbe^c\wedge\bbe^d$. The symbol $\on$ denotes evaluation in the gauge \eqref{ssb}. In the Lorentzian form $\eta_{ab}=\mathrm{diag}(-1,1,1,1)$, and $\star\star=-1$ on two-forms.

The two real forms serve different purposes. The spinor, its bilinears and the topology of the condensate are formulated in the Euclidean real form, in which a single spinor gives a real null pair. Couplings, field equations, effective theories and phenomenology are given in the Lorentzian real form. The two are related by the internal Wick rotation of Section~\ref{actions}, under which parity-odd couplings acquire a factor $i$.

\subsection{Spinors}
\label{section: spinors}

The spinor $\psi$ is a commuting classical field. We first show that a spinor of $\mathrm{SO}(2,4)$ does not give a real pair of null vectors, and then that one of the Euclidean real form does.

\subsubsection{Conformal Dirac spinors}
\label{spinors}

Let $\psi$ be an  8-column spinor. We define the conjugate as $\bar{\psi} = \psi^\dagger\Gamma$, where $\Gamma=\Gamma^0\Gamma^5\Gamma^6$. Then $i\bar{\psi}\psi$ is a real scalar and  $\bar{\psi}\Gamma^A\psi$ is a real vector, under an SO(2,4) transformation given by an orthonormal matrix with components $\Lambda^A{}_B$ and represented on spinors by the $8\times 8$ matrix $\Lambda$ such that 
\begin{equation}\label{spinorstrans}
\psi \rightarrow \Lambda\psi\,, \quad \bar{\psi} \rightarrow \bar{\psi}\Lambda^{-1}\,, \quad \Lambda^{-1} \Gamma^A \Lambda = \Lambda^A{}_B\Gamma^B\,.
\end{equation}
The consistency of this definition is verified by checking that $(\Gamma^A)^\dagger = \Gamma\Gamma^A\Gamma$, generalising the property $(\gamma^a)^\dagger = \gamma^0\gamma^a\gamma^0$ of the 4$\times$4 matrices. The transformation \eqref{spinorstrans} requires that $\Lambda^{-1} = -\Gamma\Lambda^\dagger\Gamma$, and this follows from the fact that the generators of $\Lambda$ satisfy $\Gamma(i\Gamma_{[A}\Gamma_{B]}/2)^\dagger\Gamma = -(i\Gamma_{[A}\Gamma_{B]}/2)$ as the direct consequence of $(\Gamma^A)^\dagger = \Gamma\Gamma^A\Gamma$. These properties hold in an arbitrary basis $\Gamma^A \rightarrow U^\dagger\Gamma^A U$, where $U$ is a unitary matrix. Consider the Weyl projections
\begin{equation}\label{projections}
\psi_\pm = \frac{1}{2}\left( \mathbb{1} \pm \Gamma^6\right)\psi\,,
\end{equation}
where $\mathbb{1}=\sigma^0\otimes\sigma^0\otimes\sigma^0$. Then $\bar{\psi}\psi = \bar{\psi}_+\psi_+ + \bar{\psi}_-\psi_-$, whilst $\bar{\psi}_\pm\psi_\mp = 0$. We also find that $\bar{\psi}\Gamma^A\psi = \bar{\psi}_+\Gamma^A\psi_- +  \bar{\psi}_-\Gamma^A\psi_+$ whilst $\bar{\psi}_\pm\Gamma^A\psi_\pm = 0$. The two vectors $\phi^A_\pm =  \bar{\psi}_\mp\Gamma^A\psi_\pm$ are null, $\eta_{AB}\phi_\pm^A\phi^B_\pm =0$, but they are the complex conjugates of each other, $(\phi_\pm^A)^* = \phi^A_\mp$, and not real in general, so that their covariant derivatives would not define real coframes. The real and imaginary parts of $\phi_+^A$ are orthogonal and have the equal norms $\frac12\phi_+\cdot\phi_-$, so they span a spacelike or a timelike plane. The residual symmetry is therefore $\mathrm{SO}(2,2)$ or $\mathrm{SO}(4)$, never the Lorentz group $\mathrm{SO}(1,3)$. One SO(2,4) spinor therefore does not give a real pair of null vectors, which in Lorentzian signature would have to be postulated. 

\subsubsection{The Euclidean real form}
\label{section: so15}

For the $\mathrm{SO}(1,5)$ spinor basis we use the Euclidean Dirac matrices \eqref{gammaE} in the $8\times8$ matrices \eqref{Gammas}, so that $\Gamma^{(A}\Gamma^{B)}=\eta^{AB}$ with $\eta_{AB}=\mathrm{diag}(1,1,1,1,1,-1)$. The conjugate spinor $\bar{\psi}$ is $\psi^\dagger\Gamma$, where $\Gamma = \Gamma^6\Gamma^5$ is Hermitian, $\Gamma^\dagger=\Gamma$, and the crucial property is
that $(\Gamma^A)^\dagger = \Gamma\Gamma^A\Gamma$. For 4-dimensional spinors, $(\gamma^a)^\dagger = \gamma\gamma^a\gamma$ holds for $\gamma=\gamma^0$ in the Lorentzian case of Section~\ref{spinors}, whereas in the Euclidean case $\gamma = \gamma^4$ defines the conjugate spinor. Note that now $\gamma\gamma=\sigma^0\otimes\sigma^0$ and $\Gamma\Gamma=\mathbb{1}$, whereas in the previous case the signs were the opposite. It follows that the generators are now defined consistently with \eqref{spinorstrans} without the factor
of $i$,
\begin{subequations}
\begin{eqnarray}
\gamma_{ab} &  \equiv & \gamma_{[a}\gamma_{b]}\,, \\
\Gamma_{AB} & \equiv & \Gamma_{[A}\Gamma_{B]}\,.
\end{eqnarray}
\end{subequations}
A consistency check is that $\Gamma^{-1}\Lambda^\dagger\Gamma = \Lambda^{-1}$, where $\Lambda = \exp{\lambda^{AB}\Gamma_{AB}/4}$ is a transformation parameterised by $\lambda^{AB}$. For an infinitesimal transformation, $\Lambda \approx \mathbb{1} + \lambda^{AB}\Gamma_{AB}/4$, the Clifford algebra gives the matrix $\Lambda^A{}_B$ in \eqref{spinorstrans} as $\Lambda^A{}_B \approx \delta^A{}_B + \lambda^A{}_B$. The Weyl projections
\eqref{projections} are also now constructed in terms of the matrix $\Gamma^6$. We then verify that
\begin{subequations}
\begin{eqnarray}
\bar{\psi}\psi & = &  \bar{\psi}_+\psi_+ +  \bar{\psi}_-\psi_- \in \mathbb{R}\,, \\
\bar{\psi}_\pm{\psi}_\mp & = & 0\,, \quad
\bar{\psi}_\pm\Gamma^A{\psi}_\pm  =  0\,.
\end{eqnarray}
\end{subequations}
We can now define the two independent real null vectors,
\begin{subequations}
\begin{eqnarray}
\phi^A_\pm &  \equiv &  \bar{\psi}_\mp\Gamma^A\psi_\pm \in \mathbb{R}\,, \\
\eta_{AB}\phi_\pm^A\phi^B_\pm & = & 0\,.
\end{eqnarray}
\end{subequations}
An alternative basis is given by the linear combinations,
\begin{subequations}
\label{vectors}
\begin{eqnarray}
\Phi^A  & \equiv &  \frac{1}{2}\left( \phi^A_- + \phi^A_+\right)  = \frac{1}{2}\bar{\psi}\Gamma^A\psi \,, \\
\Psi^B  & \equiv &  \frac{1}{2}\left( \phi^B_-  - \phi^B_+\right)\,.
\end{eqnarray}
\end{subequations}
It follows from these definitions that
\begin{subequations}
\begin{eqnarray}
\Phi^A\Psi_A & = & 0\,, \\
\Phi^A\Phi_A & = & -\Psi^B\Psi_B = \frac{1}{2}\eta_{AB}\phi_+^A\phi^B_-\,.
\end{eqnarray}
\end{subequations}
The two vectors \eqref{vectors} are therefore orthogonal. If one of them is time-like, the other is space-like.
Their norms are fixed by the scalar $\rho\equiv\Phi^A\Phi_A=-\Psi^A\Psi_A=\frac12\phi_+^A\phi_{-A}$. In the present $\mathfrak{so}(1,5)$ case it can be written in terms of two scalar bilinears\footnote{Both sides are gauge invariant, and every spinor with $\rho\neq0$ is gauge-equivalent to the representative \eqref{representative}, on which \eqref{rhofierz} holds by inspection. For an anticommuting spinor, $\phi_\pm^A$ would not be null and $\rho$ would be indefinite.},
\begin{equation}\label{rhofierz}
\rho=\left\vert q_1\right\vert^2+\left\vert q_2\right\vert^2\,,\qquad
q_1\equiv\bar\psi_-\psi_-\,,\qquad q_2\equiv\psi_+^{\rm T}C\,\psi_-\,,
\end{equation}
where $C=\Gamma^0\Gamma^2\Gamma^4$ satisfies $C\Gamma^AC^{-1}=(\Gamma^A)^{\rm T}$, $C^{\rm T}=-C$ and $C^\dagger C=\mathbb 1$. 

We distinguish the projections $\bar\psi_\pm$ of the row spinor $\bar\psi$ from the Dirac conjugates $\overline{\psi_\pm}$ of the projected column spinors,
\begin{equation}
 \psi_\pm=P_\pm\psi,\qquad
 \bar\psi_\pm\equiv\bar\psi P_\pm,\qquad
 \overline{\psi_\pm}\equiv(\psi_\pm)^\dagger\Gamma,
 \qquad
 P_\pm=\frac12(\mathbb{1}\pm\Gamma^6)\,.
\end{equation}
The relation between $\bar\psi_\pm$ and the actual Dirac conjugates
$\overline{\psi_\pm}$ is signature-dependent, as summarised
in Table~\ref{tab:chiral-conjugation}.

\begin{table}[h]
\centering
\caption{Chiral projections and Dirac conjugation in the two
signatures. Here $\bar\psi_\pm\equiv\bar\psi P_\pm$, whereas
$\overline{\psi_\pm}\equiv(\psi_\pm)^\dagger\Gamma$.}
\label{tab:chiral-conjugation}
\renewcommand{\arraystretch}{1.35}
\small
\begin{tabular}{@{}lcc@{}}
\toprule
&
${\rm SO}(2,4)$
&
${\rm SO}(1,5)$
\\
\midrule
Conjugation matrix
&
$\Gamma^0\Gamma^5\Gamma^6$
&
$\Gamma^6\Gamma^5$
\\
Relation to chirality
&
$[\Gamma,\Gamma^6]=0$
&
$\{\Gamma,\Gamma^6\}=0$
\\
Projected conjugate
&
$\overline{\psi_\pm}=\bar\psi_\pm$
&
$\overline{\psi_\pm}=\bar\psi_\mp$
\\
Scalar
&
$\overline{\psi_+}\psi_+
 +\overline{\psi_-}\psi_-$
&
$\overline{\psi_+}\psi_-
 +\overline{\psi_-}\psi_+$
\\
Vector
&
$\overline{\psi_+}\Gamma^A\psi_-
 +\overline{\psi_-}\Gamma^A\psi_+$
&
$\overline{\psi_+}\Gamma^A\psi_+
 +\overline{\psi_-}\Gamma^A\psi_-$
\\
Null bilinears
&
$\displaystyle
 \phi_\pm^A
 =\overline{\psi_\mp}\Gamma^A\psi_\pm
 \in\mathbb C$
&
$\displaystyle
 \phi_\pm^A
 =\overline{\psi_\pm}\Gamma^A\psi_\pm
 \in\mathbb R$
\\
Reality relation
&
$(\phi_\pm^A)^*=\phi_\mp^A$
&
$(\phi_\pm^A)^*=\phi_\pm^A$
\\
\bottomrule
\end{tabular}
\end{table}

\subsection{Symmetry breaking}
\label{symmetrybreaking}

The conformal symmetry is broken by two orthogonal vectors whose sum and difference are both null. For $\mathfrak{so}(1,5)$ they are the spinor bilinears \eqref{vectors}, whereas for $\mathfrak{so}(2,4)$ they have to be postulated. With the metrics of Section~\ref{section: notation} the two cases can be treated simultaneously.

\begin{figure}[t]
\centering
\includegraphics[width=0.48\textwidth]{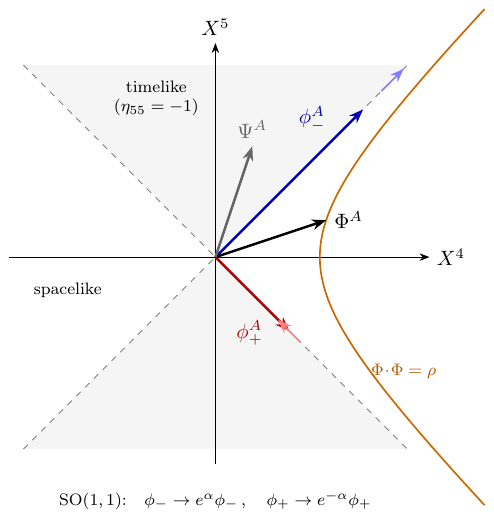}
\caption{The symmetry-breaking vectors in the $(X^4,X^5)$ plane in the gauge \eqref{ssb}. $\phi_\mp^A$ lie on the null lines. Half their sum, $\Phi^A$, is spacelike and lies on the hyperbola $\Phi\cdot\Phi=\rho$, and half their difference, $\Psi^A$, is timelike. The residual $\mathrm{SO}(1,1)$ rescales $\phi_\mp$ oppositely, leaves $\rho$ fixed and moves $\Phi^A$ along the hyperbola.}
\label{fig:nullplane}
\end{figure}

In the Euclidean formulation, every spinor with $\rho\neq0$ is gauge-equivalent to\footnote{$\mathrm{Spin}(1,5)\simeq\mathrm{SL}(2,\mathbb H)$ acts transitively on non-zero $\psi_+$, and the stabiliser of $\psi_+$ moves $\psi_-$ freely except for the invariant $q$, so that two spinors with the same $q\neq0$ are gauge-equivalent.} $\psi \on (a,b,0,c,0,0,0,0)^T$ with $a,b,c\in\mathbb C$, for which $q_1=\bar a b$ and $q_2=ac$. The two null vectors are then
\begin{subequations}
\label{ssb}
\begin{eqnarray}
\phi_-^A & \on & \phi_-\,(0,0,0,0,1,1)\,, \\
\phi_+^A & \on & \phi_+\,(0,0,0,0,1,-1)\,,
\end{eqnarray}
\end{subequations}
with $\phi_-=\lvert b\rvert^2+\lvert c\rvert^2$ and $\phi_+=\lvert a\rvert^2$, so that $\rho=\phi_+\phi_-$, and the vectors \eqref{vectors} are $\Phi^A\on\frac12(0,0,0,0,\phi_-+\phi_+,\phi_--\phi_+)$ and $\Psi^A\on\frac12(0,0,0,0,\phi_--\phi_+,\phi_-+\phi_+)$. In the Euclidean theory $\phi_\pm\geq0$ (Fig.~\ref{fig:nullplane}). In the Lorentzian formulation, we lack the underlying description in terms of a single spinor field, but one could nevertheless postulate the null pair as in \eqref{ssb}, and then $\phi_\pm$ could have either sign.
The internal Wick rotation leaves the null plane unchanged, so $\phi_\pm\geq0$ carries over from the Euclidean form.
In both cases the gauge \eqref{ssb} is reached by a local transformation, but the equivalence breaks down at the degenerate configurations of Section~\ref{section: phases}.

The conformal connection $\bomega^A{}_B$ defines the covariant derivative $\bDiff$, which preserves $\eta_{AB}$ and $\epsilon_{ABCDEF}$ since $\bomega^{AB} = - \bomega^{BA}$. On a $p$-form $\bX^A{}_B$ it acts as
\begin{equation}
\bDiff \bX^A{}_B = \bdiff\bX^A{}_B + \bomega^A{}_C\wedge\bX^C{}_B - \bomega^C{}_B\wedge\bX^A{}_C\,.
\end{equation}
Thus, the covariant derivatives of the two null vectors \eqref{ssb} are
\begin{subequations}
\label{Dnull}
\begin{eqnarray}
\bDiff\phi_-^A & \on & (2\btheta^a,\ \bDlor,\ \bDlor)\,\phi_-\,, \\
\bDiff\phi_+^A & \on & (2\bvartheta^a,\ \bDlor,\ -\bDlor)\,\phi_+\,,
\end{eqnarray}
\end{subequations}
with
\begin{equation}
\btheta^a \equiv \frac{1}{2}\left( \bomega^a{}_4 + \bomega^a{}_5\right)\,, \qquad
\bvartheta^a \equiv \frac{1}{2}\left( \bomega^a{}_4 - \bomega^a{}_5\right)\,, \qquad
\bDlor \phi_\pm = \bdiff\phi_\pm \mp \bomega\phi_\pm\,,
\end{equation}
where $\bomega \equiv \bomega^4{}_5 = \bomega^5{}_4$ is the Weyl gauge field and $\bDlor$ is the Weyl-covariant derivative. The scalars $\phi_\pm$ have the opposite Weyl weights $w=\pm1$, and on a form $\bX^a$ of weight $w$,
\be\label{weylD}
\bDlor\bX^a=\bdiff\bX^a+\bomega^a{}_b\wedge\bX^b-w\,\bomega\wedge\bX^a\,.
\ee
The symmetry breaking pattern \eqref{ssb} leaves the group of 4-dimensional (pseudo)rotations intact. The boosts in the $(4,5)$ plane act as dilatations. They rescale $\phi_-$ and $\phi_+$ oppositely and leave $\rho$ invariant. They do not leave the null pair invariant, but they preserve the form \eqref{ssb}, which fixes only the directions of the two null vectors. The residual symmetry of the gauge \eqref{ssb} is thus the 7-parameter Weyl group. 

\begin{figure*}[t]
\centering
\includegraphics[width=\textwidth]{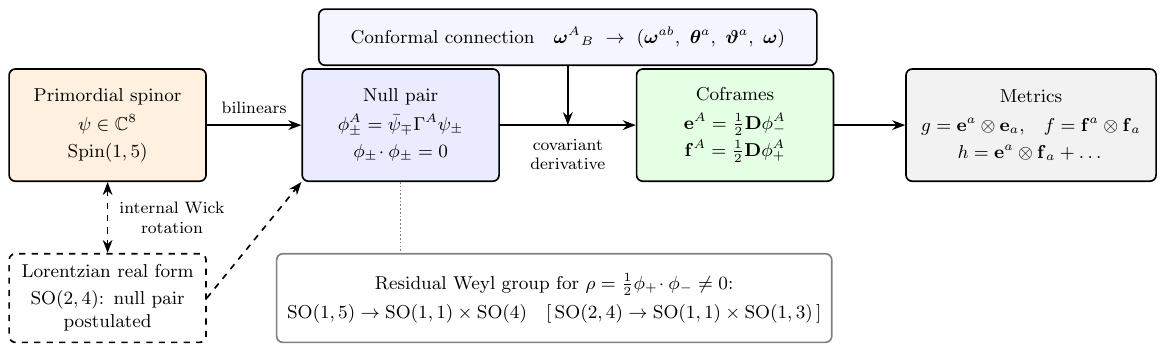}
\caption{From the primordial spinor to spacetime geometry. In the $\mathrm{Spin}(1,5)$ theory the spinor $\psi$ defines a real null pair $\phi^A_\pm$. Together with the conformal connection, this pair defines the composite coframes $\bbe^A,\bbf^A$ and the metrics $g,h,f$. For $\rho\neq0$ the residual symmetry is the Weyl group $\mathrm{SO}(1,1)\times\mathrm{SO}(4)$. In the Wick-rotated real form, $\mathrm{SO}(2,4)$, the bilinears are complex, so a real null pair has to be postulated.}
\label{fig:chain}
\end{figure*}

\subsection{Frames and metrics}
\label{section: frames and metrics}
To proceed towards spacetime geometry, we need coframes, which the principal bundle alone does not provide. The covariant derivatives of the two null vectors define two coframes (Fig.~\ref{fig:chain}),
\begin{subequations}
\label{newbasis}
\begin{eqnarray}
{\bbe}^A & \equiv & \frac{1}{2}\bDiff\phi_-^A \on ( \btheta^a,  \frac{1}{2}\bDlor, \frac{1}{2}\bDlor) \phi_-\,, \\
{\bbf}^A & \equiv & \frac{1}{2}\bDiff\phi_+^A \on  ( \bvartheta^a,  \frac{1}{2}\bDlor, -\frac{1}{2}\bDlor) \phi_+\,,
\end{eqnarray}
\end{subequations}
and these define 4-dimensional metrics as usual,
\begin{subequations}
\label{newmetrics}
\begin{eqnarray}
g & \on & \bbe^a\otimes\bbe_a\,, \\
h & \on & \bbe^a\otimes\bbf_a + \frac{1}{2}\bDlor\phi_-\otimes\bDlor\phi_+\,, \\
f & \on & \bbf^a\otimes\bbf_a\,,
\end{eqnarray}
\end{subequations}
where the ``mixed'' metric contains an extra contribution and only its symmetrisation is a proper metric.

\subsection{Curvatures and torsions}
\label{section: Curvatures and torsions}
The conformal curvature 2-form is defined by 
\begin{equation}
\bF^A{}_B \equiv 
\bdiff\bomega^A{}_B +\bomega^A{}_C\wedge\bomega^C{}_B
\end{equation}
and can be decomposed as
\begin{subequations}
\begin{eqnarray}
\bF^a{}_b & = & \bR^a{}_b - 2\btheta^a\wedge\bvartheta_{b} + 2\btheta_b\wedge\bvartheta^a\,, \\
\bF^a{}_4 & = & \bdiff\bomega^a{}_4 + \bomega^a{}_b\wedge\bomega^b{}_4\ - \bomega\wedge\bomega^a{}_5\,, \\
\bF^a{}_5 & = & \bdiff\bomega^a{}_5 + \bomega^a{}_b\wedge\bomega^b{}_5 - \bomega\wedge\bomega^a{}_4\,, \\
\bF^4{}_5 & = & \bdiff\bomega + 2\btheta^a\wedge\bvartheta_a \equiv \bF\,,
\end{eqnarray}
\end{subequations}
where the curvature of the Lorentz spin connection $\bomega^a{}_b$ is denoted as 
\begin{equation}
\bR^a{}_b \equiv \bdiff\bomega^a{}_b +\bomega^a{}_c\wedge\bomega^c{}_b\,.
\end{equation}
The torsions of the frame fields are now
\begin{subequations}
\begin{eqnarray}
\bT^A & \equiv & \bDiff\bbe^A = \tfrac12\bDiff\bDiff\phi^A_- \on \frac{1}{2}\left( \bF^A{}_4 + \bF^A{}_5\right)\phi_- = (\bT^a, \frac{\phi_-}{2}\bF, \frac{\phi_-}{2}\bF)\,, \\
\bS^A & \equiv & \bDiff\bbf^A = \tfrac12\bDiff\bDiff\phi^A_+ \on \frac{1}{2}\left( \bF^A{}_4 - \bF^A{}_5\right)\phi_+ = (\bS^a,-\frac{\phi_+}{2}\bF, \frac{\phi_+}{2}\bF)\,,
\end{eqnarray}
\end{subequations}
where the 4-dimensional components are 
\begin{subequations}
\begin{eqnarray}
\bT^a & \equiv & \phi_-\bDlor\btheta^a = \bDlor\bbe^a + \btheta^a\wedge \bDlor\phi_- = \bdiff\bbe^a + \bomega^a{}_b\wedge\bbe^b - \bomega\wedge\bbe^a + \btheta^a\wedge\bdiff\phi_- \,, \\
\bS^a & \equiv & \phi_+\bDlor\bvartheta^a = \bDlor\bbf^a + \bvartheta^a\wedge \bDlor\phi_+ = \bdiff\bbf^a + \bomega^a{}_b\wedge\bbf^b + \bomega\wedge\bbf^a + \bvartheta^a\wedge\bdiff\phi_+  \,.
\end{eqnarray}
\end{subequations}
The 4-dimensional coframe fields and thus their torsions have zero Weyl weights, but the $\btheta^a$ and the $\bvartheta^a$ have the opposite nontrivial Weyl weights. This assignment is consistent, since we can consider that $\bbe^a = \phi_-\btheta_+^a$ and $\bbf^a = \phi_+\bvartheta_-^a$, where we have indicated the weights explicitly. The Bianchi identities are collected in Appendix~\ref{app: gauge}.

\subsection{Relation to tractor calculus}
\label{section: tractors}

The construction has a direct counterpart in the tractor calculus of conformal geometry~\cite{BaileyEastwoodGover:1994,CapSlovak:2009}. A dictionary between the two lets us use known tractor results, in particular the characterisation of Einstein metrics by parallel tractors, and shows in what sense the present theory is a dynamical tractor theory.

On a conformal four-manifold the standard tractor bundle is a rank-six vector bundle whose metric has signature $(1,5)$ in the Riemannian and $(2,4)$ in the Lorentzian case, those of the two real forms introduced above. The bundle carries a canonical null section $X^A$. The normal tractor connection $\nabla$ is the unique connection that the conformal class determines by requiring that its curvature has no torsion and no Ricci part, so that only the Weyl and Cotton tensors remain, in analogy to the Levi-Civita connection, which is fixed by vanishing torsion. The derivative of the canonical tractor is the soldering form, $\nabla X^A=Z^A{}_a\bbe^a$, where $Z^A{}_a$ embeds the tangent directions into the tractor bundle. A choice of metric in the conformal class adds a second null tractor $Y^A$ with $X\cdot Y=1$ and $\nabla Y^A=\boldsymbol P^aZ^A{}_a$, where $\boldsymbol P^a=P^a{}_b\bbe^b$ is the Schouten one-form, $P_{ab}=\frac12(R_{ab}-\frac16Rg_{ab})$.

In the gauge \eqref{ssb} the dictionary is $\phi_-^A\leftrightarrow X^A$, $\phi_+^A\leftrightarrow Y^A$, $\bbe^A\leftrightarrow\nabla X^A$ and $\bbf^A\leftrightarrow\nabla Y^A$, with $Z^A{}_a=\delta^A_a$ and with $\rho$ fixing the normalisation of the pair. By \eqref{newbasis} the correspondence is exact when $\bDlor\phi_\pm=0$, since $\bbe^A$ and $\bbf^A$ then have only the four-dimensional components $\bbe^a$ and $\bbf^a$. If in addition $\bDiff$ coincides with the normal tractor connection, the second coframe is the Schouten form, $\bbf^a=\rho\boldsymbol P^a/2$.

The residual symmetries follow the same hierarchy. The null line of $\phi_-$ is stabilised by the parabolic subgroup $\mathrm{CO}(4)\ltimes\mathbb R^4$, the structure group of conformal geometry. The two null lines spanned by $\phi_\pm$ are stabilised by $\mathrm{CO}(4)\simeq\mathrm{SO}(1,1)\times\mathrm{SO}(4)$, the Weyl group, and the normalised pair only by $\mathrm{SO}(4)$. In parabolic geometry a null line field complementary to that of $X$ is called a Weyl structure. It splits a tractor connection into a Weyl connection and two one-forms valued in the tangent directions, here $\bDlor$ and the transvections $\btheta^a$ and $\bvartheta^a$. The null pair thus defines a dynamical Weyl structure, and its normalisation also selects a scale, that is, a metric in the conformal class.

Einstein metrics have a simple tractor meaning. For constant $\lambda \neq 0$, consider $\mathcal I^A=\phi_+^A-\lambda\phi_-^A$. Its covariant derivative is $\bDiff\mathcal I^A=2(\bbf^A-\lambda\bbe^A)$, and by \eqref{newbasis} it vanishes if and only if $\bbf^a=\lambda\bbe^a$ and $\bDlor\phi_+=\bDlor\phi_-=0$, that is, if the coframes are proportional, the condensate $\rho$ is constant and the one-form $\bsigma$ introduced in Section~\ref{section: sectors} vanishes. The parallel tractor has $\mathcal I\cdot\mathcal I=-4\lambda\rho$. For dynamical $\lambda$ the proportional coframes $\bbf^a=\lambda\bbe^a$ impose the weaker condition $P^A{}_B\bDiff\mathcal I^B=0$, where $P^A{}_B$ projects onto the complement of the null plane. The tractor $\mathcal I^A$ is then transversally parallel, since its derivative lies in the null plane. For the normal tractor connection, parallel standard tractors characterise the Einstein metrics in a conformal class, with the cosmological constant fixed by $\mathcal I\cdot\mathcal I$~\cite{Gover:2010}. Here the connection is dynamical and need not be the normal tractor connection. Section~\ref{section: einstein branch} shows that the field equations nevertheless make the metric Einstein whenever a parallel tractor and a constant condensate solve them. In twistor language $\mathcal I$ plays the role of the infinity twistor, which vanishes in norm for flat space and has non-zero norm for a non-zero cosmological constant~\cite{PenroseMacCallum:1972}. The spinor $\psi$ is likewise a local twistor of the Euclidean real form, and $\phi_\pm$ realise tractors as twistor bilinears~\cite{AttardFrancois:2016,Francois:2019}.

Tractor calculus takes the conformal class, the canonical tractor and the normal tractor connection as given. Here the null pair and the connection are independent fields, and the soldering, normality and the choice of a scale hold only on solutions of particular sectors. In this sense the present framework is a dynamical tractor theory. In the first-order formulation of Ref.~\cite{HerfrayScarinci:2022} the canonical tractor $X$ is fixed, while the connection, the soldering form and a scale tractor $\mathcal I$ are varied, and every solution is Einstein. Here the counterpart $\phi_-$ of $X$ is itself dynamical and the soldering form is its covariant derivative, so that Einstein geometry is one sector of a theory that also admits pregeometric phases. Since the fields are the null tractors $X$ and $Y$ themselves, the soldering $\nabla X$ and the Schouten form $\nabla Y$ appear separately as $\bbe^A$ and $\bbf^A$, and the Einstein condition is linear in the fields.

\section{Action, phases and variational principles}
\label{section: action}
The fields of Section~\ref{section: theory} admit a finite list of invariant four-forms. We give this list in subsection \ref{actions}, describe the phases of the condensate that it implies in \ref{section: phases}, and show that the possible choices of variational variables are equivalent in \ref{variational}.

\subsection{Action densities}
\label{actions}

Without the symmetry-breaking fields, we can construct only one invariant 4-form 
\begin{equation}\label{topological}
\bF^{AB}\wedge\bF_{AB} \on \bR^{ab}\wedge\bR_{ab} - \frac{8}{\phi_-\phi_+}\left(\bbe^a\wedge\bbf^b\wedge\bR_{ab} - \bT^a\wedge\bS_a\right)
- \frac{8}{\left(\phi_-\phi_+\right)^2}\bbe^a\wedge\bbe^b\wedge\bbf_a\wedge\bbf_b
- 2\bF\wedge\bF\,.
\end{equation}
The right-hand side is the form that the invariant assumes in the symmetry-broken phase. The invariant is topological as a whole, but its terms on the right-hand side are not all separately topological. The Pontryagin form $\bR^{ab}\wedge\bR_{ab}$ is, whereas the algebraic term $\bbe^a\wedge\bbe^b\wedge\bbf_a\wedge\bbf_b$, for example, contains contributions without any derivatives and cannot be a total derivative on its own.

We consider actions in which the spinor enters only through the null pair $\phi_\pm^A$. In the broken phase the null pair supplies further invariants. Table~\ref{tab:invariants} summarises them. Together with \eqref{topological} they form, up to total derivatives, a basis of 23 independent invariant four-forms: 9 parity-even, those containing $\epsilon_{ABCDEF}$, and 14 parity-odd. The rest of this subsection derives them and gives their broken-phase forms.

The parity of an invariant also fixes how its coupling enters the Euclidean theory. The internal Wick rotation of the $A=0$ direction, which maps $\mathrm{Spin}(1,5)$ to $\mathrm{Spin}(2,4)$, multiplies $\epsilon_{ABCDEF}$ by $i$ and leaves contractions with $\eta_{AB}$ real, while $e^{iS}$ becomes $e^{-S_E}$. The couplings are real in the Lorentzian real form. In the Euclidean form the parity-even terms then give a real action, and the parity-odd terms enter with a factor $i$, as a topological $\theta$-term or the Holst term does. This is the conventional choice, and we give all couplings, signs and effective theories in the Lorentzian real form. The Wick rotation requires a choice of time direction. In the $\mathrm{Spin}(4)$ theory of Ref.~\cite{KoivistoZhengZlosnik:2025} it is selected dynamically, but here we do not address its implementation.

\begin{table}[t]
\caption{The invariant four-forms of the theory. $\boldsymbol{X}^A,\boldsymbol{Y}^A\in\{\bbe^A,\bbf^A\}$, and $\epsilon_{\Phi\Psi ABCD}\equiv\epsilon_{ABCDEF}\Phi^E\Psi^F$. The degree is that in the null pair.}
\label{tab:invariants}
\renewcommand{\arraystretch}{1.3}
\begin{ruledtabular}
\begin{tabular}{llccc}
Family & Four-forms & Parity & Degree & Number \\
\hline
Topological & $\bF^{AB}\wedge\bF_{AB}$ & $-$ & 0 & 1 \\
Gauss--Bonnet & $\boldsymbol{\mathcal G}=\epsilon_{\Phi\Psi ABCD}\bF^{AB}\wedge\bF^{CD}$ & $+$ & 2 & 1 \\
Holst & $\boldsymbol{\mathcal H}_{0,1,2}=\boldsymbol{X}^A\wedge \boldsymbol{Y}^B\wedge\bF_{AB}$ & $-$ & 2 & 3 \\
Palatini & $\boldsymbol{\mathcal P}_{0,1,2}=\epsilon_{\Phi\Psi ABCD}\boldsymbol{X}^A\wedge \boldsymbol{Y}^B\wedge\bF^{CD}$ & $+$ & 4 & 3 \\
Weyl & $\boldsymbol{\mathcal W}=\Phi_A\Phi_B\bT^A\wedge\bT^B$ & $-$ & 4 & 1 \\
Torsion-linear & $\boldsymbol{\mathcal K}_{1,\dots,7}=(\phi_+\cdot\bbe\ \text{or}\ \phi_-\cdot\bbf)\wedge \boldsymbol{X}^B\wedge(\bT_B\ \text{or}\ \bS_B)$ & $-$ & 4 & 7 \\
Mixed & $\widetilde{\boldsymbol{\mathcal V}}=\bbe^A\wedge\bbe^B\wedge\bbf_A\wedge\bbf_B$, $\boldsymbol{\mathcal O}=(\phi_+\cdot\bbe)\wedge(\phi_-\cdot\bbf)\wedge\bbe^C\wedge\bbf_C$ & $-$ & 4, 6 & 2 \\
Bimetric & $\boldsymbol{\mathcal V}_{0,\dots,4}=\epsilon_{\Phi\Psi ABCD}\boldsymbol{X}^A\wedge \boldsymbol{X}^B\wedge \boldsymbol{X}^C\wedge \boldsymbol{X}^D$ & $+$ & 6 & 5 \\
\end{tabular}
\end{ruledtabular}
\end{table}

We have three ``Holst-type''~\cite{Holst:1996}  top form invariants
\begin{subequations}
\label{holstseries}
\begin{eqnarray}
\boldsymbol{\mathcal{H}}_0=\bbe^A\wedge\bbe^B\wedge\bF_{AB} & \on & \bbe^a\wedge\bbe^b\wedge\bR_{ab} - 2\phi^{-1}_-\bDlor{\phi_-}\wedge\bbe^a\wedge\bT_a\,, \\
\boldsymbol{\mathcal{H}}_1=\bbe^A\wedge\bbf^B\wedge\bF_{AB} & \on &\bbe^a\wedge\bbf^b\wedge\bR_{ab}  - \frac{1}{2}\bDlor\phi_-\wedge\bDlor\phi_+\wedge\bF \nonumber \\
& - & \phi^{-1}_-\bDlor\phi_-\wedge\bbf^a\wedge\bT_a
- \phi^{-1}_+\bDlor\phi_+\wedge\bbe^a\wedge\bS_a + \frac{2}{\phi_-\phi_+}\bbe^a\wedge\bbe^b\wedge\bbf_a\wedge\bbf_b\,, \label{holstmixed} \\
\boldsymbol{\mathcal{H}}_2=\bbf^A\wedge\bbf^B\wedge\bF_{AB} & \on & \bbf^a\wedge\bbf^b\wedge\bR_{ab} - 2\phi^{-1}_+\bDlor{\phi_+}\wedge\bbf^a\wedge\bS_a\,, \
\end{eqnarray}
\end{subequations}
as well as the three ``Palatini-type'' top forms
\begin{subequations}
\label{palatini}
\begin{eqnarray}
\boldsymbol{\mathcal{P}}_0=\epsilon_{ABCDEF}\Phi^E\Psi^F\bbe^A\wedge\bbe^B\wedge\bF^{CD} & \on & \epsilon_{abcd}\left(\phi_-\phi_+\bbe^a\wedge\bbe^b\wedge\bR^{cd}
- 4\bbe^a\wedge\bbe^b\wedge\bbe^c\wedge\bbf^d\right)\,,   \label{pala1} \\
\boldsymbol{\mathcal{P}}_1=\epsilon_{ABCDEF}\Phi^E\Psi^F\bbe^A\wedge\bbf^B\wedge\bF^{CD} & \on &  \epsilon_{abcd}\left(\phi_-\phi_+\bbe^a\wedge\bbf^b\wedge\bR^{cd}
- 4\bbe^a\wedge\bbe^b\wedge\bbf^c\wedge\bbf^d\right)\,,  \label{pala2} \\
\boldsymbol{\mathcal{P}}_2=\epsilon_{ABCDEF}\Phi^E\Psi^F\bbf^A\wedge\bbf^B\wedge\bF^{CD} & \on &  \epsilon_{abcd}\left(\phi_-\phi_+\bbf^a\wedge\bbf^b\wedge\bR^{cd}
- 4\bbe^a\wedge\bbf^b\wedge\bbf^c\wedge\bbf^d\right)\,.  \label{pala3}
\end{eqnarray}
\end{subequations}
The invariant quadratic in the curvature is of Gauss--Bonnet type,
\begin{equation}\label{pala4}
\boldsymbol{\mathcal G}=\epsilon_{ABCDEF}\Phi^E\Psi^F\bF^{AB}\wedge\bF^{CD} \on \epsilon_{abcd}\left( \phi_-\phi_+ \bR^{ab}\wedge\bR^{cd} - 8\bbe^a\wedge\bbf^b\wedge\bR^{cd} + \frac{16}{\phi_-\phi_+}\bbe^a\wedge\bbe^b\wedge\bbf^c\wedge\bbf^d\right)\,.
\end{equation}

Contracting the symmetry-breaking vectors with the torsions gives four
scalar two-forms. They are algebraically dependent already before fixing
the symmetry: $\Phi_A\bT^A
=-\Psi_A\bT^A
=-\Phi_A\bS^A
=-\Psi_A\bS^A
=\frac14\phi_{+A}\bF^A{}_B\phi_-^B \on \frac{\phi_-\phi_+}{2}\bF$. 
Consequently, all formal contractions that wedge two of these forms together
coincide up to an overall sign and define only one independent
four-form.  A convenient representative is
\begin{equation}\label{convrep}
\boldsymbol{\mathcal{W}}=\Phi_A\Phi_B\bT^A\wedge\bT^B \on \frac{\left( \phi_-\phi_+\right)^2}{4}\bF\wedge\bF\,.
\end{equation}
\begin{subequations}
Noting that the 1-forms $\phi_-^A\bbe_A=\phi_+^B\bbf_B=0$, whilst
$\phi_+^A\bbe_A = \phi_+\bDlor\phi_-$ and
$\phi_-^A\bbf_A = \phi_-\bDlor\phi_+$, one obtains seven independent
four-forms linear in the torsions:
\begin{eqnarray}
\boldsymbol{\mathcal{K}}_1=\phi_+^A\bbe_A\wedge\bbe^B\wedge\bT_B
& \on &
\phi_+\bDlor\phi_-\wedge\bbe^a\wedge\bT_a\,, \label{formA}
\\
\boldsymbol{\mathcal{K}}_2=\phi_-^A\bbf_A\wedge\bbe^B\wedge\bT_B
& \on &
\phi_-\bDlor\phi_+\wedge\bbe^a\wedge\bT_a\,,  \label{formB}
\\
\boldsymbol{\mathcal{K}}_3=\phi_+^A\bbe_A\wedge\bbf^B\wedge\bS_B
& \on &
\phi_+\bDlor\phi_-\wedge\bbf^a\wedge\bS_a\,,  \label{formC}
\\
\boldsymbol{\mathcal{K}}_4=\phi_-^A\bbf_A\wedge\bbf^B\wedge\bS_B
& \on &
\phi_-\bDlor\phi_+\wedge\bbf^a\wedge\bS_a\,,  \label{formD}
\\
\boldsymbol{\mathcal{K}}_5=\phi_+^A\bbe_A\wedge\bbf^B\wedge\bT_B
& \on &
\phi_+\bDlor\phi_-\wedge\bbf^a\wedge\bT_a
+\frac{\phi_-\phi_+}{2}
 \bDlor\phi_-\wedge\bDlor\phi_+\wedge\bF\,,
\label{formE}
\\
\boldsymbol{\mathcal{K}}_6=\phi_-^A\bbf_A\wedge\bbf^B\wedge\bT_B
& \on &
\phi_-\bDlor\phi_+\wedge\bbf^a\wedge\bT_a\,,
\label{formF}
\\
\boldsymbol{\mathcal{K}}_7=\phi_+^A\bbe_A\wedge\bbe^B\wedge\bS_B
& \on &
\phi_+\bDlor\phi_-\wedge\bbe^a\wedge\bS_a\,.
\label{formG}
\end{eqnarray}
\end{subequations}
The remaining candidate contraction differs from these by a total derivative,
\begin{equation}
\phi_-^A\bbf_A\wedge\bbe^B\wedge\bS_B
=\boldsymbol{\mathcal{K}}_5+\boldsymbol{\mathcal{K}}_6-\boldsymbol{\mathcal{K}}_7
+\bd\big(\bd\rho\wedge\bbe^B\wedge\bbf_B\big)\,,
\end{equation}
and since $\bd\rho\wedge\bd\rho=0$ this holds also with a coefficient $c(\rho)$.
Hence this torsion-linear family contains seven, not eight, independent
forms up to total derivatives.

Finally, we can construct the five ``bimetric'' densities
\begin{subequations}
\label{bimetric}
\begin{eqnarray}
\boldsymbol{\mathcal{V}}_0=\epsilon_{ABCDEF}\Phi^E\Psi^F\bbe^A\wedge\bbe^B\wedge\bbe^C\wedge\bbe^D & \on &\epsilon_{abcd} \phi_-\phi_+\bbe^a\wedge\bbe^b\wedge\bbe^c\wedge\bbe^d\,, \\
\boldsymbol{\mathcal{V}}_1=\epsilon_{ABCDEF}\Phi^E\Psi^F\bbe^A\wedge\bbe^B\wedge\bbe^C\wedge\bbf^D & \on & \epsilon_{abcd}\phi_-\phi_+\bbe^a\wedge\bbe^b\wedge\bbe^c\wedge\bbf^d\,, \\
\boldsymbol{\mathcal{V}}_2=\epsilon_{ABCDEF}\Phi^E\Psi^F\bbe^A\wedge\bbe^B\wedge\bbf^C\wedge\bbf^D & \on & \epsilon_{abcd}\phi_-\phi_+\bbe^a\wedge\bbe^b\wedge\bbf^c\wedge\bbf^d\,, \label{bimetric3} \\
\boldsymbol{\mathcal{V}}_3=\epsilon_{ABCDEF}\Phi^E\Psi^F\bbe^A\wedge\bbf^B\wedge\bbf^C\wedge\bbf^D & \on & \epsilon_{abcd}\phi_-\phi_+\bbe^a\wedge\bbf^b\wedge\bbf^c\wedge\bbf^d\,, \\
\boldsymbol{\mathcal{V}}_4=\epsilon_{ABCDEF}\Phi^E\Psi^F\bbf^A\wedge\bbf^B\wedge\bbf^C\wedge\bbf^D & \on & \epsilon_{abcd}\phi_-\phi_+\bbf^a\wedge\bbf^b\wedge\bbf^c\wedge\bbf^d
\end{eqnarray}
\end{subequations}
plus the odd one
\begin{subequations}
\begin{equation}\label{oddone}
\widetilde{\boldsymbol{\mathcal V}}=\bbe^A\wedge\bbe^B\wedge\bbf_A\wedge\bbf_B \on \bbe^a\wedge\bbe^b\wedge\bbf_a\wedge\bbf_b  - \bDlor\phi_-\wedge \bDlor\phi_+\wedge\bbe^a\wedge\bbf_a\,
\end{equation}
and one additional four-form of a different type,
quadratic in the projected scalar one-forms and containing no torsion
\begin{equation}\label{formH}
\boldsymbol{\mathcal{O}}=\left(\phi_+^A\bbe_A\right)
 \wedge
\left(\phi_-^B\bbf_B\right)
 \wedge\bbe^C\wedge\bbf_C
\on
\phi_-\phi_+\,
\bDlor\phi_-\wedge\bDlor\phi_+
 \wedge\bbe^a\wedge\bbf_a\,.
\end{equation}
\end{subequations}
This completes the catalogue of 4-dimensional Lagrangians obtained from the conformal theory. In total we have 9 independent parity-even (those with $\epsilon_{ABCDEF}$: $\boldsymbol{\mathcal{P}}_{0,1,2}$, $\boldsymbol{\mathcal G}$, $\boldsymbol{\mathcal{V}}_{0\text{--}4}$) and 14 independent parity-odd invariants. 

The invariants differ in their degree in the null pair (Table~\ref{tab:invariants}). The null pair and the connection are dimensionless, so all couplings are pure numbers, and lengths are measured by the coframes themselves. A constant rescaling $\phi_\pm^A\to e^t\phi_\pm^A$ multiplies the coframes by $e^t$ and changes the unit of length, under which an invariant of degree $2k$ scales as $e^{2kt}$. Coefficients proportional to $\rho^{-k}$ make the action invariant under this rescaling, whereas polynomial coefficients break it, so that the condensate selects the unit and physical scales such as $\kappa\Lambda$ are fixed by the couplings.

Since the coefficients are arbitrary functions of $\rho$, invariants that differ only by such factors or by topological terms are counted once. There are no further independent invariant four-forms polynomial in $\phi_\pm^A$, $\bbe^A$, $\bbf^A$ and $\bF^{AB}$ up to total derivatives. The torsion-squared Lagrangians, for example, reduce, up to the Nieh-Yan topological invariants~\cite{NiehYan:1982}, to the Holst terms (\ref{holstseries})
\begin{subequations}
\label{torsion}
\begin{eqnarray}
\bdiff\left( \bbe^A\wedge\bT_A\right) & = & \bT^A\wedge\bT_A - \bbe^A\wedge\bbe^B\wedge\bF_{AB}\,, \\
\bdiff\left( \bbe^A\wedge\bS_A\right) & = & \bT^A\wedge\bS_A - \bbe^A\wedge\bbf^B\wedge\bF_{AB} = \bdiff\left( \bbf^A\wedge\bT_A\right)\,, \\
\bdiff\left( \bbf^A\wedge\bS_A\right) & = & \bS^A\wedge\bS_A - \bbf^A\wedge\bbf^B\wedge\bF_{AB}\,.
\end{eqnarray}
\end{subequations}
Therefore these torsion-squared Lagrangians are not included in our list.
Similarly, the cross-terms of the form $\phi^A\bT^B\wedge\bR_{AB}$, which do not appear in the above catalogue, are equal to the Holst terms (\ref{holstseries}) up to boundary terms.

\subsection{Phases of the spinor condensate}
\label{section: phases}

When the spinor vanishes, $\psi=0$, so do the null vectors $\phi_\pm^A$ and the coframes $\bbe^A$ and $\bbf^A$. For couplings that are regular at $\rho=0$, only the topological term $\bF^{AB}\wedge\bF_{AB}$ of \eqref{topological} survives. A phase in which the coframes degenerate is pregeometric as there the pseudo-Riemannian geometry of GR is absent. The configuration $\psi=0$ is the pregeometric ``ground state'' of the theory~\cite{Banados:2007ground,Banados:2008ebi}. There is no metric and there are no local degrees of freedom, which realises the unbroken phase of gravity~\cite{Witten:1988ze}. The order parameter of symmetry breaking is the pair of $\mathrm{Spin}(1,5)$-invariant complex scalars $q\equiv(q_1,q_2)\in\mathbb C^2\simeq\mathbb R^4$ of Eq.~\eqref{rhofierz}. The condensate $\rho=\vert q\vert^2$ is determined dynamically, as we show for the GR sector in Section~\ref{section: General relativity}. Since the vanishing of $q$ requires four independent real conditions, symmetry breaking is generic, and on a four-manifold the zeros of the condensate are generically isolated points. The spinor itself need not vanish there. We call these points defects.

\begin{figure*}[t]
\centering
\includegraphics[width=0.85\textwidth]{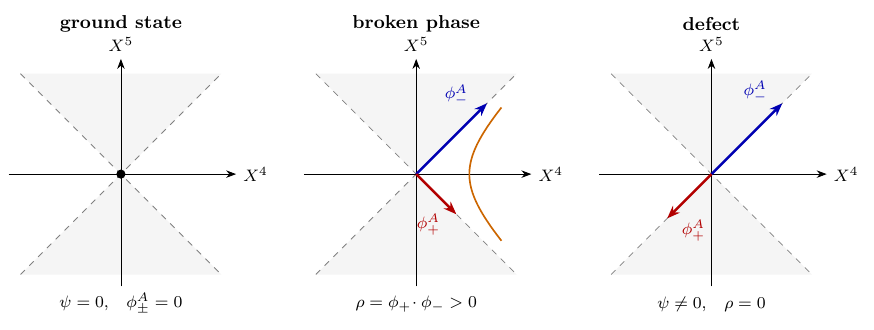}
\caption{The null pair in three of the states of Table~\ref{tab:phases}. The notation is the same as in Fig.~\ref{fig:nullplane}.}
\label{fig:phases}
\end{figure*}

At a defect the two null vectors $\phi_\pm^A$ become antiparallel. The split \eqref{ssb} into normal and transverse directions is lost, and the stabiliser $\mathrm{SO}(4)$ of the null pair is enhanced to $\mathrm{ISO}(4)$, which is the stabiliser of the single remaining null vector. The metric $g$ of Eq.~\eqref{newmetrics} is built from $\phi_-^A$ alone and can remain regular. In the models of Section~\ref{section: sectors}, however, the metric of GR is proportional to $\rho g$ and degenerates at the defect.
Near a generic defect the condensate vanishes quadratically, provided that the spinor is smooth. For an isotropic zero with a regular Euclidean metric $g$, at distance $r$ from the defect, the metric of GR takes the conical form
\begin{equation}
\rho g_{\mu\nu}\diff x^\mu\diff x^\nu\simeq r^2\lp\diff r^2+r^2\diff\Omega_3^2\rp=\diff u^2+4u^2\diff\Omega_3^2\,,\qquad u=\frac{r^2}{2}\,,
\end{equation}
whose Levi-Civita curvature diverges as $r^{-4}$, whereas $\bF^{AB}$ remains regular. Whether a defect appears regular or singular to matter thus depends on which metric matter couples to. In either case the defect is a regular configuration of the fundamental fields, not a singularity to be excised.
Table~\ref{tab:phases} summarises the states of the condensate, and Fig.~\ref{fig:phases} shows three of them. For a chiral spinor, $\psi_-=0$, the vector $\phi_-^A$ vanishes instead of becoming antiparallel to $\phi_+^A$, so that $g=0$ whereas the metric $f$ can be regular. Symmetry breaking and the emergence of geometry need not coincide: a constant null pair with $\rho>0$ and a flat connection has vanishing coframes, as in the last row of the table.

\begin{table}[t]
\caption{States of the spinor condensate.}
\label{tab:phases}
\begin{ruledtabular}
\begin{tabular}{llll}
 & condensate & symmetry & geometry\\
\hline
ground state & $\psi=0$ & $\mathrm{Spin}(1,5)$ & none, topological\\
broken phase & $\rho>0$ & $\mathrm{SO}(4)$ & two coframes\\
defect & $\rho=0$, $\psi_\pm\neq0$ & $\mathrm{ISO}(4)$ & $g$ regular, $\rho g$ degenerate\\
chiral & $\psi_-=0$ & $\mathrm{ISO}(4)$ & $g=0$, $f$ regular\\
broken, pregeometric & $\rho>0$, $\bDiff\phi_\pm^A=0$, $\bF^{AB}=0$ & $\mathrm{SO}(4)$ & none\\
\end{tabular}
\end{ruledtabular}
\end{table}

\begin{figure}[t]
\centering
\includegraphics[width=0.48\textwidth]{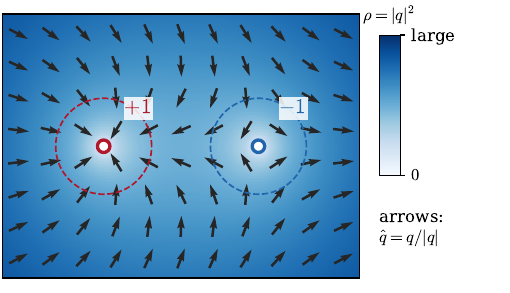}
\caption{Two-dimensional analogue of a pair of defects, for $q\in\mathbb C$ instead of $\mathbb C^2$. The shading shows the condensate $\rho=\vert q\vert^2$, from light at the two defects, where it vanishes, to dark, and the arrows show the direction $\hat q$, which winds in opposite senses around the two defects. In four dimensions the enclosing circles become three-spheres.}
\label{fig:defects}
\end{figure}

The defects are the four-dimensional counterparts of vortices of a complex scalar field in the plane (Fig.~\ref{fig:defects}). In analogy to the phase of a complex scalar which winds around a vortex, the direction $\hat q=q/\vert q\vert$ winds around a defect. The winding number is the degree of the map $\hat q:S^3\to S^3$ on a small three-sphere enclosing the defect. For a generic zero it is $+1$ or $-1$, according to whether $q$ preserves or reverses the local orientation~\cite{Milnor:1965}, so that parity exchanges defects of opposite winding.
The winding is a gauge-invariant integer of the spinor field, and its definition needs no metric. On a closed manifold the total charge vanishes, because the small spheres around the defects together bound a region in which $q\neq0$. Defects can therefore be created or annihilated in pairs of opposite winding, whereas a single defect cannot be removed by a continuous deformation. On an open manifold a net charge can be compensated by winding at infinity.

The winding distinguishes spinor configurations that the null pair does not. The vectors $\phi_\pm^A$ determine the magnitude of $q$ but not its direction (Section~\ref{section: so15}). Indeed, the space of null pairs with $\rho>0$ is homotopic to $S^4$, and $\pi_3(S^4)=0$. The actions of Section~\ref{actions} are therefore insensitive to the winding, which classifies spinor configurations topologically but does not enter the field equations. It can become physical through direct spinor couplings. An example is the term $\theta_q\int q^*\bOmega$, where $\bOmega$ is a normalised volume form on $\mathbb R^4$ supported near the origin. It measures the net winding and thus vanishes on a closed manifold. It is parity-odd and enters $e^{-S_E}$ as a phase, so that, like the $\theta$-term of QCD, it weights the topological sectors without changing the field equations.

In the Lorentzian picture a defect is an event at which the condensate vanishes. Classical topology change requires degenerate tetrads~\cite{Horowitz:1991qb}, which occur at the defects. This suggests cosmological scenarios in which the universe begins at a defect, where the Planck mass vanishes. The geometry of GR would have a beginning, but the underlying spinor and gauge fields would extend through it. Since parity exchanges defects of opposite winding, a Lorentzian geometry might distinguish the two members of a pair as a beginning and an end. However, whether the sign of the winding is related to the direction of time remains speculative.

\subsection{Variational principles}
\label{variational}

\begin{table}[t]
\centering
\caption{Action principles. The first three are locally equivalent wherever $\rho\neq0$. $N$ is the number of field components, and $N_{\rm red}$ the number on which the action depends once the algebraic constraints are solved.} 
\label{tab:formulations}
\renewcommand{\arraystretch}{1.4}
\resizebox{\textwidth}{!}{%
\begin{tabular}{@{}lllccc@{}}
\toprule
Formulation
&
Action
&
Fields
&
$N$
&
$N_{\rm red}$
&
Symmetry
\\
\midrule

\multicolumn{6}{@{}c@{}}{\emph{Locally equivalent off-shell formulations}}
\\
\midrule

Spinor
&
$\displaystyle
I_\psi=\int\bL\bigl(
\bomega^{AB},\phi_-^A(\psi),\phi_+^A(\psi)
\bigr)
$
&
$\{\bomega^{AB},\psi\}$
&
$76$
&
$70$
&
${\rm Spin}(1,5)$
\\

Null vectors
&
$\displaystyle
I_\phi =\int\left[
\bL(\bomega^{AB},\phi_-^A,\phi_+^A)
+\frac12\bLambda_-\phi_-^A\phi_{-A}
+\frac12\bLambda_+\phi_+^A\phi_{+A}
\right]
$
&
$\{\bomega^{AB},\phi_-^A,\phi_+^A,
\bLambda_-,\bLambda_+\}$
&
$74$
&
$70$
&
${\rm SO}(1,5)$ or ${\rm SO}(2,4)$
\\

Gauge fixed
&
$\displaystyle
I_{\rm gf}=\int\bL_{\rm gf}\bigl(
\bomega^{ab},\bomega,\bbe^a,\bbf^a,\phi_-,\phi_+
\bigr)
$
&
$\{\bomega^{ab},\bomega,\bbe^a,\bbf^a,
\phi_-,\phi_+\}$
&
$62$
&
$62$
&
${\rm SO}(\eta_{ab})\times{\rm SO}(1,1)_\omega$
\\

\midrule
\multicolumn{6}{@{}c@{}}{\emph{Related inequivalent formulations}}
\\
\midrule

Simple bivector
&
$\displaystyle
I_{\rm B}=\int\left[
\bL_B\bigl(\bomega^{AB},B^{AB},\rho(B)\bigr)
+\bLambda_{ABCD}B^{[AB}B^{CD]}
\right]
$
&
$\{\bomega^{AB},B^{AB},\bLambda_{ABCD}\}$
&
$90$
&
$69$
&
${\rm SO}(1,5)$ or ${\rm SO}(2,4)$
\\

Adjoint Higgs
&
$\displaystyle
I_{\rm W} =\int
\bL_W \bigl(\bomega^{AB},W^{AB}\bigr)
$
&
$\{\bomega^{AB},W^{AB}\}$
&
$75$
&
$75$
&
${\rm SO}(2,4)$
\\

\midrule
\multicolumn{6}{@{}c@{}}{\emph{Proportionality-truncation and -specialisation}}
\\
\midrule
Proportional truncation
&
$\displaystyle
I_{\lambda}
 \equiv
 \int\bL_{\rm gf}\bigl(
 \bomega^{ab},\bomega,\bbe^a,\lambda\bbe^a,
 \phi_-,\phi_+
 \bigr)
$
&
$\{\bomega^{ab},\bomega,\bbe^a,\lambda,
\phi_-,\phi_+\}$
&
$47$
&
$47$
&
${\rm SO}(\eta_{ab})\times{\rm SO}(1,1)_\omega$
\\
\midrule
Proportional sector
&
$\displaystyle
I_{\rm gf}\ \text{(full variation)},\qquad
\bbf^a=\lambda\bbe^a
$
&
$\{\bomega^{ab},\bomega,\bbe^a,\lambda,
\phi_-,\phi_+\}_{\rm sol}$
&
$47$
&
$47$
&
${\rm SO}(\eta_{ab})\times{\rm SO}(1,1)_\omega$
\\

\bottomrule
\end{tabular}%
}
\end{table}

The action depends on the spinor only through the null pair. Varying the spinor and varying the null vectors subject to the null constraints give locally equivalent field equations wherever $\rho\neq0$, but not at $\rho=0$, so the dynamics can be formulated with real null vectors also for $\mathrm{SO}(2,4)$. Table~\ref{tab:formulations} summarises these and the related formulations.

\subsubsection{Spinor and null-vector principles}
\label{spinorandnull}

In the spinor formulation, the Weyl-component bilinears $\phi_\pm^A=\bar\psi_{\mp}\Gamma^A\psi_\pm$ are automatically null. In the null-vector formulation, the same conditions are imposed by Lagrange multipliers $\bLambda_\pm$. The latter formulation can be based on the group $\mathrm{SO}(2,4)$, and thus it avoids the Wick rotation.

To make the relation between the two formulations precise, we recall from Section~\ref{symmetrybreaking} that every spinor with $\rho\neq0$ is gauge-equivalent to the representative
\begin{equation} \label{representative}
\psi=(a,b,0,c,0,0,0,0)^{\rm T}: \qquad
 \phi_\pm^A=\phi_\pm(0,0,0,0,1,\mp 1)\,,
 \qquad
 \phi_-=|b|^2+|c|^2\,,
 \quad
 \phi_+=|a|^2\,.
\end{equation}
 The fixed-$\rho$ orbit is nine-dimensional, and varying $\rho$ supplies one further direction.\footnote{$\mathrm{Spin}(1,5)$ has dimension fifteen, and the stabiliser $\mathrm{SO}(4)$ of the pair has dimension six. The orbit includes the $\mathrm{SO}(1,1)$ rescaling $\phi_\pm\to e^{\pm s}\phi_\pm$, which in \eqref{representative} changes $\phi_+/\phi_-$, whereas $\rho=\phi_+\phi_-$ stays fixed.} Therefore, for $\rho\neq0$,
\begin{equation}
 \operatorname{rank}
 \frac{\partial(\phi_-^A,\phi_+^A)}
      {\partial(\psi,\bar\psi)}
 =10=12-2\,.
\end{equation}
This equals the number of independent components in two null vectors. The maximal rank means that the spinor variations generate all variations of the bilinears that preserve the null constraints, $\phi_\pm^A\delta\phi_{\pm A}=0$.

Consider the first two rows of Table~\ref{tab:formulations}. Both actions contain the same density $\bL$, evaluated on the bilinears $\phi_\pm^A(\psi)$ in $I_\psi$ and on independent null vectors in $I_\phi$. We show that their field equations coincide. Let $\mE_A^\pm$ be the Euler forms of $\bL$ with respect to $\phi_\pm^A$. Since $I_\psi$ depends on $\psi$ only through the bilinears, the spinor equations read $\mE_A^-\delta_\psi\phi^A_- + \mE_A^+\delta_\psi\phi^A_+ = 0$. By the maximal rank, $\delta_\psi\phi_\pm^A$ range over all variations tangent to the two null cones, so $\mE^\pm_A$ can only be normal to the cones,
\begin{equation}\label{nullvectoreqs}
\mE^\pm_A+\bLambda_\pm\phi_{\pm A}=0
\end{equation}
for some $\bLambda_\pm$. These are the field equations of $I_\phi$. Their contractions with $\phi_\pm^A$ give $\phi_\pm^A\mE^\pm_A=0$, which hold in both formulations and become the field equations of the scalars $\phi_\pm$ in the gauge \eqref{ssb}. Their contractions with $\phi_\mp^A$ only determine the multipliers,
\begin{equation}\label{lambdasol}
\bLambda_-=-\frac{\phi_+^A\mE^-_A}{2\rho},
\qquad
\bLambda_+=-\frac{\phi_-^A\mE^+_A}{2\rho}.
\end{equation}
The remaining six spinor directions lie in the kernel of the bilinear map and give no equations. Thus $I_\psi$ and $I_\phi$ are locally equivalent in the $\mathrm{Spin}(1,5)$ theory wherever $\rho\neq0$, and the equivalence fails where $\rho=0$, that is, in the ground state, at the defects and for chiral spinors (Table~\ref{tab:phases}).

\subsubsection{Gauge-fixed principle and field redefinition}
\label{gaugefixed}

Consider the second and third rows of Table~\ref{tab:formulations}. On the regular branch $\rho\neq0$, the representative \eqref{representative} is reached by the eight algebraic gauge conditions $\phi^a_\pm = 0$. They fix the eight broken gauge directions completely, since
\begin{equation} \label{gaugedet}
 \det
 \left[
 \frac{\partial(\delta_\epsilon\phi_-^a,\delta_\epsilon\phi_+^a)}
      {\partial(\epsilon^{b4},\epsilon^{b5})}
 \right]
 =(-2\rho)^4\neq0\,,
\end{equation}
and leave the residual symmetry ${\rm SO}(4)\times{\rm SO}(1,1)_\omega$ or ${\rm SO}(1,3)\times{\rm SO}(1,1)_\omega$. By the theorem on complete gauge fixing at the action level~\cite{Motohashi:2016prk}, the conditions may therefore be imposed in the action,
\begin{equation}
\mE(I_{\rm gf})\approx0
\quad\overset{ \rho\neq0}{\Longleftrightarrow}\quad
\left.\mE(I_\phi )\right|_{\eqref{representative}}\approx0\,,
\end{equation}
modulo the Noether identities of the residual symmetry. The multipliers on the right-hand side are reconstructed by~\eqref{lambdasol}, so they are eliminated, not set to zero. They are absent from $I_{\rm gf}$ because the null constraints hold identically on the gauge slice, and the equations $\phi_\pm^A\mE^\pm_A=0$ reappear as the field equations of $\phi_\pm$.

The change of variables $\bbe^a=\phi_-\btheta^a$, $\bbf^a=\phi_+\bvartheta^a$ is invertible when $\phi_\pm\neq0$. Thus
$\{\bomega^{ab},\bomega,\bbe^a,\bbf^a,\phi_-,\phi_+\}$ may be varied independently in $I_{\rm gf}$. In contrast, $\bbe^A$ and $\bbf^A$ remain composite, since the normal components ($A=\{4,5\}$) $\frac12\bDlor\phi_\pm$ are built from $\phi_\pm$ and $\bomega$, and must not be varied independently. The Euler forms with respect to the two sets of variables are related by
\begin{equation}
 \delta\bbe^a
 =\phi_-\delta\btheta^a
   +\frac{\bbe^a}{\phi_-}\delta\phi_-\,, \quad
 \delta\bbf^a
 =\phi_+\delta\bvartheta^a
   +\frac{\bbf^a}{\phi_+}\delta\phi_+\,,
\qquad
 \delta(\bDlor\phi_-)
 =\bDlor\delta\phi_-+\phi_-\delta\bomega\,, \quad
 \delta(\bDlor\phi_+)
 =\bDlor\delta\phi_+-\phi_+\delta\bomega\,.
\end{equation}
The proportionality condition introduced in Section~\ref{section: sectors} is imposed only after varying $I_{\rm gf}$. It selects a solution sector rather than defining another variational principle.

\subsubsection{Adjoint and bivector principles}
\label{section: bivector}

Z{\l}o{\'s}nik and Westman considered an unconstrained adjoint Higgs field $W^{AB}$ with fifteen independent components~\cite{ZlosnikWestman}. Its simple rank-two configurations are closely related to the present construction, since the null pair defines the bivector
\begin{equation}
 B^{AB}\equiv2\Psi^{[A}\Phi^{B]}
       =\phi_-^{[A}\phi_+^{B]},
 \qquad
 B^{[AB}B^{CD]}=0,
 \qquad
 B_{AB}B^{AB}=-2\rho^2\,,
\end{equation}
and $W^{AB}\propto B^{AB}$ reproduces the symmetry breaking of the adjoint formulation. In a pure bivector principle $B^{AB}$ is the variational field, and $\rho=[-B_{AB}B^{AB}/2]^{1/2}$ is derived from it.

The map from the null pair to $B^{AB}$ is not one-to-one, since the rescaling
\begin{equation}
 \phi_-^A\longrightarrow e^\alpha\phi_-^A,
 \qquad
 \phi_+^A\longrightarrow e^{-\alpha}\phi_+^A
\end{equation}
leaves both $B^{AB}$ and $\rho$ invariant. The simple bivector therefore has nine effective components, one fewer than the null pair, and its stabiliser is the Weyl group ${\rm SO}(1,1)\times{\rm SO}(4)$ rather than ${\rm SO}(4)$. In the gauge-fixed formulation the same rescaling is a residual gauge symmetry, but it acts on $\phi_\pm$ and does not leave the order parameter invariant. Neither the unconstrained adjoint theory nor the simple-bivector theory is therefore equivalent to the null-vector principle in general. The fibres of the map from the null pair to $B^{AB}$ are the orbits of this rescaling, so a null-vector action descends to a pure bivector action exactly when it is invariant under the rescaling with a spacetime-dependent $\alpha$. An example is $A_3(\rho)\boldsymbol{\mathcal G}+c(\rho)\bF^{AB}\wedge\bF_{AB}$, since $\boldsymbol{\mathcal G}=\epsilon_{\Phi\Psi ABCD}\bF^{AB}\wedge\bF^{CD}$ contains the null pair only through $B^{AB}$. It is the conformal counterpart of the MacDowell--Mansouri action~\cite{MacDowell:1977jt,Stelle:1979aj}.

A sequential breaking ${\rm SO}(2,4)\rightarrow{\rm SO}(1,4)\rightarrow{\rm SO}(1,3)$ has been suggested in Ref.~\cite{KoivistoZheng:2021}, and an ${\rm SO}(2,4)$ extension of pregeometric gravity was outlined in Ref.~\cite{Addazi:2025pregeo}. There the second order parameter is a five-vector of the intermediate ${\rm SO}(1,4)$, so these constructions are not among the ${\rm SO}(2,4)$-covariant principles of Table~\ref{tab:formulations}.

\section{Einstein gravity}
\label{section: sectors}
Einstein gravity must solve the complete field equations of the spinor and the connection. Since the metric is composite, its variations do not span those of the fundamental fields, and an action reduced by an ansatz can miss some of the equations. Sections~\ref{section: proportional ansatz} and~\ref{section: lifting} find the couplings for which the reduction to proportional coframes is consistent. Sections~\ref{section: General relativity} and~\ref{section: e-fram scalartensor} solve two such models, GR and a scalar--tensor theory, and Section~\ref{section: einstein branch} shows that Einstein geometry solves the general theory for an open set of couplings. The main results are stated as Propositions~\ref{prop: even}--\ref{prop: einstein}. The proof of Proposition~\ref{prop: even} follows its statement, and those of Propositions~\ref{prop: e-frame} and~\ref{prop: einstein} are given in Appendices~\ref{app: proof e-frame} and~\ref{app: proof einstein}.  

\subsection{Proportional coframes}
\label{section: proportional ansatz}
The simplest configurations of the broken phase have proportional coframes,
\begin{equation}\label{proportional}
\bbf^a=\lambda\bbe^a\,,
\end{equation}
so that the two metrics are conformally related, $f_{\mu\nu}=\lambda^2g_{\mu\nu}$. From now on $\on$ also denotes restriction to this branch. Since $\bbe^a=\phi_-\btheta^a$ and $\bbf^a=\phi_+\bvartheta^a$, the ansatz states $\bvartheta^a=\Omega^2\btheta^a$ for the Weyl-weighted components, with $\lambda=\Omega^2\phi_+/\phi_-$.\footnote{Before gauge fixing the ansatz reads $P^A{}_B\left(\bbf^B/\phi_+-\Omega^2\bbe^B/\phi_-\right)=0$, where $P^{AB}=\eta^{AB}-2\phi_+^{(A}\phi_-^{B)}/(\phi_+\cdot\phi_-)$ projects onto the complement of the null pair.} The ansatz fixes only the Weyl-invariant combination $\lambda$, not the ratio $\phi_+/\phi_-$, so it respects the scale symmetry.

On the branch the transverse curvature and the torsion of $\bbf^a$ reduce to
\begin{equation}
\bF^{cd}\on\bR^{cd}-\frac{4\lambda}{\rho}\bbe^c\wedge\bbe^d\,,\qquad
\bS^a=\lambda\bT^a+(\bdiff\lambda-\lambda\bsigma)\wedge\bbe^a\,,
\end{equation}
where $\rho=\phi_-\phi_+$ is the condensate and
\begin{equation}
\bsigma=\frac{\bDlor\phi_+}{\phi_+}-\frac{\bDlor\phi_-}{\phi_-}
\end{equation}
is the normal one-form. It is the covariant derivative of $\ln(\phi_+/\phi_-)$ and moves the null pair along its $\mathrm{SO}(1,1)$ orbit in the plane normal to the transverse directions ($A=\{0,1,2,3\}$). The Weyl curvature is $\bF=\bdiff\bomega=-\frac12\bdiff\bsigma$, so $\bsigma+2\bomega$ is closed but need not vanish. We write $\bt^a\equiv\bdiff\bbe^a+\bomega^a{}_b\wedge\bbe^b$ for the torsion of the Lorentz connection.

The ansatz must solve the full field equations, which follow from varying the spinor and the connection before the ansatz is imposed. By Section~\ref{gaugefixed} these are equivalent to the vanishing of the Euler forms $\mE^-_a$ and $\mE^+_a$ of $I_{\rm gf}$ with respect to $\bbe^a$ and $\bbf^a$, together with those of $\rho$ and of the connection. Substituting the ansatz into $I_{\rm gf}$ instead gives the truncation $I_\lambda$ of Table~\ref{tab:formulations}. Since $\delta\bbf^a=\lambda\delta\bbe^a+\bbe^a\delta\lambda$, it yields only the equations of $\bbe^a$ and $\lambda$,
\begin{equation}
\mE^e_a=\mE^-_a+\lambda\mE^+_a=0\,,\qquad \mE_\lambda=\mE^+_a\wedge\bbe^a=0\,.
\end{equation}
The fifteen omitted equations
\begin{equation}\label{eq: original def of omitted equations}
    \left(\bbe^b\wedge \mE^+_a\right)_{\mathrm{tf}}=0
\end{equation}
must be verified separately.

\subsection{Lifting criterion}
\label{section: lifting}
The reduction is consistent if the omitted equations \eqref{eq: original def of omitted equations} hold whenever the reduced field equations, i.e. the equations derived from the proportional action, hold. A simpler sufficient condition, the lifting criterion, is that they are proportional to the tracefree part of the reduced coframe equation,
\begin{equation} \label{eq: traceless coframe equations}
     \left(\bbe^b\wedge \mE^+_a\right)_{\mathrm{tf}}\propto(\bbe^b\wedge \mE^e_a)_{\mathrm{tf}}\,.
\end{equation}
We apply the criterion to the most general action, whose coefficients are functions of $\rho$,
\begin{equation} \label{eq: most general action}
    \bL = \sum_{i=0}^2A_i(\rho)\boldsymbol{\mathcal{P}}_i+A_3(\rho)\boldsymbol{\mathcal G}+\sum_{j=0}^2H_j(\rho)\boldsymbol{\mathcal{H}}_j+\sum_{n=0}^4B_n(\rho)\boldsymbol{\mathcal{V}}_n+\sum_{r=1}^7C_r(\rho)\boldsymbol{\mathcal{K}}_r +Q(\rho)\boldsymbol{\mathcal{O}}+\tilde B(\rho)\widetilde{\boldsymbol{\mathcal V}}+Y(\rho)\boldsymbol{\mathcal{W}}\,.
\end{equation}
On the branch \eqref{proportional} the action becomes
\begin{equation}
\label{eq: general proportional action}
\begin{split}
     \bL \on& \rho A_3\epsilon_{abcd}\bR^{ab}\wedge\bR^{cd}+\mathcal{J}\bbe^a\wedge\bbe^b\wedge\bR_{ab}+\epsilon_{abcd}\bbe^a\wedge\bbe^b\wedge\left(\mathcal{F}\bR^{cd}+\mathcal{V}\bbe^c\wedge\bbe^d\right)+\left(\mathcal{T}\bdiff\rho+\mathcal{N}\rho\bsigma\right)\wedge\bbe^a\wedge\bT_a+\\
     &+\frac{H_1-C_5\rho}{8}\bdiff\rho\,\wedge\bsigma\wedge\bdiff\bsigma+\frac{Y\rho^2}{16}\bdiff\bsigma\wedge\bdiff\bsigma\,,
     \end{split}
 \end{equation}
with
 \begin{subequations}
     \begin{align}
         \mathcal{J} &= H_0 + \lambda H_1 + \lambda^2 H_2\,,\\
         \mathcal{F} &= \rho(A_0 + \lambda A_1 + \lambda^2 A_2)-8\lambda A_3\,,\\
         \mathcal{T} &= \frac{1}{2}[C_1+C_2 + \lambda (C_5+C_6+C_7) + \lambda^2 (C_3+C_4)]-\frac{H_0+\lambda H_1+\lambda^2H_2}{\rho}\,,\\
         \mathcal{N} &= \frac{1}{2}[-C_1+C_2+\lambda(-C_5+C_6-C_7)+\lambda^2(-C_3+C_4)]+\frac{H_0-\lambda^2 H_2}{\rho}\,,\\
         \mathcal{V} &= \rho\sum_{i=0}^4 B_i \lambda^i - 4(A_0\lambda + A_1 \lambda^2 + A_2\lambda^3)+\frac{16A_3\lambda^2}{\rho}\,.
     \end{align}
 \end{subequations}
Up to a total derivative the last two terms of \eqref{eq: general proportional action} combine into $\frac{1}{16}(2H_1-2C_5\rho-2\rho Y-\rho^2\partial_\rho Y)\,\bdiff\rho \wedge \bsigma \wedge\bdiff\bsigma$.

We first remove $\bsigma$ from the action on all proportional configurations, since otherwise $\bsigma$ enters both the reduced and the omitted equations and the lifting conditions become considerably more involved (Appendix~\ref{app: nnb}). Normal-blind actions, i.e.\ those in which $\bsigma$ cancels, require
\begin{align} \label{eq: most general nb conditions}
    C_2 = C_1 - \frac{2H_0}{\rho}\,,&&C_4 = C_3+\frac{2H_2}{\rho}\,,&&C_5 = \frac{H_1}{\rho}-Y-\frac{\rho}{2}\partial_\rho Y \,, && C_7 =  C_6 - \frac{H_1}{\rho}+Y+\frac{\rho}{2}\partial_\rho Y\,,
\end{align}
and then
\begin{equation} \label{eq: nb G}
    \mathcal{T} = C_1+\lambda\left(C_6-\frac{H_1}{\rho}\right)+\lambda^2 C_3-\frac{2H_0}{\rho}\,.
\end{equation}
Only the three torsion functions $C_1$, $C_6$ and $C_3$ enter, and $\bsigma$ drops out of the reduced field equations rather than being set to zero. The reduced coframe equation is
\begin{equation}
    \mE^e_a = -2\mathcal{J}\bbe^b \wedge\bR_{ab}-2\epsilon_{abcd}\bbe^b \wedge (\mathcal{F}\bR^{cd}+2\mathcal{V}\bbe^c \wedge\bbe^d)-\partial_\lambda \mathcal{T}\wedge\,\bbe_a\wedge \bdiff\lambda \wedge\bdiff\rho + 2\mathcal{T}\bdiff\rho\wedge \bt_a\,,
\end{equation}
whereas the full $\bbf^a$ equation, evaluated on the branch, is
\begin{equation}
    \mE^+_a=-\partial_\lambda\mathcal{J}\bbe^b\wedge\bR_{ab}-\epsilon_{abcd}\bbe^b\wedge\left(\partial_\lambda\mathcal{F}\bR^{cd}+\partial_\lambda\mathcal{V}\bbe^c\wedge\bbe^d\right)+\partial_\lambda^2\mathcal{T}\,\bbe_a\wedge\bdiff\rho\wedge\bdiff\lambda+\partial_\lambda\mathcal{T}\,\bdiff\rho\wedge\bt_a+\mathcal{Z}\,\bbe_a\wedge\bdiff\rho\wedge\bsigma+\mathcal{X}\,\bbe_a\wedge\bdiff\bsigma\,,
\end{equation}
and the scalar field equation of $\lambda$ will be
\begin{equation}
    \mE_\lambda = \partial_\lambda \mathcal{J}\bbe^a\wedge\bbe^b\wedge\bR_{ab}+\partial_\lambda \mathcal{F}\epsilon_{abcd}\bbe^ a \wedge \bbe^ b \wedge\bR^{cd}+\partial_\lambda \mathcal{V}\epsilon_{abcd}\bbe^ a \wedge\bbe^ b\wedge\bbe^c\wedge\bbe^d+\partial_\lambda \mathcal{T}\bdiff\rho\wedge\bbe^a\wedge\bT_a\,,
\end{equation}
with
\begin{equation}
        \mathcal{Z}=\frac{1}{2}\left(\rho\, \partial_\rho C_6+3C_6 - \frac{H_1}{\rho}+Q\rho - \tilde B + Y+2\rho\,\partial_\rho Y+\frac{\rho^2}{2}\partial_\rho^2 Y\right)\,,\qquad
        \mathcal{X}=\frac{\rho}{2}\left(C_6+\frac{\rho}{2}\partial_\rho Y\right)\,.
\end{equation}
One can check that indeed $\mE^+_a \wedge \bbe^ a =\mE_\lambda$.
The last two terms have no counterpart in $\mE^e_a$, so the lifting criterion requires $\mathcal X=\mathcal Z=0$. The remaining terms of the two tracefree equations are then proportional if and only if
 \begin{equation} \label{eq: normal blind consistency conditions}
     \partial_\lambda\mathcal F=2\mu\mathcal F\,,\qquad
     \partial_\lambda\mathcal J=2\mu\mathcal J\,,\qquad
     \partial_\lambda\mathcal T=2\mu\mathcal T\,,\qquad
     \partial_\lambda^2\mathcal T=\mu\,\partial_\lambda\mathcal T
 \end{equation}
for some function $\mu(\rho,\lambda)$, so that $(\mE^+_a)_{\rm tf}=\mu\,(\mE^e_a)_{\rm tf}$. The case $\mu=0$, in which the tracefree part of $\mE^+_a$ vanishes identically, is included. The potential $\mathcal V$ contributes only to the trace and does not enter.

The conditions \eqref{eq: normal blind consistency conditions} involve only the coupling functions of the parent action. Consistency of the branch is therefore a property of the theory, not a restriction on its solutions, and every action that satisfies them admits its proportional sector consistently.

With only Palatini, bimetric and scalar--torsion terms, $A_3=H_j=Q=\tilde B=Y=0$, the conditions \eqref{eq: normal blind consistency conditions} have three non-degenerate families of solutions, the consistent families
\begin{subequations}
\label{eq: special case consistent families}
    \begin{align}
        \label{eq: curv family}
        \bL_{\rm curv}
 &=\sum_{i=0}^{2}A_i(\rho)\boldsymbol{\mathcal P}_i
 +\sum_{n=0}^{4}B_n(\rho)\boldsymbol{\mathcal V}_n\,,
 \qquad C_r=0\,, \\
  \label{eq: special case e-frame}
 \bL_e
 &=A_0(\rho)\boldsymbol{\mathcal P}_0
 +C_1(\rho)\left(\boldsymbol{\mathcal K}_1
 +\boldsymbol{\mathcal K}_2\right)
 +\sum_{n=0}^{4}B_n(\rho)\boldsymbol{\mathcal V}_n\,, \\
 \label{eq: special case f-frame}
 \bL_f
 &=A_2(\rho)\boldsymbol{\mathcal P}_2
 +C_3(\rho)\left(\boldsymbol{\mathcal K}_3
 +\boldsymbol{\mathcal K}_4\right)
 +\sum_{n=0}^{4}B_n(\rho)\boldsymbol{\mathcal V}_n\,,
    \end{align}
\end{subequations}
with arbitrary coefficient functions. In $\bL_{\rm curv}$ the tracefree parts of the reduced coframe equation $\mE^e_a$ and of the omitted equation $\mE^+_a$ are proportional to the same curvature tensor.
In $\bL_e$ the $f$-coframe appears only algebraically, so its tracefree equation vanishes identically on the branch, and in $\bL_f$ the same holds for the $e$-coframe. The two torsionful families are exact duals under
$(\bbe^a,\bT^a,\boldsymbol{\mathcal P}_0,
\boldsymbol{\mathcal K}_1+\boldsymbol{\mathcal K}_2)
\leftrightarrow
(\bbf^a,\bS^a,\boldsymbol{\mathcal P}_2,
\boldsymbol{\mathcal K}_3+\boldsymbol{\mathcal K}_4)$,
so we treat only $\bL_e$. The $f$-frame family has the same propagating content and differs physically only through an asymmetric matter coupling. The curvature family and examples outside \eqref{eq: special case consistent families} follow in Section~\ref{section: theory space}.

The analysis assumes the regular branch $\rho\neq0$, invertible coframes with $\lambda\neq0$, coefficient functions of $\rho$ only, and $\mathcal F\neq0$. It uses no Einstein-frame factorisation, fixed value of $\lambda$ or condition on $\bsigma$. Since the criterion is sufficient, the families need not exhaust all consistent reductions.

For the curvature family the results take a general form.
\begin{proposition}\label{prop: even}
The curvature family \eqref{eq: curv family}, the general parity-even action without $\boldsymbol{\mathcal G}$, reduces exactly on the proportional branch \eqref{proportional} to Palatini $f(R)$ gravity. The condensate does not propagate, and the vacuum metric is Einstein for generic couplings. 
\end{proposition}
The proof follows from direct computation. The branch solves the complete field equations whenever the reduced ones hold. Indeed, \eqref{eq: curv family} requires $H_j=C_r=Q=\tilde B=Y=A_3=0$ which gives $\mathcal J=\mathcal{T}=\mathcal N=0$, so the action is normal-blind with $\mathcal X=\mathcal Z=0$, and the tracefree parts of $\mE^e_a$ and $\mE^+_a$ are $-2\mathcal F$ and $-\partial_\lambda\mathcal F$ times the same tensor. The conditions \eqref{eq: normal blind consistency conditions} then hold with $\mu=\partial_\lambda\mathcal F/(2\mathcal F)$. The branch action $\mathcal F\epsilon_{abcd}\bbe^a\wedge \bbe^b \wedge\bR^{cd}+\mathcal V\epsilon_{abcd}\bbe^a\wedge \bbe^b \wedge\bbe^c\wedge \bbe^d$ contains no derivatives of $\rho$ or $\lambda$. Eliminating them gives a Palatini $f(R)$ theory, whose vacuum equations fix $R$ to a constant (Section~\ref{section : Curvature family}). Without the Gauss--Bonnet coupling, a propagating condensate therefore requires parity-odd invariants, in the $e$-frame family the torsion coupling $C_1$. Since every parity-even invariant contains $\epsilon_{ABCDEF}\Phi^E\Psi^F$, the Euclidean action of $\bL$ is real and vanishes identically where $\psi=0$. The consistency of the branch holds also with $\boldsymbol{\mathcal G}$. Then, however, $\rho$ couples to the Gauss--Bonnet density, and the Einstein vacuum requires the conditions of Section~\ref{section: einstein branch}.

\subsection{General relativity}
\label{section: General relativity}
On the proportional branch the action \eqref{eq: general proportional action} contains a Palatini term with coefficient $\mathcal F$ and a volume term with coefficient $\mathcal V$, which play the roles of the Planck mass and the vacuum energy. General relativity arises in the simplest sector, in which these are the only surviving terms: no quadratic curvature ($A_3=0$), no Holst term ($\mathcal J=0$) and no coupling of torsion to the gradient of the condensate ($\mathcal{T}=0$). The lifting conditions $\mathcal X=\mathcal Z=0$ then give $C_6=0$, constant $Y$ and $\tilde B=Q\rho+Y$, and the most general such action is
\begin{equation}
    \bL_{\rm GR} = \sum_{i=0}^2A_i(\rho)\boldsymbol{\mathcal{P}}_i + \sum_{n=0}^4B_n(\rho)\boldsymbol{\mathcal{V}}_n+Q\left(\boldsymbol{\mathcal O}+\rho\widetilde{\boldsymbol{\mathcal V}}\right)+Y\left(\boldsymbol{\mathcal W}-\boldsymbol{\mathcal K}_5+\boldsymbol{\mathcal K}_7+\widetilde{\boldsymbol{\mathcal V}}\right)\,.
\end{equation}
This is the curvature family of \eqref{eq: special case consistent families} with two terms added. The $Q$ and $Y$ terms vanish for $\bbf^a=\lambda\bbe^a$ and affect only perturbations in which $\bbf^a$ is not proportional to $\bbe^a$, which we do not study here. The reduced action is the Palatini action with a field-dependent Planck mass and vacuum energy,
\begin{equation}
    \bL_{\rm GR}\on \mathcal{F}\epsilon_{abcd}\bbe^a\wedge \bbe^b \wedge\bR^{cd}+ \mathcal{V}\epsilon_{abcd}\bbe^a \wedge\bbe^b \wedge\bbe^c \wedge\bbe^d\,.
\end{equation}

As in Palatini gravity, the connection is Levi-Civita exactly when the Planck mass is constant. The Lorentz connection equation $\bDiff(\mathcal{F}\epsilon_{abcd}\bbe^a\wedge \bbe^b)=0$ gives vanishing torsion if and only if $\mathcal F$ is constant. Since $\rho$ and $\lambda$ have algebraic equations (below), they take constant values $\rho_0$ and $\lambda_0$, and the torsion vanishes. The coframe equation
\begin{equation}
\epsilon_{abcd}\bbe^b \wedge(\mathcal{F}\bR^{cd}+2\mathcal{V}\bbe^c\wedge \bbe^d)=0
\end{equation}
is then Einstein's equation with $\Lambda=-6\mathcal V_0/\mathcal F_0$ and $\mathcal F_0=1/(4\kappa)$, where $\mathcal V_0$ and $\mathcal F_0$ are evaluated at $(\rho_0,\lambda_0)$.

The condensate has no kinetic term in this sector, so its equations are algebraic and select $\rho_0$ and $\lambda_0$. Using the trace of the coframe equation, the $\rho$ and $\lambda$ equations\footnote{The two scalars $\phi_\pm$ give only one independent equation, because the Noether identity \eqref{eq: Noether identity from Weyl symmetry} makes their equations proportional when the Weyl connection equation holds, which it does identically here.} become
\begin{equation}
    2\mathcal V_0\,\partial_\rho\mathcal{F}=\mathcal{F}_0\, \partial_\rho\mathcal{V}\,,\qquad
    2\mathcal V_0\,\partial_\lambda\mathcal{F}=\mathcal{F}_0\, \partial_\lambda\mathcal{V}\qquad\text{at }(\rho_0,\lambda_0)\,.
\end{equation}
They state that the cosmological constant in Planck units,
\begin{equation}\label{kappaLambda}
\kappa\Lambda=-\frac{3\mathcal V}{2\mathcal F^2}\,,
\end{equation}
is stationary in $\rho$ and $\lambda$.

\begin{figure}[t]
\centering
\includegraphics[width=0.48\textwidth]{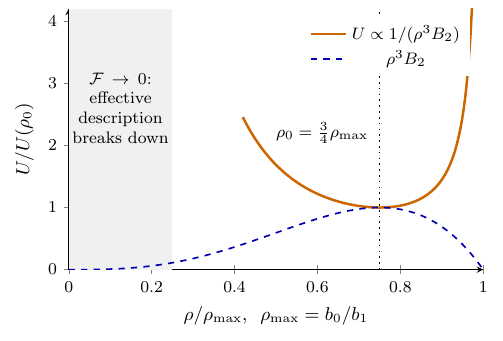}
\caption{Selection of the condensate in the polynomial GR example \eqref{polyGR}. Both curves are normalised to unity at $\rho_0$. The scalar equations fix $\rho_0$ at the maximum of $\rho^3B_2$, which is the minimum of the effective Einstein-frame potential $U\propto1/(\rho^3B_2)$. Near $\rho\to0$ (shaded) the effective Planck mass vanishes and the effective description breaks down.}
\label{fig:selection}
\end{figure}

The simplest example shows how the condensate is selected. When $A_0$ and $B_2$ are the only non-zero couplings, $\mathcal F=\rho A_0$ and $\mathcal V=\rho B_2\lambda^2-4A_0\lambda$. The $\lambda$ equation gives $\lambda=2A_0/(\rho B_2)$, so that $\kappa\Lambda=6/(\rho^3B_2)$, and the $\rho$ equation reduces to
\begin{equation}\label{rhoselection}
\frac{\diff}{\diff\rho}\left(\rho^3 B_2(\rho)\right)\Big\vert_{\rho_0}=0\,.
\end{equation}
A polynomial parent action is enough. For instance,
\begin{equation}\label{polyGR}
A_0=a_0\,,\qquad B_2=b_0-b_1\rho\,,\qquad
\rho_0=\frac{3b_0}{4b_1}\,,\qquad
\frac{1}{4\kappa}=\rho_0a_0\,,\qquad
\Lambda=\frac{96\,a_0}{\rho_0^2\,b_0}=\frac{512\,a_0b_1^2}{3\,b_0^3}\,,
\end{equation}
gives Einstein gravity with a positive cosmological constant for $a_0,b_0,b_1>0$ (Fig.~\ref{fig:selection}). The expression $\kappa\Lambda\propto1/(\rho^3B_2)$ diverges as $\rho\to0$ because the Planck mass $\rho A_0$ vanishes there. This appears as a barrier in the Einstein frame, which itself becomes singular at $\rho=0$. The divergence thus marks the breakdown of the effective description near the defects of Section~\ref{section: phases}. When $\rho$ propagates (Section~\ref{section: e-fram scalartensor}), $\kappa\Lambda$ becomes its Einstein-frame potential and $\rho_0$ is its minimum.

\subsection{\texorpdfstring{The $e$-frame scalar--tensor model}{The e-frame scalar-tensor model}}
\label{section: e-fram scalartensor}
In the GR model the condensate is auxiliary. The torsion coupling $C_1$ of the $e$-frame family \eqref{eq: special case e-frame} sets it propagating. In this family the Weyl connection and the normal one-form drop out, and the coframe $\bbf^a$ enters only algebraically, through the bimetric terms. Its full field equation is therefore an algebraic equation for $\bbf^a$, cubic in general and linear when $B_3=B_4=0$. In the linear case it has the unique solution $\bbf^a=\lambda\bbe^a$ with $\lambda=(4A_0-\rho B_1)/(2\rho B_2)$, so the proportional branch is forced rather than assumed (Appendix~\ref{app: proofs}). Eliminating $\bbf^a$ and the Lorentz connection then gives
\begin{equation}\label{eq: e-frame effective}
\bL_{\rm eff}=\mathcal F\epsilon_{abcd}\bbe^a\wedge\bbe^b\wedge\mathring{\bR}^{cd}+\frac{3}{\mathcal F}\bdiff\mathcal F\wedge \star\bdiff\mathcal F-\frac{3C_1^2}{4\mathcal F}\bdiff\rho \wedge\star\bdiff\rho+24\,\mathcal V\star1\,,\qquad \mathcal F=\rho A_0\,,
\end{equation}
where $\mathring{\bR}^{ab}$ is the curvature of the Levi-Civita connection of $\bbe^a$. Both eliminations are exact.
\begin{proposition}\label{prop: e-frame}
For $B_3=B_4=0$ and $B_2\neq0$, the $e$-frame family \eqref{eq: special case e-frame} is general relativity with a cosmological constant and at most one scalar, which propagates for $C_1\neq0$ with a positive kinetic term.
\end{proposition}
The proof is given in Appendix~\ref{app: proof e-frame}. For $C_1=0$ the condensate is auxiliary and is fixed as in Section~\ref{section: General relativity}.

The mass of the scalar is set by the cosmological constant. Writing the two kinetic terms of \eqref{eq: e-frame effective} as $-(2\omega_{\rm BD}/\mathcal F)\,\bdiff\mathcal F\wedge\star\bdiff\mathcal F$ defines the Brans--Dicke parameter~\cite{BransDicke:1961},
\begin{equation}
\omega_{\rm BD}=-\frac32+\frac{3C_1^2}{8\mathcal F'^2}\,,\qquad \mathcal F'\equiv\frac{\diff\mathcal F}{\diff\rho}\,.
\end{equation}
For $C_1\neq0$ it lies in the healthy range $\omega_{\rm BD}>-\tfrac32$. In the Einstein frame, with coframe $\widehat{\bbe}^a=(\mathcal F/\mathcal F_0)^{1/2}\bbe^a$, the action becomes
\begin{equation} \label{eq: e-frame action in Einstein frame}
\widehat{\bL}=\mathcal F_0\,\epsilon_{abcd}\widehat{\bbe}^a\wedge\widehat{\bbe}^b\wedge\widehat{\bR}^{cd}-\frac12K(\rho)\,\bdiff\rho\wedge\,\widehat\star\bdiff\rho-U(\rho)\,\widehat\star1\,,
\end{equation}
where hats denote Einstein-frame quantities, built with the Levi-Civita connection of $\widehat{\bbe}^a$, with the positive kinetic function $K=3C_1^2\mathcal F_0/(2\mathcal F^2)$ and the potential $U=-24\mathcal V\mathcal F_0^2/\mathcal F^2$, where $\mathcal V$ is evaluated at the solution for $\lambda$. When $A_0$ and $B_2$ are the only non-zero $A_i$ and $B_n$, $U=96\mathcal F_0^2/(\rho^3B_2)$ and its extremum is given by the selection condition \eqref{rhoselection}. The vacuum has $\Lambda=U(\rho_0)/(4\mathcal F_0)$ and $m_\rho^2=U''(\rho_0)/K(\rho_0)$, which for the polynomial example \eqref{polyGR} gives
\begin{equation}
m_\rho^2=\frac{32\,a_0^2}{C_1^2}\,\Lambda>0\,.
\end{equation}
Section~\ref{section: mass} shows that $m_\rho^2=N\Lambda/(\omega_{\rm BD}+\tfrac32)$ holds for the whole family, where $N$ is set by the potential and equals 12 in the polynomial example. The $e$-frame model is thus a ghost-free scalar--tensor theory whose scalar mass is tied to the cosmological constant. A stable vacuum requires in addition $N>0$. Within the class $A_3=H_j=Q=\tilde B=Y=0$, the conditions \eqref{eq: normal blind consistency conditions} do not allow $C_1\neq0$ together with $A_1\neq0$, so the families \eqref{eq: special case consistent families} give either Palatini $f(R)$ gravity with an auxiliary $\rho$ (Section~\ref{section : Curvature family}) or a propagating scalar--tensor theory, not both.

\subsection{Einstein geometry in the general theory}
\label{section: einstein branch}
So far we have restricted the couplings to particular families. We now consider the general action \eqref{eq: most general action}, supplemented by $c(\rho)\,\bF^{AB}\wedge \bF_{AB}$, with all 23 coefficient functions arbitrary.

In tractor calculus, Einstein metrics are characterised by a parallel tractor~\cite{Gover:2010}. We therefore consider configurations in which the tractor $\mathcal I^A=\phi_+^A-\lambda\phi_-^A$ is parallel, the condensate is constant and the torsion vanishes,
\begin{equation}\label{einsteinansatz}
\bDiff\mathcal I^A=0\,,\qquad \bdiff\rho=0\,,\qquad \bT^a=0\,.
\end{equation}
Since $\bDiff\mathcal I^A=2(\bbf^A-\lambda\bbe^A)$, by \eqref{newbasis} the first two conditions mean that the coframes are proportional, $\bbf^a=\lambda\bbe^a$ with constant $\lambda$, and that $\bsigma=0$. We assume $\lambda\rho\neq0$ and $\mathcal F\neq0$.
\begin{proposition}\label{prop: einstein}
For an open set of couplings of the general action, the configurations \eqref{einsteinansatz} with a de Sitter metric solve the complete field equations, and the couplings fix the cosmological constant and the condensate. Every Einstein metric solves them if in addition $\partial_\rho(\rho A_3)=\partial_\rho c=0$ at the vacuum.
\end{proposition}
On the configurations \eqref{einsteinansatz} the complete field equations hold if and only if three conditions are met, as shown in Appendix~\ref{app: proof einstein}, and Proposition~\ref{prop: einstein} follows from them. The first two fix the vacuum, an Einstein metric with a cosmological constant and condensate selected by the couplings. The third constrains the Weyl curvature, which vanishes for de Sitter space but not for black holes.
\begin{enumerate}
\item The metric of $\bbe^a$ is Einstein, $\bR^{ab}=\bC^{ab}+k\,\bbe^a\wedge \bbe^b$, with constant $k$ and Weyl curvature $\bC^{ab}$, so that $\Lambda=3k$.
\item The constants $k$, $\lambda$ and $\rho$ solve $\partial_\lambda L_0=\partial_\rho L_0=0$ and $\mathcal F k+2\mathcal V=0$, where $L_0\equiv\rho A_3k^2+\mathcal F k+\mathcal V$ and $\mathcal F$ and $\mathcal V$ are given below Eq.~\eqref{eq: general proportional action}. These three equations for three constants have isolated solutions for generic couplings. For $A_3=0$ they reduce to the scalar equations of the GR model of Section~\ref{section: General relativity}.
\item The Weyl curvature satisfies $\partial_\rho(\rho A_3)\,\epsilon_{abcd}\bC^{ab}\wedge \bC^{cd}+\partial_\rho c\,\bC^{ab}\wedge \bC_{ab}=0$. This holds identically for de Sitter space. Static, spherically symmetric black holes, such as Schwarzschild--de Sitter, have vanishing Pontryagin density and require only $\partial_\rho(\rho A_3)=0$ at the vacuum, which for constant $A_3$ means $A_3=0$. Rotating black holes also require $\partial_\rho c=0$.
\end{enumerate}

On these vacua the conformal curvature is $\bF^{ab}=\bC^{ab}+(k-4\lambda/\rho)\bbe^a\wedge \bbe^b$, so the connection is the normal tractor connection only if $k=4\lambda/\rho$. This holds when $A_0$ and $B_2$ are the only non-zero Palatini and bimetric couplings, as in the models above, but not in general. A $B_1$ coupling, for instance, gives $k=\lambda(4A_0-\rho B_1)/(\rho A_0)$.

These conditions characterise the vacua but do not show that they are dynamically preferred. That would require their stability against all perturbations, including the non-proportional modes of $\bbf^a$.

If $\partial_\rho(\rho A_3)$ or $\partial_\rho c$ is non-zero at the vacuum, black holes with constant condensate are not solutions. The Weyl curvature then sources the condensate through the Gauss--Bonnet or Pontryagin density, as in scalar--Gauss--Bonnet gravity, where black holes necessarily carry scalar hair~\cite{Sotiriou:2013qea}, and in dynamical Chern--Simons gravity~\cite{Alexander:2009tp}. Away from Einstein backgrounds the reduced theory is not pure scalar--Gauss--Bonnet gravity (Section~\ref{section: Weyl2}), so whether the black holes of the present theory carry hair requires constructing them.

\section{Theory space}
\label{section: theory space}
\begin{figure*}[t]
\centering
\includegraphics[width=\textwidth]{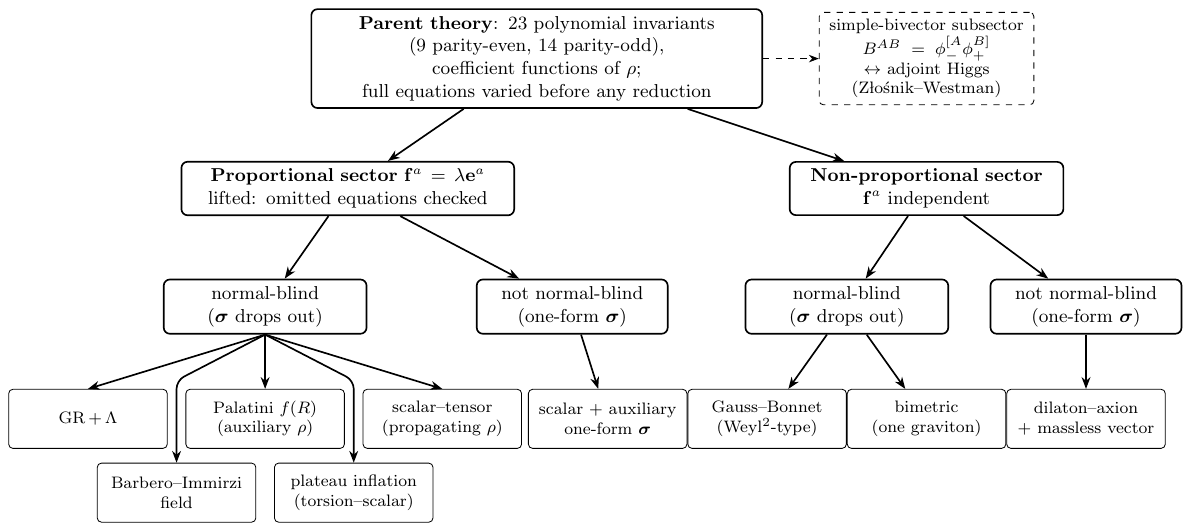}
\caption{Map of the theory space explored in this paper. The sectors shown are examples, not a classification. }
\label{fig:theoryspace}
\end{figure*}
Beyond the Einstein sector, the theory space is organised by two questions: whether the coframes are proportional, and whether the normal one-form $\bsigma$ drops out of the action. On the proportional branch without $\bsigma$, the lifting criterion gives consistent single-coframe sectors (Sections~\ref{section : Curvature family}--\ref{section: Including torsion}). Keeping $\bsigma$ makes it a candidate vector, which propagates only once the second coframe leaves the proportional branch (Section~\ref{section: no normal blindness}). Off this branch the second coframe is either fixed algebraically, as the Schouten form of the Gauss--Bonnet models (Section~\ref{section: Weyl2}), or carries its own kinetic term, as in the bimetric model (Section~\ref{section: bimetric}). Figure~\ref{fig:theoryspace} maps these sectors. The examples are representative rather than exhaustive, and for each we give the action, the reduction and the field content.

\subsection{\texorpdfstring{Palatini $f(R)$ gravity}{Palatini f(R) gravity}}
\label{section : Curvature family}
The curvature family $\bL_{\rm curv}$ of Eq.~\eqref{eq: special case consistent families} gives Palatini $f(R)$ gravity~\cite{Buchdahl:1979,Koivisto:2005yc,Olmo:2011uz}. On the proportional branch \eqref{eq: general proportional action} it has $\mathcal F=\rho P_A(\lambda)$ and $\mathcal V=\rho P_B(\lambda)-4\lambda P_A(\lambda)$, with $P_A=\sum_{i=0}^2A_i\lambda^i$ and $P_B=\sum_{n=0}^4B_n\lambda^n$, so that $\bL_{\rm curv}\on(2\mathcal FR+24\mathcal V)\star1$ and both $\rho$ and $\lambda$ are algebraic. For constant couplings $\rho$ enters linearly. Its equation fixes $\lambda$ in terms of $R$, and the $\lambda$ equation then fixes $\rho$. The reduced action is $f(R)\star1$, with $f$ given parametrically by
\begin{equation}\label{palatinireduced}
 R=-12\frac{P_B(\lambda)}{P_A(\lambda)}\,,\qquad f=-96\lambda P_A(\lambda)\,.
\end{equation}
Constant couplings thus already give a family of Palatini $f(R)$ theories. Palatini $R+R^2$ gravity with a cosmological constant arises exactly when $A_2=0$ and $P_B=(b_0+b_1\lambda)P_A$, since $R$ is then linear in $\lambda$ and $f$ is quadratic in $R$, with $R^2$ coefficient $-2A_1/(3b_1^2)$. With $f_{,R}=2\mathcal F>0$, the connection equation $\bDlor[\mathcal F\epsilon_{abcd}\bbe^c\wedge \bbe^d]=0$ makes the connection Levi-Civita for the Einstein-frame metric $\widehat g_{\mu\nu}=f_{,R}\,g_{\mu\nu}$, and the theory becomes
\begin{equation}
    \label{palatinieinstein}
 \widehat{\bL}_{\rm curv}=\left[\widehat R
 -\frac{Rf_{,R}-f}
 {f_{,R}^{\,2}}\right]\widehat{\star}1\,.
\end{equation}
There is no propagating scalaron, and in vacuum the theory is Einstein gravity with an effective cosmological constant.

Palatini $R^2$ terms flatten the potential of an independent inflaton and suppress the tensor-to-scalar ratio~\cite{Enckell2019,Antoniadis2018,Gialamas:2020induced}, and models growing faster than $R^2$ are constrained in Ref.~\cite{Dioguardi2022}. For constant couplings $f$ grows as $R^{(1+p)/(q-p)}$, where $p$ and $q$ are the degrees of $P_A$ and $P_B$, so faster growth requires $A_2\neq0$. Within the families \eqref{eq: special case consistent families} the $R^2$ term and a propagating condensate do not coexist, but the condensate can itself drive inflation (Section~\ref{section: Including torsion}).

\subsection{Holst terms and the Barbero--Immirzi field}
\label{section: Adding Holst}
The Holst densities make the condensate a dynamical Barbero--Immirzi (BI) parameter~\cite{TaverasYunes2008,CalcagniMercuri:2009}. For $A_1=A_2=A_3=0$ the Planck mass $\mathcal F$ is independent of $\lambda$, so the consistency conditions \eqref{eq: normal blind consistency conditions} hold with $\mu=0$ and require $\partial_\lambda\mathcal J=0$, which we satisfy with $H_1=H_2=0$. The proportional action \eqref{eq: general proportional action} is then
\begin{equation}
    \bL_{\rm BI} = \mathcal{J}\bbe^a\wedge \bbe^b \wedge\bR_{ab}+\mathcal{F}\epsilon_{abcd}\bbe^a \wedge\bbe^b \wedge\bR^{cd} + \mathcal{V}\epsilon_{abcd}\bbe^a \wedge\bbe^b \wedge\bbe^c \wedge\bbe^d\,,
\end{equation}
with the BI field $\beta=\mathcal J/\mathcal F$. Since $\bL_{\rm BI}$ has no torsion--scalar coupling, $\mathcal{T}=0$, which together with $\mathcal X=\mathcal Z=0$ fixes the torsion couplings in terms of the Holst couplings.\footnote{Explicitly, $C_1=2H_0/\rho$, $C_3=C_6=0$, constant $Y$ and $\tilde B=Q\rho+Y$.} The connection equation $\bDiff(\mathcal{F}\epsilon_{abcd}\bbe^a \wedge\bbe^b+ \mathcal{J}\bbe_c \wedge \bbe_d)=0$ gives the torsion
\begin{equation}
    \bt^a=\frac{1}{2}\bbe^a \left(\frac{\beta \bdiff\beta}{\beta^2 +4}+\frac{\bdiff\mathcal{F}}{\mathcal{F}}\right) + 2\star\left(\bbe^a \frac{\bdiff\beta}{\beta^2+4}\right)\,,
\end{equation}
with the Lorentzian Hodge dual of Section~\ref{section: notation}.  In the Euclidean form the Holst coupling is $i\mathcal J$, so that $\beta^2+4$ becomes $4-\beta_{\rm E}^2$ for a real Euclidean parameter $\beta_{\rm E}$, which vanishes at the self-dual values $\beta_{\rm E}=\pm2$. The torsion is sourced by $\bdiff\beta$ and $\bdiff\mathcal F$ and vanishes when both are constant~\cite{TaverasYunes2008}. Eliminating it gives the scalar--tensor theory of Section~\ref{section: e-fram scalartensor} with
\begin{equation}\label{eq: BI omega}
\omega_{\rm BD}+\frac32=\frac32\,\frac{1}{4+\beta^2}\left(\frac{\diff\beta}{\diff\ln\mathcal F}\right)^2\,,
\end{equation}
the kinetic term of a BI field. The condensate thus propagates wherever $\beta$ varies, and where $\beta$ is constant it is the usual BI parameter~\cite{Barbero:1995,Immirzi:1997}.

Unlike in the models of Refs.~\cite{TaverasYunes2008,CalcagniMercuri:2009}, the potential of the BI field cannot be chosen freely but is given by the Einstein-frame potential $U$ of Section~\ref{section: e-fram scalartensor}. The condensate also couples non-minimally, as a dilaton, through the Planck mass $\mathcal F$, and the resulting fifth force is suppressed by the Yukawa couplings of Section~\ref{section: spinor matter}. A non-constant BI field also sources axial torsion, which couples to the axial current of fermions~\cite{TorresGomez2009,Mercuri:2009}. Inflation driven by a field-dependent coefficient of the Holst invariant has been studied in Ref.~\cite{Gialamas:2024holst}.

\subsection{Torsion--scalar coupling}
\label{section: Including torsion}
The torsion--scalar coupling $\mathcal T$, which makes the condensate propagate in the $e$-frame family, can be combined with the Holst term. With $A_3=0$ the normal-blind proportional action \eqref{eq: general proportional action} is
\begin{equation}
    \bL \on \mathcal{F}\epsilon_{abcd}\bbe^a \wedge\bbe^b\wedge \bR^{cd} + \mathcal{J}\bbe^a \wedge\bbe^b \wedge\bR_{ab} + \mathcal{V}\epsilon_{abcd}\bbe^a\wedge \bbe^b \wedge\bbe^c \wedge\bbe^d+\mathcal{T}\bdiff\rho \wedge\bbe^a \wedge\bT_a\,.
\end{equation}
For the couplings chosen as in Appendix~\ref{app: higgs}, $\mathcal F,\mathcal J,\mathcal V$ and $\mathcal T$ are functions of $\rho$ only, and the action has the form of the Einstein--Cartan action of Higgs inflation with the Holst and Nieh--Yan terms~\cite{laangvik2021higgs}, with the condensate in place of the Higgs field and without an explicit kinetic term. With polynomial couplings $\mathcal F$, $\mathcal J$ and $\mathcal V$ vanish at $\rho=0$, so the Planck mass is entirely induced by the condensate, as in induced-gravity and scale-invariant models~\cite{Shaposhnikov:2008xb}. Solving the connection equation (Appendix~\ref{app: higgs}) generates the kinetic term,
\begin{equation}\label{eq: eff action Higgs}
    \bL_{\mathrm{eff}} \on \mathcal{F}\epsilon_{abcd}\bbe^a \wedge\bbe^b \wedge\mathring{\bR}^{cd}  + \mathcal{K}\bdiff\rho\wedge \star \bdiff\rho +  \mathcal{V}\epsilon_{abcd}\bbe^a \wedge\bbe^b\wedge \bbe^c \wedge\bbe^d\,,
\end{equation}
with $\mathcal K$ given in Eq.~\eqref{eq: K higgs}. Besides the term $(3/\mathcal F)\bdiff\mathcal F\wedge\star\bdiff\mathcal F$, the coefficient of $\bdiff\rho\wedge\star\bdiff\rho$ is $-3\left(\mathcal F\mathcal S-\mathcal J\partial_\rho\mathcal F\right)^2/[\mathcal F(4\mathcal F^2+\mathcal J^2)]$, with $\mathcal S\equiv\mathcal{T}+\partial_\rho\mathcal J$. It has the healthy sign for $\mathcal F>0$ and reduces to the $e$-frame and BI results of Sections~\ref{section: e-fram scalartensor} and~\ref{section: Adding Holst} for $\mathcal J=0$ and for $\mathcal J=\beta\mathcal F$, $\mathcal{T}=0$, respectively.

The condensate can drive inflation. Already for $\mathcal J=0$, that is in the $e$-frame family of Section~\ref{section: e-fram scalartensor}, the polynomial couplings
\begin{equation}\label{eq: plateau couplings}
A_0=a_0\rho\,,\qquad C_1=c_1\rho\,,\qquad B_0=0\,,\qquad B_1=4a_0+k\rho(\rho-\rho_0)\,,\qquad B_2=b\rho
\end{equation}
give $\mathcal F=a_0\rho^2$, a constant $\omega_{\rm BD}+\frac32=3c_1^2/(32a_0^2)$, and the Einstein-frame potential, written in the parametrisation of the $\alpha$-attractors~\cite{Kallosh:2013yoa,Galante:2014ifa},
\begin{equation}\label{eq: plateau}
U=U_\infty\left(1-\frac{\rho_0}{\rho}\right)^2=U_\infty\left(1-e^{-\sqrt{2/(3\alpha)}\,\varphi/M_{\rm P}}\right)^2\,,\qquad
U_\infty=\frac{6\mathcal F_0^2k^2}{a_0^2b}\,,\qquad \alpha=\left(\frac{c_1}{2a_0}\right)^2\,,
\end{equation}
where $\varphi=\sqrt{3\alpha/2}\,M_{\rm P}\ln(\rho/\rho_0)$ is the canonical field\footnote{Here $\alpha$ is determined by the torsion coupling $c_1$. Similarly, the geometry of the independent connection determines $\alpha$ in models with vector distortion~\cite{BeltranJimenez:2015pnp} (see also~\cite{Nakayama:2026nhg}), metric-affine gravity~\cite{Mikura:2020qhc,Iosifidis:2025pole,Andrei:2026maa} and Einstein--Cartan gravity~\cite{He:2024wqv,Karananas:2025alp}.}. This is the plateau potential of the $\alpha$-attractor E-models~\cite{Kallosh:2013yoa,Galante:2014ifa}, with $n_s\simeq1-2/N$ and $r\simeq12\alpha/N^2$ after $N$ e-folds, and $\alpha=1$ gives the potential of Starobinsky inflation~\cite{Starobinsky:1980te}. More generally, the potential has a plateau whenever $\omega_{\rm BD}$ tends to a constant and $\mathcal V$ grows as $\mathcal F^2$ at large $\rho$. A term $B_0\propto\rho^3$ adds a cosmological constant.

\subsection{Beyond normal-blindness: a massless vector}
\label{section: no normal blindness}
\label{section: no normal blindness example model}
The normal one-form $\bsigma$ has no Maxwell term on the proportional branch, for any couplings. Off the branch one is generated by eliminating the antisymmetric part of the second coframe. Without the conditions \eqref{eq: most general nb conditions} the one-form $\bsigma$ stays in the action, $\mathcal{T}$ no longer reduces to \eqref{eq: nb G}, and $\mathcal X$, $\mathcal Z$ need not vanish. The field equations and the generalised consistency conditions \eqref{eq: no normal-blindness consistency conditions} are given in Appendix~\ref{app: nnb}. On the proportional branch \eqref{eq: general proportional action} $\bsigma$ enters only through the torsion source $\boldsymbol u\equiv\mathcal N\rho\bsigma+\mathcal T\bdiff\rho$ and through the term $\bdiff\rho\,\wedge\bsigma\wedge\bdiff\bsigma$, for all couplings. For $A_3=0$ the connection is algebraic, and eliminating it gives terms quadratic in $\boldsymbol u$, such as the mass-like term $-3\boldsymbol u\wedge\star\boldsymbol u/(4\mathcal F)$ for $\mathcal J=0$, but no Maxwell term. Derivatives of $\bsigma$ therefore enter only through $\bdiff\rho\wedge\bdiff\bsigma$.

For constant $\rho$, $\bsigma$ is auxiliary, and for timelike $\bdiff\rho$, as in cosmology, its equation contains no time derivatives, so $\bsigma$ does not propagate. For spacelike $\bdiff\rho$ the term is a Chern--Simons term on the hypersurfaces of constant $\rho$, and with the mass-like term it gives the self-dual massive model in three dimensions~\cite{Townsend:1983xs}, with a single mode along these hypersurfaces. The Gauss--Bonnet coupling does not change this, since $\epsilon_{abcd}\bR^{ab}\wedge\bR^{cd}$ differs from its Levi-Civita value by an exact form and adds derivatives of $\bsigma$ only multiplied by $\bdiff\rho$. Hence $\bsigma$ is not an ordinary propagating vector in any proportional sector, and it is strongly coupled around vacua with constant condensate.

Off the proportional branch the second coframe has an antisymmetric part, which enters through the two-form $\boldsymbol B\equiv\bbe^a\wedge\bbf_a$, and $\bsigma$ can propagate with a Maxwell-like term $\bdiff\bsigma \wedge \star \bdiff\bsigma$. With a coupling function $c(\rho)$, the torsion invariants $\boldsymbol{\mathcal K}_5$, $\boldsymbol{\mathcal K}_7$ and the bimetric invariant $\boldsymbol{\mathcal O}=\frac{\rho}{2}\bdiff\rho\,\wedge\bsigma\wedge\boldsymbol B$ combine into
\begin{equation}\label{eq: sigma gauge}
c\big(\boldsymbol{\mathcal K}_5-\boldsymbol{\mathcal K}_7\big)+Q\boldsymbol{\mathcal O}\on-\frac{c\rho}{2}\bdiff\bsigma\,\wedge\boldsymbol B+\mathcal A\,\bdiff\bsigma\wedge\bdiff\bsigma\,,\qquad Q\rho=(c\rho)'\,,
\end{equation}
up to a total derivative, with $'\equiv\diff/\diff\rho$ and $\mathcal A'=c\rho/8$. This combination depends on $\bsigma$ only through $\bdiff\bsigma$ and is invariant under $\bsigma\to\bsigma+\bdiff\varpi$ (Appendix~\ref{app: sigma gauge}). We add it to the $e$-frame family \eqref{eq: special case e-frame} with $B_3=B_4=0$,
\begin{equation}\label{eq: sigma model}
\bL_\sigma=A_0\boldsymbol{\mathcal P}_0+C_1\big(\boldsymbol{\mathcal K}_1+\boldsymbol{\mathcal K}_2\big)+\sum_{n=0}^{2}B_n\boldsymbol{\mathcal V}_n+c\big(\boldsymbol{\mathcal K}_5-\boldsymbol{\mathcal K}_7\big)+Q\boldsymbol{\mathcal O}\,.
\end{equation}
Among the remaining terms only $B_2\boldsymbol{\mathcal V}_2$ contains the antisymmetric part of $\bbf^a$, quadratically, so the $f$-coframe equation stays algebraic. The antisymmetric part decouples from the trace and the symmetric part, which are eliminated as in Section~\ref{section: e-fram scalartensor}, and it is sourced by $\frac{c\rho}{2}\bdiff\bsigma$. Eliminating it exactly, together with the Lorentz connection, gives the vector--scalar--tensor theory
\begin{equation}\label{eq: sigma maxwell}
\bL_{\sigma,\rm red}=\mathcal F\epsilon_{abcd}\bbe^a\wedge\bbe^b\wedge\mathring{\bR}^{cd}+\frac{3}{\mathcal F}\bdiff\mathcal F\wedge\star\bdiff\mathcal F-\frac{3C_1^2}{4\mathcal F}\bdiff\rho\wedge\star\bdiff\rho+24\mathcal V\star1+\frac{c^2\rho}{16B_2}\bdiff\bsigma\wedge\star\bdiff\bsigma+\mathcal A\,\bdiff\bsigma\wedge\bdiff\bsigma\,,
\end{equation}
with $\mathcal F=\rho A_0$ and $\mathcal V$ as in Eq.~\eqref{eq: e-frame effective}. The vector part is a Maxwell term with a condensate-dependent coupling and an axion-like term, the symmetry $\bsigma\to\bsigma+\bdiff\varpi$ is exact, and since $\mathcal N=0$ for this choice, $\bsigma$ is massless. The model therefore propagates the graviton, the scalar and a massless vector, the field content found by Z{\l}o{\'s}nik and Westman~\cite{ZlosnikWestman}. The vector is healthy for $B_2<0$, and a positive cosmological constant then requires $B_0<0$. The phenomenology of the vector is discussed in Section~\ref{section: dilaton axion}.

\subsection{Gauss--Bonnet models}
\label{section: Weyl2}\label{section: PGT}
The Gauss--Bonnet density gives quadratic-curvature dynamics. Off the proportional branch it makes the second coframe the Schouten form, up to a multiple of the coframe.

On the proportional branch with $\mathcal{T}=\mathcal J=0$ the action is a parity-even Poincar\'e gauge theory~\cite{jimenez2020revisiting,lin2019ghost},
\begin{equation}
    \bL_{\mathrm{PGT}^+} = \rho A_3\epsilon_{abcd}\bR^{ab} \wedge\bR^{cd}+\mathcal{F}\epsilon_{abcd}\bbe^a \wedge\bbe^b\wedge \bR^{cd}+\mathcal{V}\epsilon_{abcd}\bbe^a \wedge\bbe^b\wedge \bbe^c\wedge \bbe^d\,,
\end{equation}
with coefficients depending on $\rho$ and $\lambda$. The first term would be topological only for constant $\rho A_3$, which polynomial couplings exclude. The proportional branch remains consistent in the presence of the Gauss--Bonnet term, but its spectrum remains to be studied.

Adding the $e$-frame torsion coupling gives the condensate a kinetic term but takes the theory off the proportional branch, since the term $\epsilon_{abcd}\bbe^a\wedge\bbf^b\wedge\bR^{cd}$ of the Gauss--Bonnet invariant \eqref{pala4} sources the $f$-coframe equation by the tracefree Ricci curvature. The equation stays algebraic, and the model
\begin{equation}\label{egbmodel}
\bL_{\rm GB}=A_0\boldsymbol{\mathcal P}_0+\sum_{n=0}^2B_n\boldsymbol{\mathcal V}_n+A_3\boldsymbol{\mathcal G}+C_1\big(\boldsymbol{\mathcal K}_1+\boldsymbol{\mathcal K}_2\big)
\end{equation}
admits an exact reduction. Let $\bP^a(\bomega,\bbe)$ be the Schouten one-form, defined by requiring that $\bC^{ab}\equiv\bR^{ab}-2\bbe^{[a}\bP^{b]}$ is Ricci-trace free, i.e. the Weyl two-form of $\bomega$. Then $\epsilon_{abcd}\bbe^a\wedge\bbf^b\wedge\bR^{cd}=2\epsilon_{abcd}\bbe^a\wedge\bbe^b\wedge\bbf^c\wedge\bP^d$, and the unique solution of the $f$-coframe equation for invertible $\bbe^a$ is
\begin{equation}\label{egbf}
\bbf^a=\frac{(4A_0-\rho B_1)\bbe^a+16A_3\bP^a}{2\mathcal B}\,,\qquad \mathcal B\equiv\rho B_2+\frac{16A_3}{\rho}\,.
\end{equation} 
The second coframe $\bbf^a$ is thus the Schouten form up to a multiple of the coframe\footnote{In earlier gaugings of the conformal group the corresponding field becomes the Schouten form once a torsion constraint is imposed~\cite{Kaku:1977}, and in tractor calculus it does so by the normality condition, $\nabla Y^A=\boldsymbol P^aZ^A{}_a$ (Section~\ref{section: tractors})~\cite{BaileyEastwoodGover:1994}. Here it follows from the field equation of $\bbf^a$.}.
Here the Lorentz connection remains independent. On Einstein metrics $\bP^a\propto\bbe^a$, so $\bbf^a$ is proportional to $\bbe^a$ there, and the Einstein vacua of Section~\ref{section: einstein branch} persist.

Substituting \eqref{egbf} gives 
\begin{equation}\label{egbreduced}
\begin{split}
\bL_{\rm GB,red}=&\rho A_3\epsilon_{abcd}\bC^{ab}\wedge\bC^{cd}+\frac{4\rho^2A_3B_2}{\mathcal B}\epsilon_{abcd}\bbe^a\wedge\bbe^b\wedge\bP^c\wedge\bP^d+\widetilde{\mathcal F}\epsilon_{abcd}\bbe^a\wedge\bbe^b\wedge\bR^{cd}+\\
&+\widetilde{\mathcal V}\epsilon_{abcd}\bbe^a\wedge\bbe^b\wedge\bbe^c\wedge\bbe^d+C_1\big(\boldsymbol{\mathcal K}_1+\boldsymbol{\mathcal K}_2\big)\,,
\end{split}
\end{equation}
with $\widetilde{\mathcal F}=\rho(\rho A_0B_2+4A_3B_1)/\mathcal B$ and $\widetilde{\mathcal V}=\rho B_0-(\rho B_1-4A_0)^2/(4\mathcal B)$. For $A_3=0$ these reduce to the $e$-frame model of Section~\ref{section: e-fram scalartensor}. The reduced theory is a quadratic-curvature metric-affine theory in which a Weyl-squared-type term, a term quadratic in the Schouten form, the Einstein--Hilbert term and a propagating condensate coexist. Since $\epsilon_{abcd}\bR^{ab}\wedge\bR^{cd}=\epsilon_{abcd}\bC^{ab}\wedge\bC^{cd}+4\epsilon_{abcd}\bbe^a\wedge\bbe^b\wedge\bP^c\wedge\bP^d$, the two quadratic terms combine into $\rho A_3\epsilon_{abcd}\bR^{ab}\wedge\bR^{cd}-(64A_3^2/\mathcal B)\epsilon_{abcd}\bbe^a\wedge\bbe^b\wedge\bP^c\wedge\bP^d$. For $\rho^2B_2\gg16A_3$ the Schouten term is suppressed, and the quadratic part reduces to a $\rho$-dependent Gauss--Bonnet coupling, the metric-affine counterpart of scalar--Gauss--Bonnet gravity~\cite{Sotiriou:2013qea,KoivistoMota:2006}. Whether the theory is free of ghosts, which in quadratic metric-affine gravity holds only in restricted regions~\cite{PercacciSezgin2020}, we leave open.

The simplest limit, without the Einstein--Hilbert term, isolates the Weyl-squared-type dynamics. For $A_0=B_1=B_2=C_1=0$, constant $A_3$ and $B_0=b_0+u\rho^2$, that is
\begin{equation}\label{schoutenmodel}
 \bL_{\rm Sch}=A_3\boldsymbol{\mathcal G}
 +\left(b_0+u\rho^2\right)
 \boldsymbol{\mathcal V}_0\,,
 \qquad A_3 u\neq0\,,
\end{equation}
the solution \eqref{egbf} is the Schouten form itself, $\bbf^a=\rho\bP^a/2$, and the reduced action is
\begin{equation}\label{schoutenreduced}
 \bL_{{\rm Sch},\rm red}=
 A_3\rho\epsilon_{abcd}\bC^{ab}\wedge\bC^{cd}
 +\rho\left(b_0+u\rho^2\right)
 \epsilon_{abcd}\bbe^a\wedge\bbe^b\wedge\bbe^c\wedge\bbe^d\,.
\end{equation}
With $\mathcal C\,\epsilon_{abcd}\bbe^a\wedge\bbe^b\wedge\bbe^c\wedge\bbe^d\equiv A_3\epsilon_{abcd}\bC^{ab}\wedge\bC^{cd}+b_0\epsilon_{abcd}\bbe^a\wedge\bbe^b\wedge\bbe^c\wedge\bbe^d$, the equation of the auxiliary condensate gives $\rho=\sqrt{-\mathcal C/(3u)}$ for $\mathcal C/u<0$. The effective Lagrangian $\frac23\mathcal C\rho\,\epsilon_{abcd}\bbe^a\wedge\bbe^b\wedge\bbe^c\wedge\bbe^d$ is then a non-analytic metric-affine Lagrangian of Weyl-squared type, $F(\mathcal C)\propto\mathcal C^{3/2}$. For $\vert A_3\epsilon_{abcd}\bC^{ab}\wedge\bC^{cd}\vert\ll\vert b_0\,\epsilon_{abcd}\bbe^a\wedge\bbe^b\wedge\bbe^c\wedge\bbe^d\vert$ the condensate is close to $\sqrt{-b_0/(3u)}$, and the leading term is the quadratic Weyl action of conformal gravity~\cite{Riegert:1984,MannheimKazanas:1989,Mannheim:2006,Maldacena:2011}, together with a volume term set by the condensate.

The Lorentz connection is not auxiliary but obeys $\bDlor[\rho\epsilon_{abcd}\bC^{cd}]=0$. The curvature $\bC^{ab}$ becomes the metric Weyl curvature only if $\bomega$ is restricted to be Levi-Civita, as in the constrained route to Weyl gravity of Ref.~\cite{ZlosnikWestman}. The model has no regular conformally flat vacuum. For $\bC^{ab}=0$ the coframe and $\rho$ equations require $b_0+u\rho^2=0$ and $b_0+3u\rho^2=0$, so $\rho=0$.

\subsection{Bimetric model}
\label{section: bimetric}
The two coframes allow a bimetric theory with action
\begin{equation}
  \bL_{\mathrm{bimetric}} = A_0(\rho)\boldsymbol{\mathcal P}_0 + A_1(\rho)\boldsymbol{\mathcal P}_1 + A_2(\rho)\boldsymbol{\mathcal P}_2 + \sum_{n=0}^4B_n(\rho)\boldsymbol{\mathcal V}_n\,.
\end{equation}
Unlike the Hassan--Rosen theory~\cite{hassan2012bimetric}, it has one connection, as in the bimetric theories of Ref.~\cite{alexandrov2019bi}. The Palatini densities supply the three kinetic terms $\epsilon_{abcd}\bbe^a\wedge\bbe^b\wedge\bR^{cd}$, $\epsilon_{abcd}\bbe^a\wedge\bbf^b\wedge\bR^{cd}$ and $\epsilon_{abcd}\bbf^a\wedge\bbf^b\wedge\bR^{cd}$, and the bimetric densities the five interaction terms. The connection equation
\begin{equation} \label{eq: bimetric connection eq}
    \epsilon_{abcd}\bDiff(\rho A_0 \bbe^a\wedge \bbe^b+\rho A_1\bbe^a \wedge\bbf^b+\rho A_2\bbf^a \wedge\bbf^b)=0
\end{equation}
involves both torsions, so the connection is in general not Levi-Civita for either coframe. The Planck masses $\rho A_i$ and the interaction coefficients depend on the condensate, so the model is a scalar extension of the single-connection bimetric theories of Ref.~\cite{alexandrov2019bi}. These are recovered, with constant Planck masses and interaction coefficients, only for couplings $A_i\propto1/\rho$, which are not polynomial. For $A_1=2\sqrt{A_0A_2}$ the connection equation becomes $\epsilon_{abcd}\bDiff(\bE^a\wedge \bE^b)=0$ with $\bE^a = \sqrt{\rho A_0}\bbe^a+\sqrt{\rho A_2}\bbf^a$, so the connection is Levi-Civita for $\bE^a$. The kinetic terms then combine into one for $\bE^a$, and $\bbe^a$ becomes auxiliary. Its algebraic equation, if solvable, leaves a potential built from $\bE^a$ alone, which can only be a $\rho$-dependent cosmological term\footnote{A massive graviton would require $\bbe^a$ to be a fixed reference coframe, which breaks diffeomorphism invariance~\cite{deRham:2010kj,Hinterbichler:2012cn}.}.  This special case is therefore single-metric gravity for $\bE^a$ with a massless graviton. Around proportional backgrounds the kinetic terms involve only the perturbation of $\rho A_0\bbe^a\wedge\bbe^b+\rho A_1\bbe^a\wedge\bbf^b+\rho A_2\bbf^a\wedge\bbf^b$, and the orthogonal combination of the coframes is auxiliary. The linearised theory therefore propagates a single massless spin-two field, as in Ref.~\cite{alexandrov2019bi}, and any further degrees of freedom are invisible at linear order.

\section{Phenomenology of a light condensate}
\label{section: pheno}

The condensate that generates spacetime geometry may also drive its accelerated expansion. Its mass is tied to the cosmological constant, but a scalar this light would ordinarily have to be nearly frozen to satisfy Solar System tests (Section~\ref{section: mass}). Here the condensate sets both the Planck mass and the fermion masses (Section~\ref{section: spinor matter}), which suppresses its force between heavy fermions (Section~\ref{section: EP}). If the QCD scale follows the Planck mass, the condensate can then evolve as dark energy (Section~\ref{section: cosmology}), with correlated signatures in the expansion history, the variation of mass ratios and the violation of the equivalence principle (Section~\ref{section: signatures}). Finally, Section~\ref{section: dilaton axion} considers an extension of the model, in which the vector of Section~\ref{section: no normal blindness} propagates and is produced as a dark photon.

\subsection{A cosmologically light scalar}
\label{section: mass}

In the $e$-frame family of Section~\ref{section: e-fram scalartensor}, the Einstein-frame potential $U(\rho)$ determines both the cosmological constant and the mass of the condensate at the vacuum $\rho_0$. The two are therefore related,
\begin{equation}\label{massLambda}
m_\rho^2=\frac{N}{\omega_{\rm BD}+\frac32}\,\Lambda\,,
\qquad
N\equiv\left.
\frac{\diff^2\ln U}{\diff(\ln\mathcal F)^2}
\right|_{\rho_0}\,,
\end{equation}
where $\omega_{\rm BD}$ is the Brans--Dicke parameter at the vacuum and $N$ measures the curvature of the potential in logarithmic variables. In the polynomial example \eqref{polyGR}, $N=12$. Since $\sqrt\Lambda\simeq1.4H_0$, the condensate has a mass of the order of the Hubble rate if $\omega_{\rm BD}+\frac32\sim N$, and it then becomes dynamical around the epoch of cosmic acceleration. Our benchmark below is this example with $\omega_{\rm BD}+\frac32=12$, with the condensate starting from the initial value $\rho_i=0.8\rho_0$.

A scalar this light is effectively massless in the Solar System. If matter couples minimally to the metric $g_{\mu\nu}$ of $\bbe^a$, it acts there as a Brans--Dicke field~\cite{Damour:1992we}, and the Cassini bound $\omega_{\rm BD}>4\times10^4$~\cite{Bertotti:2003} implies
\begin{equation}
m_\rho<0.017\,\sqrt{\frac{N}{12}}\,\sqrt\Lambda\,.
\end{equation}
The scalar is then much lighter than $H_0$. It has not evolved appreciably by today, and its potential energy acts as a cosmological constant. The bound assumes, however, that matter masses are constant in units of the metric of $\bbe^a$. Whether the condensate can evolve on cosmological time scales thus depends on how matter acquires its mass.

\subsection{Fermion masses and scalar charges}
\label{section: spinor matter}

In a pregeometric theory, matter masses may emerge together with the metric. We illustrate this with a matter spinor $\chi$ of the conformal group. Unlike the gravitational spinor $\psi$, it describes fermionic excitations in the broken phase. Such spinors have been coupled to the Cartan connection of the conformal group~\cite{ZlosnikWestman}, and they describe four-dimensional fermions also in the embedding formalism~\cite{Weinberg:2010fx} and in tractor calculus~\cite{Gover:2008sw,Shaukat:2009hm,Francois:2019}. There are many ways to couple $\chi$ to the conformal connection, but some physical requirements cannot be escaped:
\begin{enumerate}
\item The action is a four-form. The kinetic term includes one instance of $\bDiff\chi$ and hence three coframes $\bbe^A$, and the Yukawa term four.
\item The action is real. For a kinetic term $\bar\chi X_K\overleftrightarrow{\bDiff}\chi$ with $X_K$ consisting of an even number of $\Gamma_A$ matrices, this requires $X_K^R=X_K$, where $R$ denotes the product in reversed order, e.g.\ $(\Gamma_A\Gamma_B)^R=\Gamma_B\Gamma_A$. Similarly, a Yukawa term $\bar\chi X_Y\chi$ with an even number of $\Gamma_A$ matrices is real if $X_Y^R=-X_Y$.
\item The action contains no ghosts. A kinetic term that is purely off-diagonal in the conformal chiralities\footnote{Conformal chirality refers to the chirality defined by the projection operators in \eqref{projections}.}, pairing $\chi_+$ only with $\chi_-$, has signature $(4,4)$, so one of the two Dirac fermions in $\chi$ is a ghost.
\end{enumerate}
In addition, we assume for simplicity that
\begin{enumerate}\setcounter{enumi}{3}
\item the kinetic and Yukawa terms do not mix $\chi_+$ and $\chi_-$. Since each $\Gamma_A$ exchanges them, $X_K$ and $X_Y$ consist of an even number of $\Gamma$ matrices. For the kinetic term this also follows from requirement~3.
\item the mass arises from a single Yukawa coupling to the bivector of the null pair.
\end{enumerate}
More general couplings are left for future work. We take the action
\begin{equation}\label{matteraction}
\bL_\chi=
\frac{1}{2\cdot3!}\,
\bbe^A\wedge\bbe^B\wedge\bbe^C\wedge
\left(
\bar\chi\,\tfrac12[\Phi^G\Gamma_G,\Gamma_{ABC}]\bDiff\chi
-\bDiff\bar\chi\,\tfrac12[\Phi^G\Gamma_G,\Gamma_{ABC}]\chi
\right) -\frac{iy}{4!}\,\boldsymbol{\mathcal V}_0\,\bar\chi\,\Gamma^6\chi\,,
\end{equation}
where $\Phi^A=\frac12(\phi_-^A+\phi_+^A)$, $\bDiff\chi=\bdiff\chi+\frac14\bomega_{AB}\Gamma^{AB}\chi$ and $\bDiff\bar\chi=\bdiff\bar\chi-\frac14\bomega_{AB}\bar\chi\Gamma^{AB}$. The first term is the kinetic term, and the second is a Yukawa coupling, with constant $y$, through the four-form
$\boldsymbol{\mathcal V}_0$ of \eqref{bimetric}, which contains the null pair. Both are polynomial in the gravitational spinor and vanish in the pregeometric phase. The vector $\Phi^A$ satisfies requirement 3. The commutator satisfies
requirement 2, as does the Yukawa term, since
$i\Gamma^6=\Gamma_{012345}$ in the Lorentzian form changes sign under reversal
(Appendix~\ref{app: matter}). The coupling to the normal-blind gravitational sector is made consistent by the multiplier term \eqref{eq: sigma multiplier}.

On the Einstein branch of Section~\ref{section: einstein branch}, where the coframes are proportional, $\bbf^a=\lambda\bbe^a$, a spinor $\chi$ of definite conformal chirality, $\Gamma^6\chi=\pm\chi$, describes a single Dirac fermion of the coframe $\bbe^a$. Besides the Yukawa coupling, its mass receives a contribution from the covariant derivative, since the conformal connection has components proportional to the coframe. In units of the metric of $\bbe^a$, the mass is (Appendix~\ref{app: matter})
\begin{equation}\label{mattermass}
m_\chi=\frac{|2(1-\lambda)+y\rho|}{\sqrt\rho}\,,
\end{equation}
where $y\rho$ is the Yukawa contribution and $2(1-\lambda)$ that of the connection. The formula holds at each point also when the condensate varies. In these units the natural scale is that of the condensate at the vacuum,
\begin{equation}\label{condensate scale}
M_c\equiv\frac{1}{\sqrt{\rho_0}}\,.
\end{equation}
A fermion much heavier than $M_c$ owes its mass to the Yukawa term. In the polynomial example $\lambda=\Lambda/(12M_c^2)$ at the vacuum (Appendix~\ref{app: second metric}). We consider $M_c\gg H_0$, so that $\lambda\ll1$, and neglect $\lambda$ from here on.

The scalar force depends on how the mass varies with the condensate relative to the Planck mass, which in units of the metric of $\bbe^a$ is $2\sqrt{\mathcal F}$ and itself depends on $\rho$. We take $\mathcal F=\rho A_0$ with constant $A_0$. Then
\begin{equation}\label{mass ratio}
\frac{m_\chi}{2\sqrt{\mathcal F}}
=\frac{1}{2\sqrt{A_0}}
\left|y+\frac{2}{\rho}\right|\,.
\end{equation}
The Yukawa contribution is thus constant in Planck units, and only the contribution of the conformal connection makes the ratio depend on the condensate. 
To quantify this dependence, we define the strength of the coupling of a
body of mass $m$ to the condensate, its scalar charge, as
\begin{equation}\label{fifthforce}
S\equiv-2\,\frac{\diff\ln(m/\sqrt{\mathcal F})}{\diff\ln\rho}\,.
\end{equation}
The factor $-2$ normalises $S=1$ for matter minimally coupled to the metric
of $\bbe^a$, whose mass is constant in units of that metric, as the Cassini
bound of Section~\ref{section: mass} assumes, while $S=0$ for matter decoupled from
the condensate. The scalar force between two bodies $A$ and $B$ is $S_AS_B/(2\omega_{\rm BD}+3)$ times their gravitational attraction in GR~\cite{Damour:1992we}. For $\chi$, \eqref{mass ratio} gives
\begin{equation}\label{scalar charge}
S_\chi=\frac{4\epsilon_\chi}{m_\chi\sqrt\rho}\,,
\end{equation}
where $\epsilon_\chi$ is the sign of $2+y\rho$. At the vacuum, therefore,
\begin{equation}\label{universal charge}
m_\chi S_\chi=4\epsilon_\chi M_c\,.
\end{equation}
The condensate thus couples to the number rather than to the mass of nonrelativistic fermions. In this matter model, every fermion carries a charge of the same magnitude, set by $M_c$ alone and independent of its Yukawa coupling. The scalar force is therefore suppressed for fermions much heavier than $M_c$. The bounds and signatures derived below all follow from \eqref{universal charge}. The remaining interactions of $\chi$ with the condensate involve its gradient and do not contribute appreciably to the long-range force between bodies without net spin (Appendix~\ref{app: matter}).

\label{section: dilaton}

\subsection{Suppression of the fifth force}
\label{section: EP}

The suppression reflects an approximate scale symmetry: the Yukawa masses and, for constant $A_0$, the Planck mass both grow as $\sqrt\rho$, and the condensate acts as a dilaton, as in cosmon and Higgs--dilaton models~\cite{Wetterich:1987fm,Shaposhnikov:2008xb} and scale-invariant Palatini gravity~\cite{Gialamas:2020induced}. The symmetry is the global rescaling $\psi\to e^s\psi$, which is distinct from the conformal gauge symmetry. It is broken by polynomial gravitational interactions and, in the fermion masses, by the contribution of the connection.

The charges \eqref{universal charge} do not by themselves determine the fifth force, since most of the mass of ordinary matter originates from QCD. We assume that the QCD scale, which sets the nucleon
mass, is generated relative to the Planck scale, so that $\Lambda_{\rm QCD}/M_{\rm P}$ is independent of the condensate. This is compatible with the absence of intrinsic mass scales in the gauge sector if the strong coupling is fixed at the Planck scale and the quantum prescription preserves the corresponding scaling~\cite{Wetterich:1987fm,Shaposhnikov:2008xb}. It is an assumption about the quantum theory. In coupled quintessence the decoupling of baryons is likewise a separate assumption~\cite{Amendola:1999er}. If instead $\Lambda_{\rm QCD}$ were fixed in units of the metric of $\bbe^a$, ordinary matter would carry a scalar charge of order unity~\cite{Damour:2010rp}, and the Cassini bound would exclude the Hubble-scale mass of our benchmark.

Under this assumption, the nucleon mass $m_N$ depends on the condensate only through the quark masses $m_q$. The scalar charge $S_N$ of the nucleon then follows from the quark charges
$S_q$ through the dependence of $m_N$ on each quark mass. Since every quark carries the same $m_qS_q=4\epsilon_qM_c$ by \eqref{universal charge}, for equal signs $\epsilon_q$
\begin{equation}
|S_N|=\frac{1}{m_N}\Bigl|\sum_q\frac{\partial m_N}{\partial m_q}\,m_qS_q\Bigr|
\simeq\frac{4M_c}{m_N}\sum_q\frac{\partial m_N}{\partial m_q}
\simeq60\,\frac{M_c}{m_N}
\end{equation}
at the vacuum, where $\sum_q\partial m_N/\partial m_q\simeq15$ from the measured nucleon sigma terms~\cite{Hoferichter:2015dsa,FLAG:2024oxs}.
Ordinary matter therefore carries nearly the same small charge per unit mass. The composition dependence arises from the electrons and from the sensitivity of nuclear binding to the quark masses~\cite{Damour:2010rp}.  
For titanium and platinum, the parametrisation of the nuclear binding in Ref.~\cite{Damour:2010rp} gives $|S_{\rm Ti}-S_{\rm Pt}|\simeq2.7\,M_c/m_N$ at the vacuum for electron and quark charges of equal sign.

For a long-range scalar, the differential acceleration of two bodies $A$ and $B$ towards the Earth is~\cite{Damour:1992we,Damour:2010rp}
\begin{equation}\label{eotvos}
\eta_{\rm E}\simeq
\frac{S_\oplus(S_A-S_B)}{2\omega_{\rm BD}+3}\,,
\end{equation}
where $S_\oplus\simeq S_N$ is the charge of the Earth. For the benchmark value $\omega_{\rm BD}+\tfrac32=12$ of
Section~\ref{section: mass}, the MICROSCOPE measurement with titanium and platinum, $\eta_{\rm E}=(-1.5\pm2.3\pm1.5)\times10^{-15}$ ~\cite{Touboul:2022yrw} gives $M_c\lesssim30\,{\rm eV}$ at 95 per cent confidence, with an uncertainty of order two from the nuclear binding. The Cassini bound, which for bodies of charge $S_N$ constrains $(\omega_{\rm BD}+\frac32)/S_N^2$, gives the weaker limit $M_c\lesssim0.3\,{\rm MeV}$. A condensate with a Hubble-scale mass is therefore compatible with local tests of gravity if $M_c$ is below a few tens of electronvolts.

Two issues lie outside this classical derivation. First, the contribution of the connection makes the condensate potential sensitive to quantum corrections. For the top quark and $M_c\sim1\,{\rm eV}$, a fermion loop gives the potential a slope that exceeds the dark-energy density by about forty orders of magnitude. The light condensate therefore requires a tuning comparable to that of the cosmological constant, as in other models of quintessence coupled to matter~\cite{Kolda:1998wq}. Second, the mass formula \eqref{mattermass} describes a vector-like fermion, whose Dirac mass comes from a coupling to the null pair rather than from a Higgs doublet. Its extension to the chiral matter content of the Standard Model remains open. A Higgs mass parameter generated by a coupling to $\rho$ could likewise make the electroweak scale constant in Planck units, as in Higgs--dilaton models~\cite{Shaposhnikov:2008xb}.

\subsection{Thawing dark energy}
\label{section: cosmology}

Neglecting the suppressed coupling to ordinary matter and possible contributions from neutrinos with large scalar charges, the condensate evolves as an uncoupled quintessence field. For constant $C_1$, the canonical Einstein-frame field is
\begin{equation}\label{canonical field}
\varphi=\sqrt{\omega_{\rm BD}+\tfrac32}\,
M_{\rm P}\ln\frac{\rho}{\rho_0}\,,
\end{equation}
and in the polynomial example \eqref{polyGR} its potential is
\begin{equation}\label{polyU}
U(\rho)=M_{\rm P}^2\Lambda\,
\frac{\rho_0^4}{\rho^3(4\rho_0-3\rho)}\,.
\end{equation}
While $H\gg m_\rho$, Hubble friction holds the condensate near its initial value $\rho_i$. It starts rolling towards the minimum when $H\sim m_\rho$. The mass relation \eqref{massLambda} thus determines the characteristic epoch of thawing, which for $\omega_{\rm BD}+\frac32\sim N$ is around the present epoch. The initial displacement, which the theory does not fix, determines its amplitude.

\begin{figure}[t]
\centering
\includegraphics[width=0.8\textwidth]{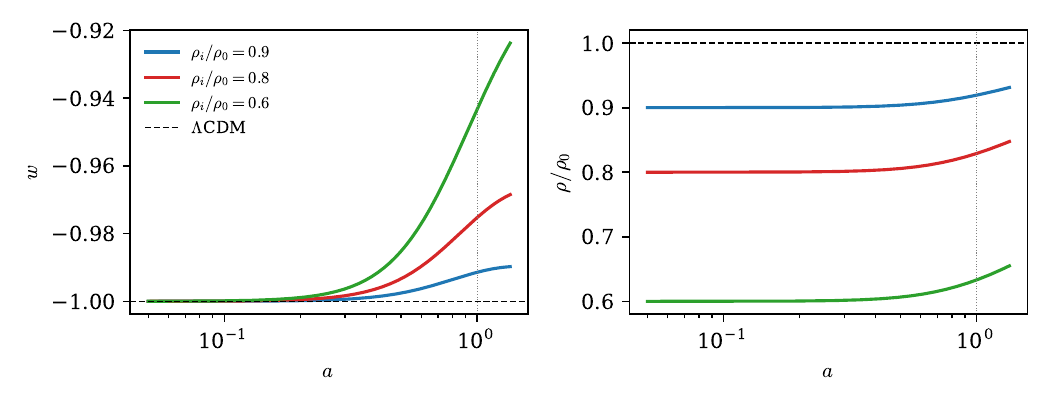}
\caption{Thawing of the condensate in the polynomial example
\eqref{polyGR} with $\omega_{\rm BD}+\frac32=12$.
The Einstein-frame Friedmann equations are integrated with
$\Omega_{\rm m}=0.31$ for three initial values of the condensate.
Left: the dark-energy equation of state.
Right: the condensate.
Fits to $w=w_0+w_a(1-a)$ over $0\leq z\leq1$,
with uniform weight in $\ln a$, give
$1+w_0\simeq0.009$, $0.025$, $0.058$ and
$w_a\simeq-1.5(1+w_0)$. Here $z$ is the redshift and $a$ is the scale factor, with $a=1$ today.}
\label{fig:cosmo}
\end{figure}

Figure~\ref{fig:cosmo} illustrates the resulting thawing quintessence~\cite{Caldwell:2005tm,Scherrer:2007pu} for three initial displacements. The plots are obtained by numerically integrating the Friedmann equations for the $e$-frame model in the Einstein frame \eqref{eq: e-frame action in Einstein frame}, assuming pressureless matter and vanishing scalar charges of the matter species. The condensate is initially at rest in the early universe. Hubble friction holds it fixed as long as the Hubble rate exceeds its mass, so the result does not depend on the starting point of the integration. The scale of the potential is fixed such that the present-day Hubble rate is $H_0$. A displacement of ten per cent gives a deviation from a cosmological constant of about one per cent today, while our benchmark has $1+w_0\simeq0.025$.

The equation of state follows the usual thawing relation
$w_a\simeq-1.5(1+w_0)$~\cite{Caldwell:2005tm}.
The tracks lie in the quadrant $w_0>-1$, $w_a<0$ favoured by the DESI analysis~\cite{DESI:2025zgx,Gialamas:2025pwv}, although their deviations from $\Lambda$CDM are smaller than those preferred by the data. As a canonical scalar, the condensate cannot cross $w=-1$.

\subsection{Correlated observational signatures}
\label{section: signatures}

Unlike an uncoupled quintessence field, the evolving condensate changes the fermion masses in Planck units. The same coupling that produces a composition-dependent fifth force therefore also produces a cosmological variation of mass ratios. Both effects can be related to the equation of state of dark energy.

\paragraph{Varying mass ratios.}
Since the QCD scale is assumed to follow the Planck mass (Section~\ref{section: EP}), the proton mass is much less sensitive to the condensate than the electron mass, whose charge $|S_e|=4M_c/m_e$ is about a hundred times that of the nucleon. Neglecting the variation of the proton mass, \eqref{mass ratio} gives to first order in $M_c/m_e$ the change in the proton-to-electron mass ratio $\mu=m_p/m_e$ at redshift $z$ relative to today,
\begin{equation}\label{mu variation}
\frac{\Delta\mu}{\mu}(z)
\simeq\frac{2\epsilon_eM_c}{m_e}
\left(\frac{\rho_0}{\rho(0)}
-\frac{\rho_0}{\rho(z)}\right)\,,
\end{equation}
where $\rho(0)$ is the present value of the condensate. The evolution of the condensate is related to the dark-energy equation of state through the kinetic energy of the canonical field \eqref{canonical field},
$(\diff\varphi/\diff\ln a)^2
=3(1+w)\Omega_{\rm DE}M_{\rm P}^2$. Differentiating \eqref{mu variation} then gives
\begin{equation}\label{mu rate}
\frac{\diff\ln\mu}{\diff\ln a}
=\frac{2\epsilon_eM_c}{m_e}\,
\frac{\rho_0}{\rho}\,
\mathrm{sgn}(\dot\rho)
\sqrt{\frac{3(1+w)\Omega_{\rm DE}}
{\omega_{\rm BD}+\frac32}}
\simeq\frac{2\epsilon_eM_c}{m_e}\,
\mathrm{sgn}(\dot\rho)
\sqrt{\frac{3(1+w)\Omega_{\rm DE}}
{\omega_{\rm BD}+\frac32}}\,.
\end{equation}
The approximate form holds for small field excursions, $\rho\simeq\rho_0$. The expansion history thus determines the time dependence of $\mu$, with an amplitude proportional to $M_c/\sqrt{\omega_{\rm BD}+\frac32}$.

\begin{figure}[t]
\centering
\includegraphics[width=0.48\textwidth]{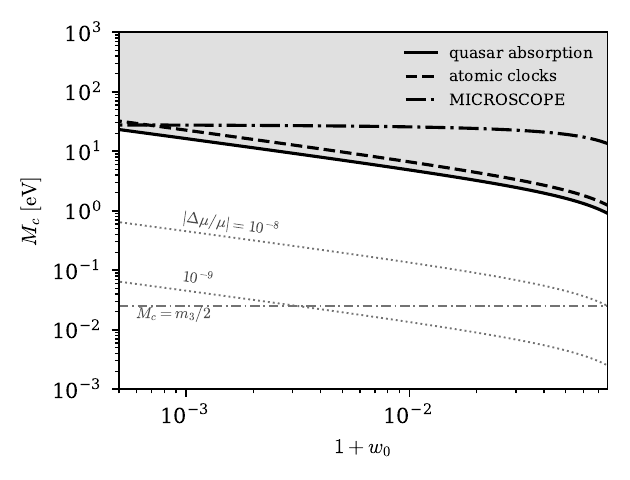}
\caption{Upper bounds on the condensate scale $M_c$ at
95 per cent confidence along the thawing tracks of the
polynomial example \eqref{polyGR} with
$\omega_{\rm BD}+\frac32=12$ and $\rho_i<\rho_0$.
The shaded region is excluded by measurements of the variation
of $\mu$, which constrain $M_c$ more strongly than tests of gravity.
Dotted lines indicate the values of $M_c$ that give $|\Delta\mu/\mu|=10^{-8}$ and $10^{-9}$ at $z=0.89$.
The horizontal line corresponds to the largest $M_c$ for which
the heaviest neutrino in the minimal normal ordering can acquire
its mass without a cancellation.
At fixed $1+w_0$, the bounds from varying $\mu$ scale approximately
as $\sqrt{\omega_{\rm BD}+\frac32}$.}
\label{fig:bounds}
\end{figure}

Methanol absorption towards the quasar PKS~1830$-$211 at $z=0.89$ gives $\Delta\mu/\mu=(-1.0\pm1.3)\times10^{-7}$~\cite{Bagdonaite:2013sia}, and atomic clocks give the present drift $\diff\ln\mu/\diff t=(-0.8\pm3.6)\times10^{-17}\,{\rm yr}^{-1}$~\cite{Lange:2020cul}. On our benchmark track, these imply
$M_c\lesssim3\,{\rm eV}$ and $M_c\lesssim4\,{\rm eV}$,
respectively, at 95 per cent confidence, stronger than the bound $M_c\lesssim 30\,{\rm eV}$ from MICROSCOPE in Section~\ref{section: EP}. Figure~\ref{fig:bounds} shows how these bounds depend on the deviation from a cosmological constant.

\paragraph{A consistency relation.}
The variation of $\mu$ and the differential acceleration of two test bodies are governed by the same scalar charges. Both $\eta_{\rm E}$ in \eqref{eotvos} and the square of the approximate form of \eqref{mu rate} are proportional to $M_c^2/(\omega_{\rm BD}+\frac32)$. With $S_\oplus\simeq60\,M_c/m_N$ and $|S_{\rm Ti}-S_{\rm Pt}|\simeq2.7\,M_c/m_N$ from Section~\ref{section: EP}, their ratio today is, for the titanium and platinum test bodies of MICROSCOPE,
\begin{equation}\label{eta mu}
|\eta_{\rm E}|
\simeq
\frac{60\times2.7}{24\,\Omega_{\rm DE}}
\left(\frac{m_e}{m_N}\right)^2
\frac{1}{1+w_0}
\left(\frac{\diff\ln\mu}{\diff\ln a}\right)_0^2
\approx
\frac{3\times10^{-6}}{1+w_0}
\left(\frac{\diff\ln\mu}{\diff\ln a}\right)_0^2\,,
\end{equation}
where $\Omega_{\rm DE}\simeq0.69$. The numerical coefficient inherits from $|S_{\rm Ti}-S_{\rm Pt}|$ the assumption of electron and quark charges of equal sign and the uncertainty of the nuclear binding. Within these assumptions, measurements of the dark-energy equation of state and of the present drift of $\mu$ predict the violation of the equivalence principle independently of $M_c$ and $\omega_{\rm BD}$. On the benchmark track, the atomic-clock bound $|\diff\ln\mu/\diff t|\lesssim8\times10^{-17}\,{\rm yr}^{-1}$ thus implies $|\eta_{\rm E}|\lesssim2\times10^{-16}$. A crossing of $w=-1$ would rule out the scenario, since the condensate is a canonical scalar.

\paragraph{Expected magnitude.}
The theory does not fix $M_c$, but the lightest fermions restrict it. By \eqref{mattermass}, a fermion whose Yukawa and connection contributions do not cancel has $m_\chi\geq2M_c$. If neutrinos acquire Dirac masses in this way, reproducing $m_3\simeq0.05\,{\rm eV}$ for the heaviest neutrino in the minimal normal ordering without a cancellation requires $M_c\lesssim0.025\,{\rm eV}$. At this scale, the benchmark predicts $|\Delta\mu/\mu|\simeq3\times10^{-9}$ at the redshift $z=0.89$ of the methanol bound, two orders of magnitude below the current bound. The lighter neutrinos then carry large scalar charges, as in growing-neutrino quintessence~\cite{Amendola:2007yx,Wetterich:2007kr}, but with the charge fixed by \eqref{universal charge} as $|S_\nu|=4M_c/m_\nu$ instead of a free coupling. The cosmological evolution of these neutrinos is not included in the present analysis. For still smaller $M_c$, the variation of mass ratios and the composition-dependent fifth force become negligible.

\paragraph{The fine-structure constant.}
The gauge kinetic terms, in contrast to the fermion masses, are independent of the condensate. A variation of the fine-structure constant is nevertheless induced through the fermion mass thresholds in the one-loop running of $\alpha$. The electron threshold alone gives, by Eq.~(3) of Ref.~\cite{Chacko:2002mf}, the estimate $|\Delta\alpha/\alpha|\sim(2\alpha/3\pi)|\Delta\mu/\mu|\approx1.5\times10^{-3}|\Delta\mu/\mu|$. A much larger variation of $\mu$ than of $\alpha$ would thus distinguish this matter coupling from a direct coupling of dark energy to electromagnetism~\cite{Uzan:2024ded}.

\subsection{Dark photon production}
\label{section: dilaton axion}

The rolling condensate may also produce dark radiation. By Section~\ref{section: no normal blindness}, the $e$-frame family admits a consistent extension in which the normal one-form $\bsigma$ is a massless gauge field, with one new coupling function $c(\rho)$.
Its Einstein-frame Lagrangian is
\begin{equation}\label{eq: dilaton axion}
\mathcal L_\sigma
=-\frac14\varepsilon(\rho)F_{\mu\nu}F^{\mu\nu}
-\frac14h(\rho)F_{\mu\nu}\tilde F^{\mu\nu}\,,
\qquad
\varepsilon=-\frac{c^2\rho}{8B_2}\,,
\qquad
h'=-\frac{c\rho}{4}\,,
\end{equation}
where $F_{\mu\nu}=\partial_\mu\sigma_\nu-\partial_\nu\sigma_\mu$,
$\tilde F^{\mu\nu}$ is its dual, and $B_2$ is a coupling of the $e$-frame action.
The condensate acts as both the dilaton and the axion of the vector. Such couplings have been studied in the contexts of black hole hair~\cite{GHS:1991,Herdeiro:2018,Zhang:2024axionhair}, helical magnetogenesis~\cite{Ratra:1992,Garretson:1992,CapriniSorbo:2014} and axio-dilaton dark sectors~\cite{Smith:2024axiodilaton,Alexander:2026}. Here, however, the two couplings originate from the single function $c(\rho)$ and the gravitational coupling $B_2$.
For $c=\zeta\rho$ and constant $B_2$, both scale as $\rho^3$, up to an irrelevant additive constant in $h$, and the relative strength of the axion coupling is the constant $r\equiv|h|/\varepsilon=2|B_2|/(3|\zeta|)$.

To retain the vector, we use the $\bsigma$-independent matter action of Appendix~\ref{app: matter}. The preceding matter couplings remain unchanged, and the vector interacts with matter only indirectly through the condensate, making it a dark photon.

The homogeneous and isotropic background allows only a temporal component of the vector, which is pure gauge, so the background cosmology is again that of quintessence. The polynomial example \eqref{polyGR} cannot be used for this extension, since a positive cosmological constant there requires $B_2>0$, whereas a healthy vector, $\varepsilon>0$, requires $B_2<0$. In the example \eqref{eq: dilaton axion example} of Appendix~\ref{app: matter}, with $\omega_{\rm BD}+\frac32=N$ and $\rho_i=0.8\rho_0$, we obtain
$1+w_0\simeq3\times10^{-3}$ and
$\diff\ln\rho/\diff\ln a\simeq0.09$ today.
 
Dark photons are produced from the fluctuations of $\bsigma$, which are amplified by the rolling condensate.
In conformal time $\eta$ and in the gauge $\sigma_0=0$, $\partial_i\sigma_i=0$, the Fourier modes of $\sigma_i$ have two circular polarisations with amplitudes $A_\pm(\eta,k)$, which obey
\begin{equation}
\partial_\eta^2 A_\pm
+\frac{\partial_\eta\varepsilon}{\varepsilon}
\partial_\eta A_\pm
+\left(k^2\mp k\frac{\partial_\eta h}{\varepsilon}\right)A_\pm
=0\,,
\end{equation}
where the second term arises because the condensate also changes the coefficient $\varepsilon$ of the Maxwell term. While the condensate rolls, one helicity is tachyonic for $k<|\partial_\eta h|/\varepsilon=2\xi aH$, where
\begin{equation}
\xi\equiv\frac{|\dot h|}{2\varepsilon H}
=\frac32 r\left|\frac{\diff\ln\rho}{\diff\ln a}\right|\simeq0.13\,r
\end{equation}
today. This is particle production driven by the background, not an instability of the vacuum, and it ends when the condensate settles. The condensate can thus transfer energy into helical dark radiation, as in dissipative axion models~\cite{AnberSorbo:2010} and dark-energy radiation~\cite{Berghaus:2023DER}.

The stationary estimate for the energy density of $\bsigma$ field is
$\sim10^{-4}H^4e^{2\pi\xi}/\xi^3$~\cite{AnberSorbo:2010}
and reaches the critical density at $H\simeq H_0$ for $\xi\simeq48$,
corresponding to $r\sim4\times10^2$.
The actual impact on the expansion history requires a calculation of the transient production and its backreaction on the condensate. Without significant production, the vector contributes as free dark radiation if populated in the early universe.

Table~\ref{tab:pheno} summarises the observational consequences of the light-condensate scenario and its vector extension.

\begin{table}[t]
\caption{Phenomenology of the light condensate.
Numerical estimates refer to the polynomial example \eqref{polyGR}
with $\omega_{\rm BD}+\frac32=12$ and $\rho_i=0.8\rho_0$,
except for the dark photon, for which we use
\eqref{eq: dilaton axion example} with
$\omega_{\rm BD}+\frac32=N$ and the same initial displacement.}
\label{tab:pheno}
\renewcommand{\arraystretch}{1.3}
\begin{ruledtabular}
\begin{tabular}{llll}
Observable & Prediction & Constraint / test & Section \\
\hline
Scalar mass
& $m_\rho^2=N\Lambda/(\omega_{\rm BD}+\frac32)$
& Matter-dependent Cassini bound
& \ref{section: mass} \\
Fifth force
& $|S_N|\simeq60\,M_c/m_N$
& Cassini: $M_c\lesssim0.3\,{\rm MeV}$
& \ref{section: EP} \\
Dark energy
& $w_a\simeq-1.5(1+w_0)$
& Thawing evolution, $w\geq-1$
& \ref{section: cosmology} \\
Varying $\mu$
& Rate determined by \eqref{mu rate}
& Quasars, clocks: $M_c\lesssim3$--$4\,{\rm eV}$
& \ref{section: signatures} \\
Equivalence principle
& Consistency relation \eqref{eta mu}
& MICROSCOPE: $M_c\lesssim30\,{\rm eV}$
& \ref{section: signatures} \\
Varying $\alpha$
& $|\Delta\alpha/\alpha|\sim1.5\times10^{-3}|\Delta\mu/\mu|$
& Relative variation of the two constants
& \ref{section: signatures} \\
Dark photon
& $\xi\simeq0.13r$
& Possible production of helical dark radiation
& \ref{section: dilaton axion} \\
\end{tabular}
\end{ruledtabular}
\end{table}

\section{Conclusions}
\label{section: conclusions}

In Section \ref{section: theory} we constructed a conformal spinor theory in which spacetime geometry emerges through symmetry breaking. A single spinor in the Euclidean real form generates two real null vectors, whose covariant derivatives are the coframes. The vanishing-spinor configuration is topological, while in the broken phase the null pair and the soldering structure are dynamical rather than prescribed.

Einstein gravity, studied in Section \ref{section: sectors}, arises as a consistent sector of the complete field equations, not merely by restricting the action. In a family of polynomial models, the second coframe and connection can be eliminated exactly, yielding GR with a cosmological constant $\Lambda$ or GR with one healthy scalar (Proposition \ref{prop: e-frame}) whose mass is tied to $\Lambda$. More generally, Einstein vacua exist for an open set of couplings (Proposition \ref{prop: einstein}), while other sectors give rise to scalar, vector and higher-curvature dynamics considered in Section \ref{section: theory space}. In the phenomenological example of Section \ref{section: pheno}, Yukawa couplings can suppress the fifth force of a light condensate, allowing it to evolve as dark energy if the QCD scale tracks the Planck mass. Its equation of state then fixes the ratio of the equivalence-principle violation to the squared drift of the proton-to-electron mass ratio.

The framework opens several directions for further investigation. At the defects of Section~\ref{section: phases}, the metric of Einstein gravity degenerates while the fundamental fields can remain regular, suggesting a pregeometric cosmology. It remains to be established whether the dynamics admits transitions through such configurations and whether the beginning of spacetime geometry can be understood in this way. For black holes, open questions are whether their singularities correspond to zeros of the condensate and whether black holes can carry scalar hair (Section~\ref{section: einstein branch}). 

The Wick rotation to the Lorentzian form of the theory requires a choice of time direction (Section~\ref{actions}), whose dynamical selection within the spinor formulation remains to be implemented. Further questions are whether the chiral matter content of the Standard Model can be derived from the spinor formulation and whether its gauge interactions can arise from an extension of the conformal symmetry.

On the phenomenological side, the condensate relates otherwise disparate physical scales. A classification of matter couplings, analogous to that given here for gravity, would clarify which of the predictions derived from the particular matter action \eqref{matteraction} are generic. The relation of the condensate to dimensional transmutation in the matter sector, the hierarchy between gravitational and particle physics scales, and the radiative stability of its cosmologically small mass remain to be understood. The consistency relation \eqref{eta mu} motivates a joint analysis of dark energy, varying mass ratios and tests of the equivalence principle. The cosmological evolution of neutrinos, the production of dark radiation (Section~\ref{section: dilaton axion}) and the inflationary models of Section~\ref{section: Including torsion} may provide complementary probes of the condensate.

On the theoretical side, the classification of invariant actions in Section~\ref{actions} provides a starting point for identifying the dynamically viable sectors of the theory. This calls for an analysis of the stability of the Einstein vacua of Section~\ref{section: einstein branch} against non-proportional modes of $\bbf^a$, and of the propagating content of the Gauss--Bonnet and Poincar\'e gauge models of Section~\ref{section: Weyl2}. Beyond the classical analysis, the topological unbroken phase suggests quantising the theory without a background metric and studying the emergence of spacetime geometry as a phase of the quantum theory.

\begin{acknowledgments}
We thank Luca Marzola for useful discussions. This work was supported by the Estonian Research Council grants PRG2608 ``Space-Time-Matter'', CoE TK202 ``Foundations of the Universe'', TARISTU24-TK3 and TARISTU24-TK10.
\end{acknowledgments}

\appendix

\section{Proofs for Section~\ref{section: sectors}}
\label{app: proofs}
This appendix proves Propositions~\ref{prop: e-frame} and~\ref{prop: einstein}.

\subsection{\texorpdfstring{The $e$-frame family}{The e-frame family}}
\label{app: proof e-frame}

Let $\bL=A_0(\rho)\boldsymbol{\mathcal P}_0+\sum_{n=0}^{4}B_n(\rho)\boldsymbol{\mathcal V}_n+C_1(\rho)\left(\boldsymbol{\mathcal K}_1+\boldsymbol{\mathcal K}_2\right)$, with an invertible coframe $\bbe^a$ and $\rho\neq0$.

By the broken-gauge forms \eqref{pala1}, \eqref{bimetric} and \eqref{formA}--\eqref{formB}, the Weyl connection and the normal one-form $\bsigma$ do not appear in $\bL$, and $\bbf^a$ appears without derivatives. In $\boldsymbol{\mathcal K}_1+\boldsymbol{\mathcal K}_2=(\phi_+\bDlor\phi_-+\phi_-\bDlor\phi_+) \wedge\bbe^a \wedge \bT_a=\bdiff\rho \wedge \bbe^a  \wedge\bT_a$ the Weyl connection cancels, and the pieces of $\bT^a$ proportional to $\bbe^a$ drop out. The full $\bbf$ field equation is
\begin{equation}\label{fullfeq}
\epsilon_{abcd}\Big[(\rho B_1-4A_0)\,\bbe^a \wedge\bbe^b \wedge\bbe^c+2\rho B_2\,\bbe^a \wedge\bbe^b \wedge\bbf^c+3\rho B_3\,\bbe^a \wedge\bbf^b \wedge\bbf^c+4\rho B_4\,\bbf^a \wedge\bbf^b \wedge\bbf^c\Big]=0\,.
\end{equation}

The proportional solution is unique. The linear map $\bbf^a\mapsto\epsilon_{abcd}\bbe^a  \wedge\bbe^b  \wedge\bbf^c$ from coframes to $\mathbb R^4$-valued three-forms has rank 16 and is invertible in both signatures. For $B_3=B_4=0$ and $B_2\neq0$ the unique solution of \eqref{fullfeq} is therefore $\bbf^a=\lambda\bbe^a$ with $\lambda=(4A_0-\rho B_1)/(2\rho B_2)$. In general, $\bbf^a=\lambda\bbe^a$ solves \eqref{fullfeq} if and only if $\partial_\lambda\mathcal V=0$. The second variation at $\bbf^a=\lambda\bbe^a$ is $\partial_\lambda^2\mathcal V$ times the non-degenerate pairing $\epsilon_{abcd}\bbe^a \wedge\bbe^b \wedge\delta\bbf^c \wedge\delta\bbf^d$, so the proportional solution is isolated among all $\bbf^a$ whenever $\partial^2_\lambda\mathcal V\neq0$.

To obtain the effective action, write the Lorentz connection as the Levi-Civita connection of $\bbe^a$ plus the contortion. The action is quadratic in the contortion, with sources $\bdiff\mathcal F$ for its vector part and $C_1\bdiff\rho$ for its axial part. The two blocks of the quadratic form have opposite signs, and eliminating the contortion gives the two kinetic terms of \eqref{eq: e-frame effective} with no cross term.

\subsection{Einstein geometry}
\label{app: proof einstein}

On the configurations \eqref{einsteinansatz}, every term of the general action that contains $\bdiff\rho$, $\bsigma$, $\bT^a$, $\bS^a$ or $\bF$ contains at least two such factors and does not contribute to the field equations. The remaining terms depend on the connection only through $\bR^{ab}$ and on the coframes only algebraically. Split the curvature as $\bR^{ab}=\bW^{ab}+\bR^{ab}_{\rm tr}$, where $\bR^{ab}_{\rm tr}$ is built from the Ricci tensor. For vanishing torsion the algebraic Bianchi identity gives $\bbe^b  \wedge\bW_{ab}=0$, and the tracelessness of the Weyl tensor gives $\epsilon_{abcd}\bbe^b  \wedge\bW^{cd}=0$. Hence the Holst densities and the mixed term of \eqref{topological} do not contribute, and the Weyl curvature drops out of the coframe equations. Their traceless part is $\mathcal F$ times the traceless Ricci tensor, so the metric is Einstein. On Einstein metrics the remaining densities equal $L_0\,\epsilon_{abcd}\bbe^a \wedge\bbe^b \wedge\bbe^c \wedge\bbe^d$ plus the Euler and Pontryagin densities of $\bW^{ab}$, with coefficients $\rho A_3$ and $c$. Variation with respect to $\rho$, to the scale of $\bbf^a$ and to the scale of $\bbe^a$ at fixed connection gives the second condition of Section~\ref{section: einstein branch}. The Weyl densities enter only the $\rho$ equation, which gives the third condition. The connection equations reduce to covariant derivatives of $\bbe^a \wedge \bbe^b$ and of $\bR^{ab}$ at constant $\rho$, which vanish by $\bT^a=0$ and the Bianchi identity.

\section{Connection elimination in the torsion--scalar model}
\label{app: higgs}
The couplings of Section~\ref{section: Including torsion} are
\begin{equation}
\begin{gathered}
    A_1=A_2=A_3=H_1=H_2=Y=Q=\tilde B=0\,,\qquad C_3=C_4=C_5=C_6=C_7=0\,,\qquad B_2=B_3=B_4=0\,,\\
    A_0=\rho\,a(\rho)\,,\qquad H_0=\rho\,j(\rho)\,,\qquad B_1=4a(\rho)\,,\qquad C_1=2j(\rho)+t(\rho)\,,\qquad C_2=t(\rho)\,,
\end{gathered}
\end{equation}
with polynomials $a$, $j$, $t$ and $B_0$. They satisfy the normal-blind conditions \eqref{eq: most general nb conditions} and give $\mathcal F=\rho^2a$, $\mathcal J=\rho j$, $\mathcal T=t$ and $\mathcal V=\rho B_0$, independent of $\lambda$. The coframe $\bbf^a$ then drops out of the action, so the proportional branch is a choice here rather than a consequence of the field equations. In the notation of Ref.~\cite{laangvik2021higgs}, $\rho=h$, $\mathcal F=F(h)/4$, $\mathcal J=H(h)/4$ and $\mathcal V=-V(h)/24$.
The connection equation of Section~\ref{section: Including torsion} is solved by the irreducible decomposition of the torsion, as in Section~\ref{section: Adding Holst}. This gives
\begin{equation}
    \bt^a = \frac{1}{3}\left[u(\rho)\bbe^a  \wedge\bdiff\rho +v(\rho)\star(\bbe^a  \wedge\bdiff\rho)\right]\,,
\end{equation}
with $\mathcal S\equiv\mathcal{T}+\partial_\rho\mathcal J$ and
\begin{equation}
    u(\rho) = \frac{3\left(4\mathcal F\partial_\rho\mathcal F+\mathcal J\mathcal S\right)}{2\left(4\mathcal F^2+\mathcal J^2\right)}\,, \quad v(\rho) = \frac{6\left(\mathcal F\mathcal S-\mathcal J\partial_\rho\mathcal F\right)}{4\mathcal F^2+\mathcal J^2}\,,
\end{equation}
with the Hodge dual convention of Section~\ref{section: notation}. For $\mathcal J=0$ this reduces to the torsion of the $e$-frame model.
The torsion determines the contortion $\bK^{ab} = \bomega^{ab} - \mathring{\bomega}^{ab}$, where $\mathring{\bomega}^{ab}$ is the Levi-Civita connection, and the curvature decomposes as
\begin{equation}
    \bR^{ab} = \mathring{\bR}^{ab} + \mathring{\bDiff}\bK^{ab} + \bK^{a}{}_c \wedge \bK^{cb}\,.
\end{equation}
Substituting the connection back into the action gives Eq.~\eqref{eq: eff action Higgs}, where the algebraic Bianchi identity $\mathring{\bR}_{ab}  \wedge\bbe^b=0$ was used to make $\bbe^a  \wedge\bbe^b \wedge \mathring{\bR}_{ab}$ vanish and we have defined $\mathcal{K}$ as
\begin{equation}\label{eq: K higgs}
    \mathcal{K} = \frac{3\left[4\mathcal F(\partial_\rho\mathcal F)^2+2\mathcal J\mathcal S\,\partial_\rho\mathcal F-\mathcal F\mathcal S^2\right]}{4\mathcal F^2+\mathcal J^2}\,.
\end{equation}

\section{Field equations without normal-blindness}
\label{app: nnb}
The variations of the proportional action with respect to the coframe $\bbe^a$ and the scalar $\lambda$, and of the full action with respect to $\bbf^a$, are
\begin{subequations}
    \begin{align}
            \mE^e_a =&-2\mathcal{J}\bbe^b  \wedge\bR_{ab}-2\epsilon_{abcd}\bbe^b  \wedge(\mathcal{F} \bR^{cd}+2\mathcal{V} \bbe^c \wedge \bbe^d)+2(\mathcal{T}\bdiff\rho + \mathcal{N}\rho \bsigma) \wedge \bt_a -\notag \\
             &-(\rho \partial_\lambda \mathcal{N} \bsigma + \partial_\lambda \mathcal{T} \bdiff\rho) \wedge \bbe_a \wedge \bdiff\lambda - \mathcal{N}\rho \bdiff\bsigma  \wedge\bbe_a - (\rho \partial_\rho \mathcal{N} + \mathcal{N})\bbe_a  \wedge\bdiff\rho  \wedge\bsigma\,,
  \\
            \mE_\lambda =& \ \partial_\lambda \mathcal{J}\bbe^a \wedge \bbe^b  \wedge\bR_{ab}+\partial_\lambda \mathcal{F} \epsilon_{abcd}\bbe^a \wedge \bbe^b  \wedge\bR^{cd}+\partial_\lambda \mathcal{V} \epsilon_{abcd}\bbe^a  \wedge\bbe^b  \wedge\bbe^c  \wedge\bbe^d+\notag \\
            &+\partial_\lambda \mathcal{T}\bdiff\rho \wedge \bbe^a \wedge \bT_a + \partial_\lambda \mathcal{N} \rho \bsigma \wedge \bbe^a  \wedge\bT_a\,, \\
                          \mE^+_a =&-\epsilon_{abcd}\bbe^b \wedge \left(\partial_\lambda \mathcal{F}\bR^{cd} + \partial_\lambda \mathcal{V} \bbe^c \wedge \bbe^d\right)-\partial_\lambda \mathcal{J}\bbe^b  \wedge\bR_{ab}+\partial_\lambda^2\mathcal{T} \bbe_a \wedge \bdiff\rho \wedge \bdiff\lambda +\partial_\lambda \mathcal{T} \bdiff\rho  \wedge\bt_a+ \notag\\
            &+\partial_\lambda^2 \mathcal{N} \rho\bbe_a \wedge \bsigma \wedge \bdiff\lambda +\partial_\lambda \mathcal{N} \rho \bsigma  \wedge\bt_a+\mathcal{Z}\bbe_a \wedge \bdiff\rho  \wedge\bsigma + \mathcal{X}\bbe_a  \wedge\bdiff\bsigma \,,
    \end{align}
\end{subequations}
with $\mathcal F$, $\mathcal V$, $\mathcal{T}$, $\mathcal N$ and $\mathcal J$ as given below Eq.~\eqref{eq: general proportional action}, and
\begin{subequations}
    \begin{align}
         \mathcal{Z}=&\frac{1}{2}\left[\rho\frac{\partial C_7}{\partial \rho}+2C_7+C_5+C_6+\frac{\partial H_1}{\partial \rho}-\frac{H_1}{\rho}+Q\rho-\tilde B+\lambda\left(\rho \frac{\partial C_3}{\partial \rho}-\rho \frac{\partial C_4}{\partial \rho}+C_3-C_4+2\frac{\partial H_2}{\partial \rho}\right)\right]\,,\\
         \mathcal{X}=&\frac{\rho}{2}\left[C_7-Y+\frac{H_1}{\rho}+\lambda\left(C_3-C_4+\frac{2H_2}{\rho}\right)\right]\,.
    \end{align}
\end{subequations}
All terms are now present in both equations, and $\mathcal{X}$ and $\mathcal{Z}$ need not vanish. The proportionality conditions between the traceless coframe equations become
\begin{equation} \label{eq: no normal-blindness consistency conditions}
\begin{gathered}
      \partial_\lambda\mathcal F=2\mu\mathcal F\,,\quad
      \partial_\lambda\mathcal J=2\mu\mathcal J\,,\quad
      \partial_\lambda\mathcal T=2\mu\mathcal T\,,\quad
      \partial_\lambda\mathcal N=2\mu\mathcal N\,,\quad
      \partial_\lambda^2\mathcal T=\mu\,\partial_\lambda\mathcal T\,,\quad
      \partial_\lambda^2\mathcal N=\mu\,\partial_\lambda\mathcal N\,,\\
      \mathcal X=-\mu\rho\mathcal N\,,\qquad
      \mathcal Z=-\mu\left(\rho\,\partial_\rho\mathcal N+\mathcal N\right)\,,
\end{gathered}
\end{equation}
with $\mu(\rho,\lambda)$ as in \eqref{eq: normal blind consistency conditions}.

\subsection{\texorpdfstring{A model with all $\bsigma$ terms}{A model with all sigma terms}}
Consider a model in which all terms containing $\bsigma$ are present. The terms with $A_3$ and $\mathcal J$ do not couple to $\bsigma$, and we set them to zero. The action is
\begin{equation}
    \bL \on \mathcal{F}\epsilon_{abcd}\bbe^a \wedge \bbe^b
     \wedge \bR^{cd}+(\mathcal{T}\bdiff\rho + \mathcal{N}\rho\bsigma) \wedge \bbe^a  \wedge\bT_a + \mathcal{V}\epsilon_{abcd}\bbe^a \wedge \bbe^b  \wedge\bbe^c \wedge \bbe^d -\mathcal M\bdiff\rho \wedge \bsigma  \wedge\bdiff\bsigma\,,
\end{equation}
with $\mathcal M\equiv\frac{\rho}{16}\big[2(C_5+Y)+\rho\,\partial_\rho Y\big]$.
Varying with respect to the connection we find
\begin{equation}
    \bDiff\left(\mathcal{F}\epsilon_{abcd}\bbe^a  \wedge\bbe^b\right)+(\mathcal{N}\rho\bsigma + \mathcal{T}\bdiff\rho)  \wedge\bbe_c  \wedge\bbe_d =0\,,
\end{equation}
which is solved for the torsion by the irreducible decomposition
\begin{equation}
    \bt^a=  \frac{1}{2}\left[\bbe^a \frac{\bdiff\mathcal{F}}{\mathcal{F}}+\frac{1}{\mathcal{F}}\star(\mathcal{N}\rho \bbe^a  \wedge\bsigma + \mathcal{T}\bbe^a \wedge \bdiff \rho)\right]\,.
\end{equation}
Eliminating the non-Levi-Civita part of the Lorentz connection gives
\begin{equation}
    \bL_{\mathrm{eff}} \on \mathcal{F}\epsilon_{abcd}\bbe^a  \wedge\bbe^b  \wedge\mathring{\bR}^{cd}+ \frac{3}{\mathcal{F}}\bdiff\mathcal{F} \wedge \star \bdiff\mathcal{F}-\frac{3}{4\mathcal{F}}\boldsymbol{u} \wedge\star\boldsymbol{u}-\mathcal M\bdiff\rho  \wedge\bsigma  \wedge\bdiff\bsigma+\mathcal{V}\epsilon_{abcd}\bbe^a \wedge \bbe^b \wedge \bbe^c \wedge \bbe^d\,,
\end{equation}
with $\boldsymbol{u}\equiv\mathcal{N}\rho\bsigma+\mathcal{T}\bdiff\rho$.
The second term gives kinetic terms for $\rho$ and $\lambda$ and their mixing. The third contains a further kinetic term for $\rho$, a coupling of $\bsigma$ to $\bdiff\rho$ and a term quadratic in $\bsigma$, which is not a mass term in the absence of a kinetic term $\bdiff\bsigma  \wedge\star \bdiff\bsigma$. The last term is the potential. The equation of $\bsigma$ is
\begin{equation}
     2\mathcal M\bdiff\rho  \wedge\bdiff\bsigma = \frac{3\mathcal{N}\rho}{2\mathcal{F}}\star\boldsymbol{u}\,.
\end{equation}
For $\mathcal M=0$ it determines $\bsigma$ in terms of $\bdiff\rho$, so $\bsigma$ is auxiliary and no vector propagates, and for $\mathcal{T}=0$ it gives $\bsigma=0$. In general $\bsigma$ has an exact part and a non-exact part $\boldsymbol{\tau}$ determined by the field equations,
\begin{equation}
    \bsigma = -\frac{\mathcal{T}}{\mathcal{N}\rho}\bdiff\rho +\boldsymbol{\tau}\,.
\end{equation}
Around Minkowski space with constant $\rho$ and $\bsigma=0$, the perturbation $\delta\bsigma$ is sourced by $\delta\rho$ but obeys no wave equation, so no vector propagates at linear order.

\subsection{A consistent example}
\label{app: nnb example}
A consistent model without normal-blindness is $\mathcal F=\rho A_0$, $\mathcal{T}=0$ and $Y=0$, for which the consistency conditions require $\partial_\lambda\mathcal N=0$ and $\mathcal X=\mathcal Z=0$, that is,
\begin{align}
    C_2=-C_1\,, && C_3=C_4=C_5=C_6=C_7=0\,, && \tilde B = Q\rho\,.
\end{align}
The effective action is
\begin{equation}
    \bL = 2\rho A_0\mathring{R}\star 1 + \frac{3}{\rho A_0} \bdiff(\rho A_0) \wedge \star \bdiff(\rho A_0)-\frac{3C_2^2\rho}{4A_0}\bsigma  \wedge\star \bsigma + 24\mathcal{V}\star 1\,,
\end{equation}
so $\bsigma=0$ on shell and the model reduces to \eqref{eq: e-frame effective} with $C_1=0$.

\subsection{Gauge invariance of the vector coupling}
\label{app: sigma gauge}
Writing $\bDlor\phi_\pm/\phi_\pm=\frac12(\bdiff\ln\rho\pm\bsigma)$, the identity $\bdiff\boldsymbol B=\bbf^a \wedge\bt_a-\bbe^a \wedge\boldsymbol  s_a$ for the Lorentz torsions $\bt^a$ and $\boldsymbol s^a\equiv\bdiff\bbf^a+\bomega^a{}_b \wedge\bbf^b$ gives, in the broken gauge,
\begin{equation}\label{eq: K5-K7}
c\big(\boldsymbol{\mathcal K}_5-\boldsymbol{\mathcal K}_7\big)=-\frac{c\rho}{2}\bdiff\bsigma\, \wedge\boldsymbol B-\frac{(c\rho)'}{2}\bdiff\rho\, \wedge\bsigma \wedge\boldsymbol B-\frac{c\rho}{8}\bdiff\rho\, \wedge\bsigma \wedge\bdiff \bsigma\,,
\end{equation}
up to a total derivative. The connection drops out. The last term equals $\mathcal A\,\bdiff\bsigma \wedge\bdiff\bsigma$ up to a total derivative, with $\mathcal A'=c\rho/8$, and is invariant under $\bsigma\to\bsigma+\bdiff\varpi$. The second term is not, since $\bdiff\rho\, \wedge\bdiff\varpi\, \wedge\boldsymbol B$ is not exact. It is cancelled by $Q\boldsymbol{\mathcal O}$ with $Q\rho=(c\rho)'$, which gives Eq.~\eqref{eq: sigma gauge}.

\section{Matter couplings and the dark-photon example}
\label{app: matter}
This appendix derives the fermion mass \eqref{mattermass}, shows that a varying condensate adds no further static spin-independent coupling, and treats three subtleties of the matter coupling. First, lifting the coupling to the full theory requires a multiplier term that sets the normal one-form $\bsigma$ to zero. Second, eliminating the auxiliary coframe and the torsion in the presence of matter results in contact interactions and a coupling of the condensate to the axial current, all of which are negligible here. Third, the conformal theory admits further matter couplings through the second coframe. The last subsection gives the matter action and the couplings of the dark-photon extension of Section~\ref{section: dilaton axion}. 

\subsection{Fermion masses}
\label{app:fermionmasses}

On the Einstein branch $\bDlor\phi_\pm=0$, so that $\rho$ is constant, and $\bbf^a=\lambda\bbe^a$. By \eqref{newbasis} the transvection components of the connection are then proportional to the coframe,
\begin{equation}
\bomega^a{}_4\on\Big(\frac{1}{\phi_-}+\frac{\lambda}{\phi_+}\Big)\bbe^a\,,\qquad \bomega^a{}_5\on\Big(\frac{1}{\phi_-}-\frac{\lambda}{\phi_+}\Big)\bbe^a\,.
\end{equation}
In the covariant derivative of \eqref{matteraction} they combine into the two normal directions, $\bomega^a{}_4\Gamma^4+\bomega^a{}_5\Gamma^5\on\rho^{-1}\bbe^a(\phi_+^A+\lambda\phi_-^A)\Gamma_A$, and act without derivatives, like the Yukawa term. On this branch $\bT^A= \bDiff\bbe^A=0$, so the symmetrised kinetic term equals the one-sided term up to a total derivative.

The conjugate $\bar\chi=\chi^\dagger\Gamma^0\Gamma^5\Gamma^6$ pairs components
of equal conformal chirality, and each $\Gamma_A$ exchanges $\chi_+$ and
$\chi_-$. A kinetic term $\bar\chi X_K\bDiff\chi$ in which $X_K$ consists of
an odd number of $\Gamma$ matrices, such as $X_K=\Gamma_{ABC}$, therefore
pairs $\chi_+$ only with $\chi_-$. Its kinetic matrix has signature $(4,4)$, so
that one of the two Dirac fermions in $\chi$ is a ghost. In
\eqref{matteraction} the vector $\Phi^G\Gamma_G$ makes the number even. Both
terms of the action are then diagonal in $\chi_\pm$, and the kinetic matrix
is positive definite for $\phi_\pm>0$. The two conformal chiralities describe
two healthy Dirac fermions of equal mass, and we restrict to one of them,
$\Gamma^6\chi=\chi$.

On this $\chi$, $\Gamma_4\Gamma_5=-i\Gamma_{0123}\Gamma^6$ acts as the
four-dimensional chirality $\gamma^4$ of \eqref{gammaL}. We split
$\chi=\chi_{\rm R}+\chi_{\rm L}$ with
$\Gamma_4\Gamma_5\chi_{\rm R}=\chi_{\rm R}$ and
$\Gamma_4\Gamma_5\chi_{\rm L}=-\chi_{\rm L}$, the right- and left-handed Weyl
spinors. In the gauge \eqref{ssb} the kinetic matrix is proportional to $\phi_-$ on
$\chi_{\rm R}$ and to $\phi_+$ on $\chi_{\rm L}$. In terms of the Dirac spinor
$\hat\chi=\sqrt{\phi_-}\,\chi_{\rm R}+\sqrt{\phi_+}\,\chi_{\rm L}$, the action
\eqref{matteraction} reduces on the Einstein branch to
\begin{equation}\label{dirac4}
\bL_\chi\on\Big[\frac i2\lp\bar{\hat\chi}\gamma^a\mathring\nabla_a\hat\chi
-\mathring\nabla_a\bar{\hat\chi}\gamma^a\hat\chi\rp
-i\mu_\chi\,\bar{\hat\chi}\hat\chi\Big]\star1\,,\qquad
\mu_\chi=\frac{2(1-\lambda)+y\rho}{\sqrt\rho}\,,
\end{equation}
where $\mathring\nabla$ is the Levi-Civita derivative of the coframe $\bbe^a$.
The transvection components contribute $2(1-\lambda)$ to $\mu_\chi$ and the
Yukawa term $y\rho$. This is a Dirac fermion of mass $|\mu_\chi|$, which is
\eqref{mattermass}. The terms that arise away from the Einstein branch are
given in Appendices~\ref{app: varying}--\ref{app: axial}.

\subsection{Varying condensate}\label{app: varying}

In the $e$-frame family the proportional coframe
$\bbf^a=\lambda(\rho)\bbe^a$ solves the equation of $\bbf^a$ at each point
for any $\rho(x)$, so the mass \eqref{mattermass} holds at each point with
$\rho=\rho(x)$, up to the negligible contact interactions mentioned in Appendix~\ref{app: axial}.
Where $\rho$ varies, the coframe $\bbe^A=\bbe^a+\tfrac14\bdiff\ln\rho\,\phi_-^A$ has a normal component even for $\bsigma=0$, and the Lorentz connection contains the contortion sourced by $\bdiff\mathcal F$ and $C_1\bdiff\rho$. Besides the dependence of the mass on $\rho$, the action \eqref{matteraction} then contains terms linear in $\partial_a\rho$. 
The contortion contributes the axial current of 
Appendix~\ref{app: axial}. 
With $\bsigma=0$ and the canonical fields of Appendix~\ref{app:fermionmasses}, the normal component contributes
\begin{equation}
-\frac{i\sqrt\rho}{8}\,\partial_a\ln\rho\,\lp\bar{\hat\chi}\gamma^{ad}D_d\hat\chi-D_d\bar{\hat\chi}\gamma^{ad}\hat\chi\rp\star1\,,
\end{equation}
with $\gamma^{ad}=\frac12[\gamma^a,\gamma^d]$. It also contributes a coupling to the antisymmetric part of $f^a{}_c$, which is sourced only by matter and is removed with it in Appendix~\ref{app: axial}. For solutions of the leading-order Dirac equation the bracket equals $-\partial^a(\bar{\hat\chi}\hat\chi)$. Its source in the equation of $\rho$ is then $-\frac{i}{8\sqrt\rho}\mathring\Box(\bar{\hat\chi}\hat\chi)$. Around a locally constant background, for a static body and at leading order, this gives no monopole scalar charge in the massless limit. For a scalar of mass $m_\rho$ it gives a Yukawa charge suppressed by $(m_\rho/M_c)^2$ relative to \eqref{scalar charge}. The field redefinition $\hat\chi\to\big(\mathbb{1}_4-\frac{\sqrt\rho}{8}\,\partial_a\ln\rho\,\gamma^a\big)\hat\chi$ removes the term at first order, leaving the mass shift $\frac14\mathring\Box\sqrt\rho$.

The remaining coupling gives no static spin-independent force. For a body at rest, the leading moment of the axial current is its spin. At distances below $1/m_\rho$ the condensate therefore couples to unpolarised matter only through the mass \eqref{mattermass}. In cosmology the mass dependence enters the equation of the condensate through the trace of the matter energy--momentum tensor, as for any scalar--tensor theory, with the charges \eqref{scalar charge}.

\subsection{Normal one-form}

By \eqref{newbasis} and $\rho=\phi_+\phi_-$ the coframes have the normal components
\begin{equation}
\bbe^4=\bbe^5=\tfrac14\left(\bdiff\ln\rho-\bsigma\right)\phi_-\,,\qquad
\bbf^4=-\bbf^5=\tfrac14\left(\bdiff\ln\rho+\bsigma\right)\phi_+\,,
\end{equation}
through which the action \eqref{matteraction} depends on the normal one-form $\bsigma$. The normal-blind gravitational action does not contain $\bsigma$, so its equation would be a constraint on $\chi$. The constraint is removed by adding the polynomial multiplier term
\begin{equation}\label{eq: sigma multiplier}
\boldsymbol\mu \wedge\left(\phi_{-A}\bDiff\phi_+^A-\phi_{+A}\bDiff\phi_-^A\right)=2\rho\,\boldsymbol\mu \wedge\,\bsigma\,,
\end{equation}
with a three-form $\boldsymbol\mu$. Its field equation gives $\bsigma=0$ for $\rho\neq0$, and the term vanishes in the pregeometric phase $\rho=0$. The term depends only on $\rho$, the Weyl connection and the ratio $\phi_+/\phi_-$, so the equations of the coframes and of the Lorentz connection are unchanged. In the equation of $\rho$ it contributes $2\boldsymbol\mu \wedge\bsigma$, which vanishes on shell. The equation of the Weyl connection, which was the constraint, now determines $\boldsymbol\mu$, and the equation of the ratio follows from the others by the Noether identity of the dilatations. For a normal-blind action without matter $\boldsymbol\mu=0$, so the vacua are unchanged. All other terms containing $\bsigma$, in the gravitational as well as in the matter action, are at least linear in $\bsigma$ or $\bdiff\bsigma$ and drop out of the remaining field equations, for any couplings. The matter action \eqref{matteraction} can thus be kept as it is.

\subsection{Axial current}\label{app: axial}

With $\bsigma=0$, the torsion enters the field equations algebraically and is eliminated as in the absence of matter. Matter sources it through its spin density, which couples the condensate to the spin of $\chi$.

In the Dirac term of the canonically normalised field $\hat\chi=\hat\chi_{\rm R}+\hat\chi_{\rm L}$ of Appendix~\ref{app:fermionmasses}, which has the standard minimal coupling to the Lorentz connection, the spin density is totally antisymmetric, so it is the axial current
\begin{equation}
J_5^a=\bar{\hat\chi}\,\gamma^a\gamma^4\,\hat\chi
\end{equation}
of this Dirac fermion, and it couples only to the axial part of the torsion.
The gradient coupling of Appendix~\ref{app: varying} adds a spin source proportional to $\partial_a\ln\rho$ that is not totally antisymmetric. Its effects are of relative order $H^2/(M_cm_\chi)$, and we neglect them.

In the $e$-frame family the torsion has two gravitational sources. The gradient $\bdiff\mathcal F$ sources the vector part, which gives the term $3\bdiff\mathcal F \wedge\star\bdiff\mathcal F/\mathcal F$ of \eqref{eq: e-frame effective} and does not couple to $\chi$. The coupling $C_1\bdiff\rho\, \wedge\bbe^a \wedge\bT_a$ contains only the axial part, which $J_5$ sources as well. Eliminating the axial torsion adds to the effective Lagrangian \eqref{eq: e-frame effective} the terms
\begin{equation}\label{eq: axial coupling}
\Delta\bL_{\rm eff}=\Big(\frac{3C_1}{8\mathcal F}\,\partial_a\rho\,J_5^a-\frac{3}{64\mathcal F}\,J_{5a}J_5^a\Big)\star1\,.
\end{equation}
The first term couples the condensate to the axial current, and the second is the four-fermion contact interaction of Einstein--Cartan theory. Its energy density is of order $J_5^2/M_{\rm P}^2$ and is negligible below Planckian densities.

Matter sources also the auxiliary coframe $\bbf^a$, through the transvection
components of the connection in $\bDiff\chi$. Since $\bbf^a$ enters the action
algebraically, its elimination adds only further four-fermion terms without
derivatives. For $B_1=0$ and $\mathcal F=\rho A_0$ their coefficients are of
order $\lambda/(\rho\mathcal F)$ in place of $3/(64\mathcal F)$, and they are
negligible compared with the Einstein--Cartan interaction.

The density $\sqrt{g}\,J_5^\mu$ is invariant under the conformal rescaling of the metric to the Einstein frame.  With the kinetic function $K$ of Section~\ref{section: e-fram scalartensor} and the canonical field $\diff\varphi=\sqrt K\diff\rho$, the first term becomes
\begin{equation}
\text{sgn}(C_1)\sqrt{\frac38}\,\frac{\partial_\mu\varphi\,J_5^\mu}{M_{\rm P}}\,,
\end{equation}
independent of the magnitude of $C_1$ and of the other couplings. The condensate thus couples to spin with gravitational strength.

Unpolarised matter carries no axial current, so the coupling contributes neither to the fifth force nor, in a homogeneous background, to the equation of the condensate.

\subsection{Coupling to the second metric}\label{app: second metric}
The coframe $\bbf^A$ can replace $\bbe^A$ in either term of \eqref{matteraction}, and the general polynomial matter action contains all products of three or four coframes. On the proportional branch these products multiply the kinetic and the Yukawa terms by polynomials $Z_{\rm K}(\lambda)$ and $Z_{\rm Y}(\lambda)$, and the mass \eqref{mattermass} holds with $y\to yZ_{\rm Y}/Z_{\rm K}$ and with the transvection term modified at the same order in $\lambda$. For $m_\chi\gg M_c$ the ratio $m_\chi/M_{\rm P}$ then depends on the condensate also through $Z_{\rm Y}/Z_{\rm K}$, and the scalar charge receives the additional contribution
\begin{equation}
-2\,\frac{\diff\ln(Z_{\rm Y}/Z_{\rm K})}{\diff\ln\lambda}\,\frac{\diff\ln\lambda}{\diff\ln\rho}\,,
\end{equation}
which, unlike \eqref{scalar charge}, is not suppressed by $M_c/m_\chi$. In the $e$-frame family $\lambda=(4A_0-\rho B_1)/(2\rho B_2)$, and $\diff\ln\lambda/\diff\ln\rho=2$ at the vacuum of the polynomial example \eqref{polyGR}. If the lowest powers of $\lambda$ in $Z_{\rm Y}$ and $Z_{\rm K}$ coincide, as when both terms contain their pure $\bbe^a$ part, the contribution is of order $\lambda$. In this example $\lambda=\Lambda\rho_0/12=\Lambda/(12M_c^2)$, so the contribution is negligible for $M_c\gg H_0$. If the lowest powers differ, the scalar charge is of order one and is excluded by the Cassini bound.

In the $e$-frame family $\bbf^a$ is auxiliary. Matter sources it already through the covariant derivative in \eqref{matteraction}, and the terms with $\bbf^a$ change only the coefficients of the contact interactions of Appendix~\ref{app: axial}, without adding degrees of freedom. In bimetric gravity, where the second metric is dynamical, the corresponding couplings to a composite vielbein reintroduce the Boulware--Deser ghost~\cite{Yamashita:2014fga,deRham:2014naa}.

\subsection{Dark-photon extension}
The Lagrange multiplier $\boldsymbol\mu$ freezes the vector of Section~\ref{section: no normal blindness}. Therefore, in the extension of Section~\ref{section: dilaton axion}, the constraint \eqref{eq: sigma multiplier} cannot be imposed, and the matter action must instead be independent of $\bsigma$. Since $\bsigma$ is invariant, this is achieved by evaluating \eqref{matteraction} with the shifted connection
\begin{equation}\label{eq: shifted connection}
\hat\bomega^{AB}=\bomega^{AB}+\frac{\bsigma}{2\rho}\,\phi_-^{[A}\phi_+^{B]}\,,\qquad
\bsigma=\frac{1}{2\rho}\left(\phi_{-C}\bDiff\phi_+^C-\phi_{+C}\bDiff\phi_-^C\right)\,.
\end{equation}
The shift is an $\mathrm{SO}(1,1)$ rotation in the plane of the null pair, so $\hat\bomega$ transforms as a connection. Its covariant derivatives $\hat\bDiff\phi_\pm=\bDiff\phi_\pm\mp\frac12\bsigma\phi_\pm$ have vanishing normal one-form, since $\phi_{+A}\phi_-^A=2\rho$, the coframes become ${\hat\bbe}{}^A=\bbe^A+\frac14\bsigma\phi_-^A$ and ${\hat\bbf}{}^A=\bbf^A-\frac14\bsigma\phi_+^A$, and $\bsigma$ drops out of the covariant derivative of $\chi$ as well. The resulting action is invariant and independent of $\bsigma$, but not polynomial, since $\bsigma$ is removed by the shift (\ref{eq: shifted connection}) which involves inverse powers of $\rho$. The vector then couples to matter only through the condensate.

The relations of Section~\ref{section: pheno} hold for the whole $e$-frame family. In units of the condensate scale, the couplings
\begin{equation}\label{eq: dilaton axion example}
A_0=a_0\,,\qquad B_0=-(5+\rho^2)\,,\qquad B_1=0\,,\qquad B_2=-3a_0^2\,,
\end{equation}
give a healthy vector, $B_2<0$, and the Einstein-frame potential $U\propto(5+\rho^2)/\rho-4/(3\rho^3)$, with a local minimum at $\rho_0=2$, a local maximum at $\rho=1$ and $U\to-\infty$ for $\rho\to0^+$. At the minimum $\lambda=-1/(3a_0)$, $\Lambda=52/a_0$ and $N=9/13$ in Eq.~\eqref{massLambda}.

\section{Gauge symmetries and Noether identities}
\label{app: gauge}

This appendix presents the Bianchi identities, the transformations of the fields under internal gauge transformations and diffeomorphisms, and the resulting Noether identities.

\subsection{Bianchi identities}
The curvature and the torsions satisfy
\begin{align}\label{eq: bianchi identities}
    \bDiff \bF^A{}_B = 0\,, && \bDiff \bT^A = \bF^A{}_B \wedge \bbe^B\,, && \bDiff \bS^A =  \bF^A{}_B \wedge \bbf^B\,.
\end{align}
In the gauge \eqref{ssb} their content is carried by the four-dimensional identities 
\begin{equation}\label{eq: bianchi broken}
\bDlor\bR^a{}_b=0\,,\qquad
\bDlor\bDlor\btheta^a=\bR^a{}_b\wedge\btheta^b-\bdiff\bomega\wedge\btheta^a\,,\qquad
\bDlor\bDlor\bvartheta^a=\bR^a{}_b\wedge\bvartheta^b+\bdiff\bomega\wedge\bvartheta^a\,,
\end{equation}
where $\bDlor\btheta^a=\bT^a/\phi_-$ and $\bDlor\bvartheta^a=\bS^a/\phi_+$ are the Weyl-covariant derivatives of Section~\ref{section: theory}, and $\bdiff\bomega=\bF-2\btheta_c\wedge\bvartheta^c$ by the decomposition of $\bF^4{}_5$. The $(45)$ component of $\bDiff\bF^A{}_B=0$ is then the identity $\bdiff\bdiff\bomega=0$. For vanishing torsion, $\bT^a=0$ and $\bdiff\bomega=0$, the second identity gives the algebraic Bianchi identity $\bR^a{}_b\wedge\bbe^b=0$ used in Section~\ref{section: einstein branch}.

\subsection{Gauge transformations and diffeomorphisms}

Consider the gauge transformation parameterised by an element of the algebra with coefficients $\epsilon^A{}_B$. Our convention for the infinitesimal
transformation of vectors is $\delta_\epsilon\phi^A \equiv-\epsilon^A{}_B\phi^B$, according to which the connection transforms like $\delta_\epsilon\bomega^A{}_B = \bDiff\epsilon^A{}_B$. Defining
\begin{subequations}
\begin{eqnarray}
\epsilon & \equiv & \epsilon^4{}_5\,, \\
\epsilon^a_\pm & \equiv & \frac{1}{2}\left( \epsilon^a{}_4 \mp \epsilon^a{}_5\right)\,,
\end{eqnarray}
\end{subequations}
we obtain the gauge transformations
\begin{subequations}
\label{eq: gauge transformation of variables}
\begin{eqnarray}
\delta_\epsilon\bomega^{ab} & = & \bDlor\epsilon^{ab} + 4\epsilon_+^{[a}\btheta^{b]} + 4\epsilon_-^{[a}\bvartheta^{b]}\,, \\
\delta_\epsilon\btheta^a & = & \bDlor\epsilon_-^a - \epsilon^a{}_b\btheta^b + \epsilon\btheta^a\,, \label{thetaT} \\
\delta_\epsilon\bvartheta^a & = & \bDlor\epsilon_+^a - \epsilon^a{}_b\bvartheta^b - \epsilon\bvartheta^a\,, \label{varthetaT} \\
\delta_\epsilon\bomega & = & \bdiff\epsilon + 2\epsilon_+^a\btheta_a - 2\epsilon^a_-\bvartheta_a\,,
\end{eqnarray}
\end{subequations}
where 
\begin{equation}
\bDlor\epsilon^a_\pm \equiv \bdiff\epsilon^a_\pm + \epsilon_\pm^b\bomega^a{}_b \pm \epsilon_\pm^a\bomega\,.
\end{equation}
The vectors $\phi^A_\pm$ retain their symmetry-broken form under Lorentz transformations $\epsilon^a{}_b$. The vectors $\phi^A_\pm$ are also invariant
under the $\epsilon^a_\mp$ rotations, respectively, but they break the symmetry under the $\epsilon^a_\pm$ rotations, respectively, and have the opposite weights under the Weyl scalings $\epsilon$. To summarise
\begin{equation}\label{phiT}
\delta_\epsilon\phi_\pm^A = \pm \epsilon\phi_\pm^A \quad \text{when} \quad \epsilon^a_\pm = 0\,.
\end{equation}
The coframe fields break the corresponding symmetries, but transform otherwise covariantly, as seen by combining (\ref{thetaT},\ref{varthetaT}) and (\ref{phiT}),
\begin{subequations}
\begin{eqnarray}
\delta_\epsilon\bbe^a & = & -\epsilon^a{}_b\bbe^b \quad \text{when} \quad  \epsilon^a_- = 0\,, \\
\delta_\epsilon\bbf^a & = & -\epsilon^a{}_b\bbf^b \quad \text{when} \quad  \epsilon^a_+ = 0\,. \
\end{eqnarray}
\end{subequations}
The metrics (\ref{newmetrics}) constructed from these coframes are Weyl invariant.

In addition to gauge transformations, the actions are manifestly covariant and thus enjoy invariance under spacetime diffeomorphisms. The standard way of calculating the transformations of fields, under a diffeomorphism generated by a vector field $\xi=\xi^\mu \partial_\mu$, is to use the Lie derivative and Cartan's magic formula
\begin{equation}
    \mathcal L_\xi \bomega^{AB} = \iota_\xi\bdiff\bomega^{AB} + \bdiff(\iota_\xi\bomega^{AB})\,, \quad \mathcal L_\xi\phi^A = \iota_\xi\bdiff \phi^A\,.
\end{equation}
These transformations are not gauge covariant. In a gauge theory the meaningful one is the gauge-covariant Lie derivative~\cite{besselhagen1921,jackiw1978},\footnote{The fields are sections of gauge-natural rather than natural bundles, so $\mathcal L_\xi$ depends on the gauge. The connection provides a canonical lift of $\xi$, its horizontal lift, and $\delta_\xi$ is the Lie derivative along it. On gauge scalars, such as the Lagrangian, it reduces to $\mathcal L_\xi$.} $\delta_\xi=\mathcal L_\xi+\delta_\epsilon$ with $\epsilon^{AB}=-\iota_\xi\bomega^{AB}$. The transformations of the fields become
\begin{equation}
    \delta_\xi \bomega^{AB} = \iota_\xi\bF^{AB}\,,\quad \delta_\xi \phi^A = \iota_\xi \bDiff\phi^A\,.
\end{equation}
Thus the diffeomorphisms introduce the curvature in the transformation of the connection and the torsions in those of the coframes. These transformations do not preserve the gauge \eqref{ssb}, since $\iota_\xi\bDiff\phi_\pm^A$ has components transverse to the null pair. The Lie derivative $\mathcal L_\xi$ does preserve it, because \eqref{ssb} fixes only constant directions in the internal space. For the gauge-fixed fields we therefore combine $\mathcal L_\xi$ only with the residual Lorentz and Weyl transformation, with parameters $\epsilon^{ab}=-\iota_\xi\bomega^{ab}$ and $\epsilon=-\iota_\xi\bomega$. The scalars and the Lorentz and Weyl connections transform as
\begin{equation}
    \delta_\xi \phi_\pm = \iota_\xi \bDlor \phi_\pm\,,\qquad
    \delta_\xi \bomega^{ab} = \iota_\xi\bR^{ab}\,,\qquad
    \delta_\xi \bomega = \iota_\xi \bdiff\bomega\,,
\end{equation}
and the one-forms by their Lorentz--Weyl covariant Lie derivatives,
\begin{subequations}
    \begin{align}
        \delta_\xi \btheta^a=& \iota_\xi \bDlor\btheta^a+\bDlor\iota_\xi\btheta^a\,, &
        \delta_\xi \bvartheta^a =& \iota_\xi \bDlor\bvartheta^a+\bDlor\iota_\xi\bvartheta^a\,,\\
        \delta_\xi \bbe^a =& \iota_\xi \bt^a+\bDlor\iota_\xi\bbe^a\,, &
        \delta_\xi \bbf^a=& \iota_\xi \boldsymbol s^a+\bDlor\iota_\xi\bbf^a\,,
    \end{align}
\end{subequations}
where $\bt^a$ and $\boldsymbol s^a\equiv\bdiff\bbf^a+\bomega^a{}_b\wedge\bbf^b$ are the torsions of the Lorentz connection.

\subsection{Noether's theorem}

The presence of local gauge symmetries leads us to relationships between the field equations through Noether's second theorem.
First, we consider the action $I_\phi$, where the fundamental fields are $\phi^A_\pm$ and $\bomega^{AB}$, and Lagrange multipliers $\bLambda_\pm$ are introduced to ensure that the two vectors are null. Modulo a boundary term the gauge transformation acting on the action yields
\begin{equation}
    \delta_\epsilon \bL =\left[\bDiff\mE_{AB} - \mE^+_A\phi_{+B} - \bLambda_+\phi_{+A}\phi_{+B} - \mE^-_A\phi_{-B} - \bLambda_-\phi_{-A}\phi_{-B}\right]\epsilon^{AB}
\end{equation}
and Noether's theorem gives
\begin{equation} \label{eq: general form of noether identity}
    \bDiff \mE_{AB} = \mE^+_{[A}\phi_{+B]} + \bLambda_+ \phi_{+[A}\phi_{+B]} + \mE^-_{[A}\phi_{-B]} + \bLambda_- \phi_{-[A}\phi_{-B]}\,,
\end{equation}
where $\mE_{AB}$ are the field equations obtained by varying with respect to the connection $\bomega^{AB}$ and $\mE^\pm_A$ are obtained by varying with respect to $\phi^A_\pm$, respectively.

If instead we start from the gauge-fixed action $I_{\rm gf}$ we obtain the variation
\begin{equation}
    \delta_\epsilon\bL = \mE_{ab}\wedge \delta_\epsilon \bomega^{ab}+ \mE_{\bomega}\wedge \delta_\epsilon\bomega + \mE^-_a\wedge \delta_\epsilon\bbe^a +\mE^+_a \wedge \delta_\epsilon \bbf^a + \mE^+\delta_\epsilon \phi_+ + \mE^-\delta_\epsilon\phi_-
\end{equation}
where $\mE_{ab}$ are field equations obtained by varying with respect to the Lorentz connection $\bomega^{ab}$, $\mE^\pm_a$ are variations with respect to $\bbf^a$ or $\bbe^a$ respectively, $\mE_{\bomega}$ comes from the variation with respect to $\bomega$ and $\mE^\pm$ from variations with respect to $\phi^\pm$, respectively. Using the previously found transformations \eqref{eq: gauge transformation of variables} and \eqref{phiT} leads to the 4 sets of Noether identities
\begin{subequations}
    \begin{align}
        \bDiff\mE_{ab} - \mE^-_a\wedge \bbe_b - \mE^+_a\wedge \bbf_b =&0\,,\\
        \label{eq: Noether identity from Weyl symmetry}
        \bDiff\mE_{\bomega} + \phi_+ \mE^+ - \phi_- \mE^- =&0\,,\\
        4\mE_{ab}\wedge \btheta^b + 2\mE_{\bomega} \wedge \btheta_a + \bDiff(\mE^+_a\phi_+) + \phi_+\mE^+_a\wedge \bomega =&0\,,\\
           4\mE_{ab}\wedge \bvartheta^b - 2\mE_{\bomega} \wedge \bvartheta_a + \bDiff(\mE^-_a\phi_-) - \phi_-\mE^-_a\wedge \bomega =&0\,.
    \end{align}
\end{subequations}
As expected, there are 15 identities corresponding to the 15 generators of the full gauge group. The first relations come from the Lorentz symmetry generated by $\epsilon^{ab}$, the second one from the Weyl (dilatation) symmetry generated by $\epsilon$, and the last 4+4 from the translations and special conformal transformations, sometimes also called transvections, generated by $\epsilon^a_\pm$. Not all field equations are independent. By the second identity, if the equation of $\bomega$ holds, the two scalar equations of $\phi_\pm$ are related, leaving one independent scalar equation (Section~\ref{section: General relativity}). These sets of equations could also be obtained from the general form \eqref{eq: general form of noether identity} after writing out the sum and considering that
\begin{align} \label{eq: Relations between field equations of Iphi and Igf}
    \mE^-_a=2(\mE_{a4}-\mE_{a5})\,, && \mE^+_a=2(\mE_{a4}+\mE_{a5})\,, &&\mE_{\bomega} = -2\mE_{45}\,, && \mE^- = \mE^-_4+\mE^-_5\,, && \mE^+ = \mE^+_4 - \mE^+_5\,.
\end{align}

We can also calculate the Noether identities corresponding to the diffeomorphisms. As before, we begin with the action $I_\phi$. Transforming the Lagrangian leads to, modulo a bounday term
\begin{equation} \label{eq: Noether identity diff Iphi}
    \begin{split}
        \delta_\xi \bL =& \mE_{AB}\wedge \iota_\xi \bF^{AB} + \mE^+_A\iota_\xi\bDiff\phi_+^A +\mE^-_A\iota_\xi \bDiff\phi_-^A + \bLambda_+ \phi_{+A}\iota_\xi \bDiff\phi_+^A + \bLambda_- \phi_{-A} \iota_\xi\bDiff \phi_-^A\\
        =& \xi^{\mu}\left[\mE_{AB}\wedge \bF^{AB}{}_\mu + 2\mE^+_Af^A{}_\mu + 2\mE^-_A e^A{}_\mu +2\bLambda_+ \phi_{+A} f^A{}_\mu + 2\bLambda_- \phi_{-A} e^A{}_\mu\right]
    \end{split}
\end{equation}
where we use the shorthand $\bF^{AB}{}_\mu = \iota_{\partial_\mu}\bF^{AB}$. On the gauge scalar $\bL$ the covariant and the ordinary Lie derivative coincide, $\delta_\xi\bL=\mathcal L_\xi\bL=\bdiff\iota_\xi\bL$, so for arbitrary $\xi$ the bracket vanishes identically.
This gives four identities, corresponding to the four generators of spacetime diffeomorphisms. For the gauge-fixed action $I_{\rm gf}$, integrating the terms $\bDlor\iota_\xi\bbe^a$ and $\bDlor\iota_\xi\bbf^a$ by parts gives instead
\begin{equation}
    \mE_{ab}\wedge \bR^{ab}{}_\mu + \mE_{\bomega} \wedge (\bdiff\bomega)_{\mu} + \mE^-_a\wedge \bt^a{}_\mu + \mE^+_a\wedge \boldsymbol s^a{}_\mu +\mE^+\mathcal{D}_\mu \phi_+ + \mE^- \mathcal{D}_\mu \phi_- + e^a{}_\mu\bDlor\mE^-_a + f^a{}_\mu\bDlor\mE^+_a=0\,.
\end{equation}

\bibliography{ConformalSpinor_new}

\end{document}